\documentclass[sigconf]{acmart}
\AtBeginDocument{%
  }

\setcopyright{cc}
\setcctype{by}
\copyrightyear{2027}
\acmYear{2027}
\acmDOI{XXXXXXX.XXXXXXX}
\acmConference[KDD 2027]
  {Proceedings of the 33rd ACM SIGKDD Conference on Knowledge Discovery and Data Mining V.1}
  {August 1--5, 2027}{San Jose, CA, USA.}
\acmBooktitle{Proceedings of the 33rd ACM SIGKDD Conference on Knowledge Discovery and Data Mining V.1 (KDD 2027), August 1--5, 2027, San Jose, CA, USA}
\acmISBN{979-8-4007-3134-1/2027/08}
\usepackage{float}
\usepackage{pifont}
\usepackage{enumitem}
\usepackage{multirow}
\usepackage{makecell}
\usepackage{graphicx}
\newcolumntype{C}[1]{>{\centering\arraybackslash}p{#1}}

\colorlet{propositionblue}{cyan!6}
\newsavebox{\bluepropositionbox}
\newtheoremstyle{acmblueproposition}%
  {0pt}%
  {0pt}%
  {\itshape}%
  {0pt}%
  {\bfseries}%
  {.}%
  {.5em}%
  {}
\AtEndPreamble{%
  \theoremstyle{acmblueproposition}%
  \newtheorem{bluepropositionbody}[theorem]{Proposition}%
  \theoremstyle{acmplain}%
  \newenvironment{blueproposition}{%
    \par\addvspace{.5\baselineskip plus .2\baselineskip minus .2\baselineskip}%
    \begingroup
    \setlength{\fboxsep}{0pt}%
    \begin{lrbox}{\bluepropositionbox}%
      \begin{minipage}{\linewidth}%
        \vspace*{1.2pt}%
        \begin{bluepropositionbody}%
  }{%
        \end{bluepropositionbody}%
        \vspace*{1.2pt}%
      \end{minipage}%
    \end{lrbox}%
    \noindent\colorbox{propositionblue}{\usebox{\bluepropositionbox}}%
    \endgroup
    \par\addvspace{.5\baselineskip plus .2\baselineskip minus .2\baselineskip}%
  }%
}

\begin{document}

\title{On the Shoulders of Giants: Slimmable Graph Condensation through Second-Order Influence Maximization}


\author{Shengyin Sun}
\affiliation{%
  \institution{City University of Hong Kong}
  \city{Hong Kong}
  \country{China}
}
\email{shengysun4-c@my.cityu.edu.hk}

\author{Yuxiang Ren}
\affiliation{%
  \institution{Nanjing University}
  \city{Nanjing}
  \country{China}
}
\email{renyuxiang@nju.edu.cn}

\author{Xiaokun Zhang}
\affiliation{%
  \institution{City University of Hong Kong}
  \city{Hong Kong}
  \country{China}
}
\email{dawnkun1993@gmail.com}

\author{Jiehao Chen}
\affiliation{%
  \institution{China Academy of Industrial Internet}
  \city{Beijing}
  \country{China}
}
\email{chenjiehao@china-aii.com}

\author{Haiming Jin}
\affiliation{%
  \institution{Shanghai Jiao Tong University}
  \city{Shanghai}
  \country{China}
}
\email{jinhaiming@sjtu.edu.cn}

\author{Chen Ma}
\authornotemark[2]
% Use the dagger (symbol 2) for the corresponding-author footnote.
\makeatletter
\g@addto@macro\@authornotes{\footnotetext[2]{Corresponding author.}}
\makeatother
\affiliation{%
  \institution{City University of Hong Kong}
  \city{Hong Kong}
  \country{China}
}
\email{chenma@cityu.edu.hk}

\renewcommand{\shortauthors}{Sun et al.}

\begin{abstract}
  Graph Neural Networks (GNNs) have emerged as the predominant tool for analyzing graph data. Yet, the massive scale and complexity of real-world graphs pose significant challenges to the computational efficiency of GNN training. Graph condensation is an emerging technique aimed at reducing the size of the input graph, which not only significantly enhances the training efficiency of GNNs, but also helps in obscuring the original graph information. However, existing methods face computational challenges in real-world applications that require repeated execution of condensation at varying rates, particularly in practical deployments with resource constraints (e.g., edge computing with adaptive deployment) and fluctuating transmission budgets (e.g., federated learning with shared network bandwidth). To address these limitations, we propose slimmable graph condensation, a novel paradigm for extracting a smaller synthetic graph that relies solely on previous condensation results. By initializing condensation with previously synthesized condensed graphs, the proposed paradigm improves computational efficiency and prevents leakage of sensitive information contained within the raw dataset. Moreover, we provide a new perspective on the slimmable graph condensation process from the standpoint of influence maximization, and theoretically prove that mainstream methods are first-order approximations of influence maximization. Extensive experiments on real-world datasets demonstrate the superiority of the proposed methods in terms of effectiveness and flexibility. Code available at \url{https://github.com/sunshy-1/SlimGC}. 
\end{abstract}

%%
%% ACM CCS 2012 concepts for graph condensation and graph neural networks.
%%



\maketitle

\section{Introduction}
\label{ssy1129:intro}
Graph-structured data is ubiquitous across real-world domains \cite{arxiv:SunYu25}, underpinning critical systems such as social networks \cite{DBLP:conf/iclr/ZengZhou20} and recommendation platforms \cite{SharmaLee24,DBLP:conf/ecml/SunMa24}. Graph neural networks (GNNs) have therefore become a cornerstone of graph learning by aggregating neighborhood information to capture both node features and graph topology \cite{DBLP:journals/tkdd/SunRen25,arxiv:SunRen23}. However, training on large graphs incurs substantial computational overhead, especially in settings that require repeated training (e.g., neural architecture search), motivating the construction of much smaller graphs \cite{DBLP:conf/ijcai/HashemiGong24}. Traditional graph reduction methods follow the sparsification paradigm \cite{BatsonSpielman12}, such as sampling and coreset selection, but the resulting reduced graphs often retain limited information \cite{DBLP:conf/ijcai/HashemiGong24} and are poorly aligned with specific downstream tasks \cite{DBLP:conf/iclr/ZhaoMopuri21}. To overcome these limitations, recent work extends data condensation to graphs. For instance, GCond \cite{DBLP:conf/iclr/JinZhao22} employs gradient matching to align condensed and original graph training dynamics, effectively encoding task-relevant information.

\begin{figure*}
    \centering
    % {\includegraphics[width=0.7\textwidth]{framework_v2.pdf}}
    {\includegraphics[width=0.98\textwidth]{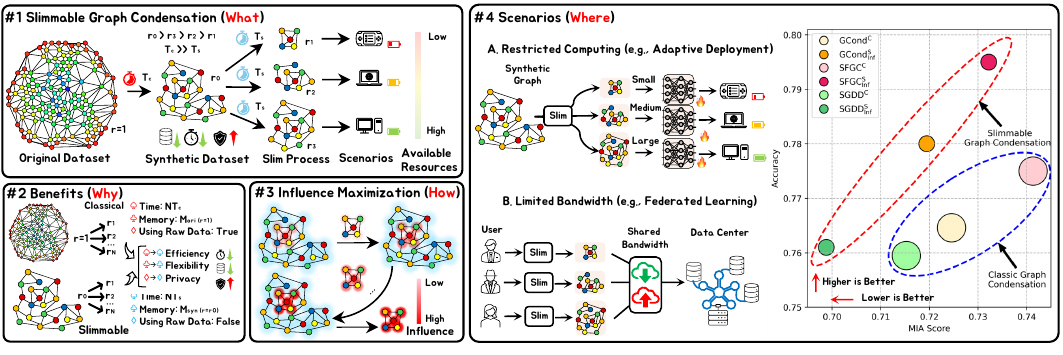}}
    % \vspace{-7pt}
    \caption{An overview of the proposed paradigm, covering the concept (\#1 What), motivation (\#2 Why), methodology (\#3 How), and applicable scenarios (\#4 Where). The rightmost subfigure shows a comparison between classic and slimmable graph condensation on Pubmed, with marker size increasing as memory usage increases.}
    \label{ssy1129:benefits}
    % \vspace{-5pt}
\end{figure*}

% Despite the fact that existing graph condensation methods have achieved satisfactory results in some situations \cite{DBLP:conf/nips/ZhengZhang23}, we argue that there are still avenues to improve. Firstly, although condensation improves training efficiency, the compression process itself is computationally intensive, leading to inefficiencies in many real-world scenarios \cite{DBLP:conf/nips/HeXiao23,DBLP:conf/icml/LiuBo24}. For example, in resource-constrained on-device scenarios (as shown in Fig. \ref{ssy1129:benefits} \#4), the available computational resources are fluctuating \cite{DBLP:conf/cvpr/LiuYe23}. This means that existing condensation methods must repeatedly start from scratch (e.g., the raw dataset) to produce condensed graphs of different sizes that fit the resource constraints, which is computationally expensive. Secondly, existing methods necessitate the acquisition and storage of the raw dataset prior to the commencement of the condensation process. This not only exposes the raw datasets to potential public access, raising concerns about copyright infringement (e.g., in federated learning scenarios), but also leads to storage burdens.

\textcolor{black}{Although graph condensation performs well in some cases \cite{DBLP:conf/nips/ZhengZhang23}, a practical gap remains: deployments require multiple condensed graphs as memory, latency, and energy budgets fluctuate \cite{DBLP:arixv/SunLi25} (Fig.~\ref{ssy1129:benefits} \#4), whereas one-shot, raw-data-centric pipelines rerun expensive optimization on the original graph for each target size \cite{DBLP:conf/nips/HeXiao23,DBLP:conf/icml/LiuBo24}. This mismatch makes budget-adaptive condensation costly. Data availability and governance exacerbate this problem: licensing, copyright, organizational policies, and storage costs may preclude long-term access to the raw graph. Adaptive condensation should therefore resize graphs on demand without repeated raw-data access.}

To address the above issues, we propose \textit{slimmable graph condensation}, a novel paradigm that involves re-condensing a synthetic graph derived from classical graph condensation. The proposed paradigm initiates the condensation process from a previously condensed, much smaller graph, thereby alleviating concerns about the computational inefficiency and leakage of information from the raw graph. A motivating example is presented in the rightmost subfigure of Fig. \ref{ssy1129:benefits},  where we depict the relationship among accuracy, sensitive information leakage \cite{DBLP:conf/ssp/CarliniChien22}, and memory usage for various methods across different paradigms on Pubmed. It can be seen that the proposed methods offer reduced memory usage, competitive performance, and improved prevention of information leakage. 
\textcolor{black}{How should we condense an already-condensed graph without discarding its structural information? Observe that graph condensation is inherently an influence maximization problem: we seek the synthetic subgraph that maximally influences the model's predictions in a manner consistent with the source. Because GNN gradients arise from message passing, node influence depends jointly on features and topology. Our second stage therefore retains a structural backbone and optimizes synthetic features on it. We theoretically show that mainstream parameter-matching objectives (e.g., gradient matching) are first-order approximations of this influence objective. However, a condensed graph is far smaller and more information-dense than a raw graph, leaving little redundancy to absorb approximation errors; the gap introduced by a first-order surrogate therefore becomes more pronounced, potentially causing a larger performance drop. This motivates an influence-inspired condensation method that employs a second-order approximation via the inverse Hessian, capturing loss curvature and providing a tighter surrogate for the influence objective. Extensive experiments corroborate this reasoning: the proposed method consistently outperforms first-order baselines in the slimmable setting, confirming that the tighter approximation yields tangible gains when re-condensing from information-dense synthetic graphs. Our contributions are summarized as follows:}

\begin{itemize}[leftmargin=*,topsep=1pt]
\item{We propose a novel slimmable graph condensation paradigm, which alleviates the dilemma faced by classic graph condensation methods, particularly in scenarios where computational/storage resources are constrained and sensitive personal information leakage is a concern.}
\item{We propose the influence-inspired slimmable graph condensation and make the first attempt to model the condensation process through influence maximization. Moreover, we reveal the connection between the proposed influence-inspired method and mainstream parameter matching methods, accompanied by a theoretical analysis.}
\item{We conduct extensive experiments on various real-world datasets. Experimental results demonstrate the superiority of the proposed methods in terms of effectiveness, generalization, and flexibility.}
\end{itemize}

\section{Related Work}
\textbf{$\bullet$ Dataset Condensation} Pioneering work in dataset condensation is done by Wang \emph{et al.}, who develop a meta-learning-based method to synthesize a much smaller dataset \cite{arxiv:WangZhu18}. Recently, dataset condensation has been applied to graphs \cite{DBLP:conf/nips/YangWang23,DBLP:conf/icml/ZhangZhang24}. GCond \cite{DBLP:conf/iclr/JinZhao22} employs the gradient matching framework on graphs to generate synthetic graphs. SFGC \cite{DBLP:conf/nips/ZhengZhang23} synthesizes small-scale graphs by integrating the training trajectories of expert models. The condensed dataset improves the training efficiency, but the condensation process itself remains highly resource-intensive, especially when we need to repeatedly perform dataset condensation to obtain datasets with different compression rates. To address the above issue, He \emph{et al.} propose the flexible-sized dataset reduction, which performs coreset selection on the reduced dataset to accommodate varying compression rates \cite{DBLP:conf/nips/HeXiao23,DBLP:conf/iclr/HeXiao24}. The reduced dataset obtained through coreset selection contains bounded information \cite{DBLP:conf/nips/DuShi23}, which may lead to suboptimal results. Another noteworthy work is proposed by Liu \emph{et al.}, which extracts a smaller synthetic dataset based solely on previous condensation results \cite{DBLP:conf/cvpr/LiuYe23}. This approach can not only preserve performance but also provide satisfactory flexibility in resource-constrained scenarios. However, the problems studied in \cite{DBLP:conf/iclr/HeXiao24,DBLP:conf/cvpr/LiuYe23} remain unexplored within graph-based applications.

\vspace{3.8pt}
\noindent\textbf{$\bullet$ Influence Function} As a classic tool from robust statistics \cite{Hampel74,DBLP:journals/sp/SunLiu21}, influence functions have recently been widely applied to various scenarios in deep learning, including but not limited to understanding black-box predictions \cite{DBLP:conf/icml/KohLiang17}, privacy preservation \cite{ZhangHu24}, and accelerating the fine-tuning of large language models \cite{DBLP:conf/icml/XiaMalladi24}. The computation of influence functions involves the inverse of the Hessian matrix, which is computationally expensive. To overcome this limitation, many frameworks for efficient influence function estimation have been proposed, such as stochastic estimation \cite{AgarwalBullins17} and first-order influence estimation \cite{DBLP:conf/nips/PruthiLiu20}. More related work can be seen in \cite{DBLP:conf/icml/Martens10,DBLP:conf/AISTATS/BarshanBrunet21,DBLP:conf/iclr/KwonWu24}. In this paper, we offer a novel perspective on dataset condensation through influence functions, and bridge mainstream graph condensation methods with influence maximization.

\section{Methodology}
\subsection{Preliminary}
\noindent \textbf{$\bullet$ Notations}
Matrices (vectors) are denoted by boldface upper (lower) case letters. $\mathbb{R}^{m\times n}$ stands for the real space with dimension $m\times n$. Sets are denoted by calligraphic letters (e.g., $\mathcal{S}$). $\vert \cdot \vert$ represents the number of elements in the set (e.g., $\vert\mathcal{S}\vert$). The superscript $(\cdot)^{\top}$ denotes the transpose. $\lVert\cdot\rVert$ is the Euclidean norm of a vector (or the spectral norm of a matrix). $\mathbf{I}_{d}$ is an identity matrix of $d\times d$.

\vspace{3.8pt}
\noindent \textbf{$\bullet$ Paradigm of GNNs} Generally, a graph can be written as $\mathcal{G}=\left\{\mathcal{V}, \mathbf{X}, \mathbf{A}, \mathbf{y}\right\}$, where $\mathcal{V}$ is the set of nodes $\left\{v_{i}\right\}\vert_{i=1}^{\vert\mathcal{V}\vert}$, $\mathbf{X}\in\mathbb{R}^{\vert\mathcal{V}\vert\times d}$ is the $d$-dimensional node feature matrix, $\mathbf{A}\in\mathbb{R}^{\vert\mathcal{V}\vert\times\vert\mathcal{V}\vert}$ is the adjacency matrix, and $\mathbf{y}=[y_{1},\cdots,y_{\vert\mathcal{V}\vert}]$ is the vector of node labels. Formally, the output of the $l$-th GNN layer (parameterized by $\boldsymbol{\theta}$) for node $v_{i}$ is: $f^{l}_{\boldsymbol{\theta}}(v_{i})={\textsc{update}}\left(f^{l-1}_{\boldsymbol{\theta}}(v_{i}),{\textsc{agg}}\left(\left\{f^{l-1}_{\boldsymbol{\theta}}(u), u\in\mathcal{N}_{v_{i}}\right\}\right)\right)$, where $\mathcal{N}_{v_{i}}$ is the set of neighbors of node $v_{i}$, $\textsc{agg}(\cdot)$ is the function to aggregate information from neighbors, and $\textsc{update}(\cdot)$ is used to update node representations. For an $L$-layer GNN, we denote the final output for a node $v_{i}$ as $f_{\boldsymbol{\theta}}(v_{i})\triangleq f^{L}_{\boldsymbol{\theta}}(v_{i})$, where the superscript $L$ is omitted for simplicity.

\subsection{Slimmable Graph Condensation}
\label{ssy1129:Slimmable_Graph_Condensation}
In this section, we present the proposed slimmable graph condensation framework. We begin with \textbf{\ding{182} Problem Formulation}, where a two-stage optimization is defined to decouple the initial reduction from flexible re-condensation. We then derive an influence-function-based objective (\textbf{\ding{183} Influence-inspired Framework}) and impose a perturbation constraint to avoid degenerate solutions (\textbf{\ding{184} Restriction on $\epsilon$}). Finally, we design a Neumann-series-based estimator to make the Hessian inversion tractable (\textbf{\ding{185} Efficient Estimation}).
\vspace{2pt}

\noindent \textbf{\ding{182} Problem Formulation} Given an original dataset $\mathcal{G}^{\rm o}=\{\mathcal{V}^{\rm o}, \mathbf{X}^{\rm o},$ $\mathbf{A}^{\rm o}, \mathbf{y}^{\rm o}\}$, slimmable graph condensation can be formulated using the following two-stage framework:
{\color{black}
\begin{equation}
\label{ssy1129:problem_formulation}
\left\{
    \begin{aligned}
    &{\min_{{\mathcal{G}^{\prime}}}}\!\!\!\sum_{v_i\in\mathcal{V}^{\rm o}}\!\!l\left(f_{\boldsymbol{\theta}_{\mathcal{G}^{\prime}}}(v_i), {{y}^{\rm{o}}_{i}}\right)~\text{s.t}~ \boldsymbol{\theta}_{\mathcal{\mathcal{G}}^{\prime}}\!=\!\underset{\boldsymbol{\theta}}{\arg\min}\!\!\!\sum_{v_i\in\mathcal{V}^{\prime}} \!\!l(f_{\boldsymbol{\theta}}({v_i}), {{y}^{\prime}_{i}}), \raisebox{-5mm}{\hspace{-12mm} [\textit{{Stage 1}}]}\\[-0mm]
    &{\min_{{\mathcal{G}^{\rm{s}}}}} \!\!\!\sum_{v_i\in\mathcal{V}^{\prime}}\!\!l\left(f_{\boldsymbol{\theta}_{\mathcal{G}^{\rm{s}}}}(v_i), {{y}^{\prime}_{i}}\right)~\text{s.t}~ \boldsymbol{\theta}_{\mathcal{\mathcal{G}^{\rm{s}}}}\!=\!\underset{\boldsymbol{\theta}}{\arg\min}\!\!\!\sum_{v_i\in\mathcal{V^{\rm{s}}}} \!\!l(f_{\boldsymbol{\theta}}({v_i}), {{y}^{\rm{s}}_{i}}), \raisebox{-5mm}{\hspace{-12mm} [\textit{{Stage 2}}]}
    \end{aligned}
\right.
\end{equation}
where $l(\cdot)$ is the classification loss, $\mathcal{G}^{\prime}$ is reduced from $\mathcal{G}^{\rm{o}}$, and $\mathcal{G}^{\rm{s}}$ is subsequently obtained from $\mathcal{G}^{\prime}$. The constraint $|\mathcal{V}^{\rm{s}}|=\lfloor r|\mathcal{V}^{\rm{o}}|\rfloor$ enforces the target budget, with $r$ denoting the final target condensation ratio. We initialize $\mathbf{A}^{\rm{s}}$ and $\mathbf{y}^{\rm{s}}$ from a class-balanced induced subgraph and optimize $\mathbf{X}^{\rm{s}}$ on this fixed structural backbone, without returning to the original graph.
}

\vspace{3.8pt}
\noindent \textbf{\ding{183} Influence-inspired Framework} Given a previously reduced graph $\mathcal{G}^{\prime}=\left\{\mathcal{V}^{\prime}, \mathbf{X}^{\prime}, \mathbf{A}^{\prime}, \mathbf{y}^{\prime}\right\}$, the training loss for the node classification task on $\mathcal{G}^{\prime}$ (with the network parameterized by $\boldsymbol{\theta}$) is
% \begin{equation}
% \label{ssy1129:L_G^prime}
$\mathcal{L}_{\mathcal{G}^{\prime}}(\boldsymbol{\theta})=\sum_{v_i\in\mathcal{V}^{\prime}}l(f_{\boldsymbol{\theta}}(v_i), y_{i}^{\prime}).$
% \end{equation}
Suppose that $\mathcal{L}_{\mathcal{G}^{\prime}}(\boldsymbol{\theta})$ is strictly convex and twice-differentiable w.r.t $\boldsymbol{\theta}$ \cite{DBLP:conf/icml/KohLiang17}, then the optimal parameters $\boldsymbol{\theta}^{*}=\mathop{\arg\min}_{\theta} \mathcal{L}_{\mathcal{G}^{\prime}}(\boldsymbol{\theta})$ and the Hessian of $\mathcal{L}_{\mathcal{G}^{\prime}}(\boldsymbol{\theta})$ is
\begin{equation}
\label{ssy1129:Hessian}
\mathbf{H}_{\mathcal{G}^{\prime}}(\boldsymbol{\theta})=\sum_{v_i\in\mathcal{V}^{\prime}} \nabla_{\boldsymbol{\theta}}^{2} l(f_{\boldsymbol{\theta}}(v_i), y_{i}^{\prime}).
\end{equation}
Denote a subgraph of $\mathcal{G}^{\prime}$ by $\mathcal{G}^{\prime\prime}=\left\{\mathcal{V}^{\prime\prime}\subset{\mathcal{V}^{\prime}}, \mathbf{X}^{\prime\prime}, \mathbf{A}^{\prime\prime}, \mathbf{y}^{\prime\prime}\right\}$. To understand the influence of each node in $\mathcal{G}^{\prime\prime}$, we begin by uncovering the relationship between the perturbation and the change in the model parameters. According to the perturbation theory \cite{Hampel74}, when a perturbation is imposed on node $u\in\mathcal{G}^{\prime\prime}$, the optimal parameters will change from $\boldsymbol{\theta}^{*}$ to
% \begin{equation}
% \label{ssy1129:theta_add_perturb}
$\boldsymbol{\theta}^{{\rm{\epsilon}}}_{u}=\mathop{\arg\min}_{\boldsymbol{\theta}}
    (\mathcal{L}_{\mathcal{G}^{\prime}}(\boldsymbol{\theta}) + \epsilon l(f_{\boldsymbol{\theta}}{(u)},{y^{\prime\prime}_{u}})),$
% \end{equation}
where $\epsilon\in\mathbb{R}$ controls the magnitude of the perturbation, and $y^{\prime\prime}_{u}$ is the label of node $u$. 
Considering that $\boldsymbol{\theta}^{\epsilon}_{u}$ is the optimal solution that minimizes $\mathcal{L}_{\mathcal{G}^{\prime}}(\boldsymbol{\theta}) + \epsilon l(f_{\boldsymbol{\theta}}{(u)},{y^{\prime\prime}_{u}})$, we have:
\begin{equation}
\label{ssy1129:gradient_0}
\nabla_{\boldsymbol{\theta}}\mathcal{L}_{\mathcal{G}^{\prime}}(\boldsymbol{\theta}^{\epsilon}_{u}) + \epsilon \nabla_{\boldsymbol{\theta}}l(f_{\boldsymbol{\theta}^{\epsilon}_{u}}{(u)},{y^{\prime\prime}_{u}})=0.
\end{equation}
After expanding around the point $\boldsymbol{\theta}^{*}$ using a Taylor series and carrying out some algebraic derivations \cite{DBLP:conf/icml/KohLiang17}, we have
\begin{equation}
\label{ssy1129:Taylor_Expansion}
\begin{aligned}
\nabla_{\boldsymbol{\theta}}\mathcal{L}_{\mathcal{G}^{\prime}}&(\boldsymbol{\theta}^{*}) + \epsilon \nabla_{\boldsymbol{\theta}}l(f_{\boldsymbol{\theta}^{*}}{(u)},{y^{\prime\prime}_{u}})+\mathbf{H}_{\mathcal{G}^{\prime}}(\boldsymbol{\theta}^{*})(\boldsymbol{\theta}^{\epsilon}_{u}-\boldsymbol{\theta}^{*})\\
&+\epsilon\nabla^2_{\boldsymbol{\theta}}l(f_{\boldsymbol{\theta}^{*}}{(u)},{y^{\prime\prime}_{u}})(\boldsymbol{\theta}^{\epsilon}_{u}-\boldsymbol{\theta}^{*})+o(\boldsymbol{\theta}^{\epsilon}_{u}-\boldsymbol{\theta}^{*})=0.
\end{aligned}
\end{equation}
Ignoring $o(\boldsymbol{\theta}^{\epsilon}_{u}-\boldsymbol{\theta}^{*})$ and $o(\epsilon)$, Eq. (\ref{ssy1129:Taylor_Expansion})
can be further expressed as:
\begin{equation}
\label{ssy1129:simple_Taylor_Expansion}
\boldsymbol{\theta}^{\epsilon}_{u}-\boldsymbol{\theta}^{*}\approx-\mathbf{H}^{-1}_{\mathcal{G}^{\prime}}(\boldsymbol{\theta}^{*})\nabla_{\boldsymbol{\theta}}l(f_{\boldsymbol{\theta}^{*}}{(u)},{y^{\prime\prime}_{u}})\epsilon.
\end{equation}
Eq. (\ref{ssy1129:simple_Taylor_Expansion}) models the influence of node $u$ as a change in the model parameters, but this change is represented by a tensor that is difficult to interpret. A more common way is to compute the influence on a measurable quantity, such as the change in loss on an evaluation set $\mathcal{G}^{\rm{e}}=\left\{\mathcal{V}^{\rm{e}}, \mathbf{X}^{\rm{e}}, \mathbf{A}^{\rm{e}}, \mathbf{y}^{\rm{e}}\right\}$, i.e., the influence $\mathcal{IF}(u)$ can be calculated as:
\begin{equation}
\label{ssy1129:if_node}
\begin{aligned}
&\mathcal{IF}(u) = \sum_{v^{\rm{e}}\in\mathcal{V}^{\rm{e}}}l(f_{\boldsymbol{\theta}^{\epsilon}_{u}}{(v^{\rm{e}})},{y^{\rm{e}}_{v^{\rm{e}}}})-l(f_{\boldsymbol{\theta}^{*}}{(v^{\rm{e}})},{y^{\rm{e}}_{v^{\rm{e}}}})\\
&\approx \sum_{v^{\rm{e}}\in\mathcal{V}^{\rm{e}}}-\nabla l(f_{\boldsymbol{\theta}^{*}}{(v^{\rm{e}})},{y^{\rm{e}}_{v^{\rm{e}}}})^{\top}\mathbf{H}^{-1}_{\mathcal{G}^{\prime}}(\boldsymbol{\theta}^{*})\nabla_{\boldsymbol{\theta}}l(f_{\boldsymbol{\theta}^{*}}{(u)},{y^{\prime\prime}_{u}})\epsilon.
\end{aligned}
\end{equation}
Following previous work \cite{DBLP:conf/icml/KohLiang17}, we sample nodes from the training set $\mathcal{G}^{\prime}$ to serve as the evaluation set. The goal of slimmable graph condensation is to generate a compressed graph $\mathcal{G}^{\rm{s}}$ that best represents the information in the previously reduced $\mathcal{G}^{\prime}$. Intuitively, this should be equivalent to continuously maximizing the influence of the sampled subgraph $\mathcal{G}^{\prime\prime}$ (the starting point of optimization $\mathcal{G}^{\rm{s}}_{\rm{init}}$ is $\mathcal{G}^{\prime\prime}$), i.e., minimizing the following loss:
\begin{equation}
\label{ssy1129:loss_1}
\min\mathcal{L}_{\rm{inf}}=\underset{\mathbf{X}^{\rm{s}}}{\min}\sum_{u\in\mathcal{V}^{\rm{s}}}-\mathcal{IF}(u) ~\text{s.t}~\mathcal{G}^{\rm{s}}_{\rm{init}}=\mathcal{G}^{\prime\prime}.
\end{equation}

\vspace{3.8pt}
\noindent \textbf{\ding{184} Restriction on $\epsilon$} Typically, $\epsilon$ is set to $-\frac{1}{\vert\mathcal{V}^{\rm{s}}\vert}$ to simulate the influence of removal of a node. However, in our setting, this may lead to the model discovering shortcuts during optimization \cite{DBLP:conf/AISTATS/BarshanBrunet21}. As shown in Eq. (\ref{ssy1129:if_node}), if node $u$ becomes an outlier during optimization, the norm of $\nabla_{\boldsymbol{\theta}}l(f_{\boldsymbol{\theta}^{*}}{(u)},{y^{\prime\prime}_{u}})$ will increase, which in turn causes $\mathcal{IF}(u)$ to change dramatically. This contradicts our original intention. To overcome this limitation, we restrict the perturbation, aiming to keep the change in the model parameters caused by the perturbation acceptable, i.e., $\sum_{u\in\mathcal{V}^{\rm{s}}}\lVert\boldsymbol{\theta}^{\epsilon}_{u}-\boldsymbol{\theta}^{*}\rVert=\xi>0$, where $\xi$ is a small allowable change. It is easy to verify that
\begin{equation}
\label{ssy1129:epsilon_restrict}
\begin{aligned}
\sum_{u\in\mathcal{V}^{\rm{s}}}\lVert\boldsymbol{\theta}^{\epsilon}_{u}-\boldsymbol{\theta}^{*}\rVert&\geq\left\lVert\sum_{u\in\mathcal{V}^{\rm{s}}}(\boldsymbol{\theta}^{\epsilon}_{u}-\boldsymbol{\theta}^{*})\right\lVert\\
&=\left\lVert\nabla^2_{\boldsymbol{\theta}}\mathcal{L}_{\mathcal{G}^{\prime}}(\boldsymbol{\theta}^{*})^{-1}\sum_{u\in\mathcal{V}^{\rm{s}}}\nabla_{\boldsymbol{\theta}}l(f_{\boldsymbol{\theta}^{*}}{(u)},{y^{\prime\prime}_{u}})\epsilon\right\lVert.
\end{aligned}
\end{equation}

The inequality in Eq. (\ref{ssy1129:epsilon_restrict}) implies that when the parameter variation is limited, there must exist a constant $\xi^{\prime}$$\in$$(0, \xi]$ such that $\vert\epsilon\vert$$=$$\xi^{\prime}/\left\lVert\mathbf{H}^{-1}_{\mathcal{G}^{\prime}}(\boldsymbol{\theta}^{*})\sum_{u\in\mathcal{V}^{\rm{s}}}\nabla_{\boldsymbol{\theta}}l(f_{\boldsymbol{\theta}^{*}}{(u)},{y^{\prime\prime}_{u}})\right\lVert$. Therefore, changing the value of $\epsilon$ from $-\frac{1}{\vert\mathcal{V}^{\rm{s}}\vert}$ to $-\xi^{\prime}/\left\lVert\mathbf{H}^{-1}_{\mathcal{G}^{\prime}}(\boldsymbol{\theta}^{*})\sum_{u\in\mathcal{V}^{\rm{s}}}\nabla_{\boldsymbol{\theta}}l(f_{\boldsymbol{\theta}^{*}}{(u)},{y^{\prime\prime}_{u}})\right\lVert$ can effectively limit the change of parameters and prevent the emergence of outliers during optimization. Considering that $\xi^{\prime}$ and $\left\lVert\sum_{v^{\rm{e}}\in\mathcal{V}^{\rm{e}}}\nabla l(f_{\boldsymbol{\theta}^{*}}{(v^{\rm{e}})},{y^{\rm{e}}_{v^{\rm{e}}}})\right\lVert$ are constants independent of the perturbation, the Eq. (\ref{ssy1129:loss_1}) under the perturbation constraint can be further written as (with $\rm{cos}(\cdot)$ calculating the cosine similarity)
\begin{equation}
\label{ssy1129:restrict_loss}
\begin{aligned}
\min\mathcal{L}_{\rm{inf}}^{\rm{R}}&= \underset{\mathbf{X}^{\rm{s}}}{\min}~-{\rm{cos}}\Bigg(\sum_{v^{\rm{e}}\in\mathcal{V}^{\rm{e}}}\nabla_{\boldsymbol{\theta}} l(f_{\boldsymbol{\theta}^{*}}{(v^{\rm{e}})},{y^{\rm{e}}_{v^{\rm{e}}}}), \\
&\mathbf{H}^{-1}_{\mathcal{G}^{\prime}}(\boldsymbol{\theta}^{*})\sum_{u\in\mathcal{V}^{\rm{s}}}\nabla_{\boldsymbol{\theta}}l(f_{\boldsymbol{\theta}^{*}}{(u)},{y^{\prime\prime}_{u}})\Bigg)~\text{s.t}~\mathcal{G}^{\rm{s}}_{\rm{init}}=\mathcal{G}^{\prime\prime}.       
\end{aligned}
\end{equation}
\noindent We will verify the necessity of this restriction in the following experiments.

\vspace{3.8pt}
\noindent \textbf{\ding{185} Efficient Estimation} The calculation of Eq. (\ref{ssy1129:restrict_loss}) requires the Hessian matrix $\mathbf{H}_{\mathcal{G}^{\prime}}(\boldsymbol{\theta})$, which is computationally expensive in practice. To overcome this limitation, the Hessian matrix is often approximated by a block-diagonal matrix. Denote a network with $L$ layers $f_{\boldsymbol{\theta}}(v)$ as a composite function $f_{\boldsymbol{\theta}}(v)=f_{\boldsymbol{\theta}_{L}}\circ f_{\boldsymbol{\theta}_{L-1}}\circ\cdots \circ f_{\boldsymbol{\theta}_{1}}(v)$, where $\{\boldsymbol{\theta}_{l}\in\mathbb{R}^{N_l}\}\vert_{l=0}^{L}$ is the set of vectorized learnable parameters for each layer. Under the block-diagonal estimation framework, the $\mathbf{H}_{\mathcal{G}^{\prime}}(\boldsymbol{\theta})$ can be approximated as $\text{diag}(\mathbf{H}_{\mathcal{G}^{\prime}}(\boldsymbol{\theta}_{1}), \mathbf{H}_{\mathcal{G}^{\prime}}(\boldsymbol{\theta}_{2}), \dots, \mathbf{H}_{\mathcal{G}^{\prime}}(\boldsymbol{\theta}_{L}))$. Substituting the approximated Hessian matrix into Eq. (\ref{ssy1129:restrict_loss}), we can derive the final optimization objective $\min\mathcal{L}_{\rm{inf}}^{\rm{R}}$ as 
\begin{equation}
\label{ssy1129:restrict_loss_block}
\scalebox{0.93}{
$
\begin{aligned}
&\underset{\mathbf{X}^{\rm{s}}}{\min}~\frac{-\sum\limits_{l=1}^{L}\sum\limits_{v^{\rm{e}}\in\mathcal{V}^{\rm{e}}}\!\!\!\nabla_{\boldsymbol{\theta}_{l}} l(f_{\boldsymbol{\theta}_{l}^{*}}{(v^{\rm{e}})},{y^{\rm{e}}_{v^{\rm{e}}}})^{\top}\mathbf{H}^{-1}_{\mathcal{G}^{\prime}}(\boldsymbol{\theta}_{l}^{*})\!\!\!\sum\limits_{u\in\mathcal{V}^{\rm{s}}}\!\!\!\nabla_{\boldsymbol{\theta}_{l}}l(f_{\boldsymbol{\theta}_{l}^{*}}{(u)},{y^{\prime\prime}_{u}})}{\sqrt{\sum\limits_{l=1}^{L}\left\lVert\sum\limits_{v^{\rm{e}}\in\mathcal{V}^{\rm{e}}}\nabla_{\boldsymbol{\theta}_{l}} l(f_{\boldsymbol{\theta}_{l}^{*}}{(v^{\rm{e}})},{y^{\rm{e}}_{v^{\rm{e}}}})\right\lVert^2}}\\
&\times\frac{1}{\sqrt{\sum\limits_{l=1}^{L}\left\lVert\mathbf{H}^{-1}_{\mathcal{G}^{\prime}}(\boldsymbol{\theta}_{l}^{*})\sum\limits_{u\in\mathcal{V}^{\rm{s}}}\nabla_{\boldsymbol{\theta}_{l}}l(f_{\boldsymbol{\theta}_{l}^{*}}{(u)},{y^{\prime\prime}_{u}})\right\lVert^2}}, ~\text{s.t}~\mathcal{G}^{\rm{s}}_{\rm{init}}=\mathcal{G}^{\prime\prime}.      
\end{aligned}
$
}
\end{equation}

% The block-diagonal approximation reduces the computational burden of calculating the Hessian matrix, but computing the inverse of each block remains a challenge, especially when the $N_l$ is large. To address this issue, we employ an iterative method~\cite{AgarwalBullins17}, which computes the inverse matrix using the Neumann series.
\textcolor{black}{To avoid directly inverting the Hessian blocks, we use a Neumann recursion~\cite{AgarwalBullins17} to approximate inverse Hessian--vector products and stop when the relative residual reaches a prescribed tolerance. The procedure and criterion are given in Appendices~\ref{ssy1129:algorithm_app} and~\ref{ssy1129:neumann_accuracy_app}.}

\begin{blueproposition} \label{ssy1129:series}
    Assume that the Hessian matrix $\mathbf{H}_{\mathcal{G}^{\prime}}(\boldsymbol{\theta}_{l})$ satisfies $\lVert\mathbf{H}_{\mathcal{G}^{\prime}}(\boldsymbol{\theta}_{l})\rVert\leq1$ and $\mathbf{H}_{\mathcal{G}^{\prime}}(\boldsymbol{\theta}_{l})\succ0$. Given the iterative formula $\mathbf{H}^{-1}_{\mathcal{G}^{\prime}, j}(\boldsymbol{\theta}_{l}) = \left( \mathbf{I}_{N_l} - \mathbf{H}_{\mathcal{G}^{\prime}}(\boldsymbol{\theta}_{l}) \right) \mathbf{H}^{-1}_{\mathcal{G}^{\prime}, j-1}(\boldsymbol{\theta}_{l}) + \mathbf{I}_{N_l}$ with the initial value $\mathbf{H}^{-1}_{\mathcal{G}^{\prime}, 0}(\boldsymbol{\theta}_{l}) = \mathbf{I}_{N_l}$, $\mathbf{H}^{-1}_{\mathcal{G}^{\prime}}(\boldsymbol{\theta}_{l})$ can be computed as $\lim\limits_{j \to \infty} \mathbf{H}^{-1}_{\mathcal{G}^{\prime}, j}(\boldsymbol{\theta}_{l})$.
\end{blueproposition}

\begin{proof} 
% The proof is presented in the Appendix \ref{ssy1129:proof_31}.
According to the iterative formula, we have
\begin{equation}
\label{ssy1129:iterative_H}
\begin{aligned}
\mathbf{H}^{-1}_{\mathcal{G}^{\prime}, j}(\boldsymbol{\theta}_{l}) &= \left( \mathbf{I}_{N_l} - \mathbf{H}_{\mathcal{G}^{\prime}}(\boldsymbol{\theta}_{l}) \right) \mathbf{H}^{-1}_{\mathcal{G}^{\prime}, j-1}(\boldsymbol{\theta}_{l}) + \mathbf{I}_{N_l}\\
&=\left( \mathbf{I}_{N_l} - \mathbf{H}_{\mathcal{G}^{\prime}}(\boldsymbol{\theta}_{l}) \right)^{2} \mathbf{H}^{-1}_{\mathcal{G}^{\prime}, j-2}(\boldsymbol{\theta}_{l}) + \left( \mathbf{I}_{N_l} - \mathbf{H}_{\mathcal{G}^{\prime}}(\boldsymbol{\theta}_{l}) \right) + \mathbf{I}_{N_l}\\
&=\sum\limits_{i=0}^{j}\left( \mathbf{I}_{N_l} - \mathbf{H}_{\mathcal{G}^{\prime}}(\boldsymbol{\theta}_{l}) \right)^{i}.
\end{aligned}
\end{equation}
It can be verified that
\begin{equation}
\label{ssy1129:mul_one}
\begin{aligned}
\mathbf{H}_{\mathcal{G}^{\prime}}(\boldsymbol{\theta}_{l})\mathbf{H}^{-1}_{\mathcal{G}^{\prime}, j}(\boldsymbol{\theta}_{l})&=\left(\mathbf{I}_{N_l}- (\mathbf{I}_{N_l} - \mathbf{H}_{\mathcal{G}^{\prime}}(\boldsymbol{\theta}_{l})) \right)\sum\limits_{i=0}^{j}\left( \mathbf{I}_{N_l} - \mathbf{H}_{\mathcal{G}^{\prime}}(\boldsymbol{\theta}_{l}) \right)^{i}\\
&=\mathbf{I}_{N_l} - \left( \mathbf{I}_{N_l} - \mathbf{H}_{\mathcal{G}^{\prime}}(\boldsymbol{\theta}_{l}) \right)^{j+1}.
\end{aligned}
\end{equation}
Noting that $\mathbf{I}_{N_l} - \mathbf{H}_{\mathcal{G}^{\prime}}(\boldsymbol{\theta}_{l})$ can be further factorized as $\mathbf{Q}\Lambda\mathbf{Q}^{-1}$, where $\Lambda$ is the diagonal matrix of the eigenvalues of $\mathbf{I}_{N_l} - \mathbf{H}_{\mathcal{G}^{\prime}}(\boldsymbol{\theta}_{l})$ ($\underset{1\leq i\leq N_l}{\max}\vert\Lambda_{ii}\vert\leq1$), and $\mathbf{Q}$ is the matrix storing the corresponding eigenvectors. Thus, $\mathbf{H}_{\mathcal{G}^{\prime}}(\boldsymbol{\theta}_{l})\mathbf{H}^{-1}_{\mathcal{G}^{\prime}, \infty}(\boldsymbol{\theta}_{l})=\mathbf{I}_{N_l} - \Lambda^{\infty}=\mathbf{I}_{N_l}$, i.e., $\mathbf{H}^{-1}_{\mathcal{G}^{\prime}}(\boldsymbol{\theta}_{l})=\lim\limits_{j \to \infty} \mathbf{H}^{-1}_{\mathcal{G}^{\prime}, j}(\boldsymbol{\theta}_{l})$.
\end{proof}

For convenience, we denote $\sum_{v^{\rm{e}}\in\mathcal{V}^{\rm{e}}}\nabla_{\boldsymbol{\theta}_{l}}l(f_{\boldsymbol{\theta}_{l}^{*}}{(v^{\rm{e}})},{y^{\rm{e}}_{v^{\rm{e}}}})$ as $\mathbf{g}_{\boldsymbol{\theta}_{l}^{*}}$. Considering that $\mathbf{g}_{\boldsymbol{\theta}_{l}^{*}}$ and $\mathbf{H}^{-1}_{\mathcal{G}^{\prime}}(\boldsymbol{\theta}_{l}^{*})$ frequently appear together, we calculate $\mathbf{g}_{\boldsymbol{\theta}_{l}^{*}}^{\top}\mathbf{H}^{-1}_{\mathcal{G}^{\prime}}(\boldsymbol{\theta}_{l}^{*})$ using the recursive formula in Proposition \ref{ssy1129:series}, i.e., $\mathbf{g}_{\boldsymbol{\theta}_{l}^{*}}^{\top}\mathbf{H}^{-1}_{\mathcal{G}^{\prime}, 0}(\boldsymbol{\theta}_{l})=\mathbf{g}_{\boldsymbol{\theta}_{l}^{*}}^{\top}$ and
\begin{equation}
\label{sy1129:iter_gH}
\begin{aligned}
\mathbf{g}_{\boldsymbol{\theta}_{l}^{*}}^{\top}\mathbf{H}^{-1}_{\mathcal{G}^{\prime}, j}(\boldsymbol{\theta}_{l}^{*}) =  \left(\mathbf{g}_{\boldsymbol{\theta}_{l}^{*}}^{\top} - \mathbf{g}_{\boldsymbol{\theta}_{l}^{*}}^{\top}\mathbf{H}_{\mathcal{G}^{\prime}}(\boldsymbol{\theta}_{l}^{*}) \mathbf{H}^{-1}_{\mathcal{G}^{\prime}, j-1}(\boldsymbol{\theta}_{l}^{*})\right) + \mathbf{g}_{\boldsymbol{\theta}_{l}^{*}}^{\top}.
\end{aligned}
\end{equation}
Proposition \ref{ssy1129:series} indicates that the Eq. (\ref{sy1129:iter_gH}) will converge for a relatively large $j$. The final $\mathbf{g}_{\boldsymbol{\theta}_{l}^{*}}^{\top}\mathbf{H}^{-1}_{\mathcal{G}^{\prime}, j}(\boldsymbol{\theta}_{l}^{*})$ can be regarded a good approximation of $\mathbf{g}_{\boldsymbol{\theta}_{l}^{*}}^{\top}\mathbf{H}^{-1}_{\mathcal{G}^{\prime}}(\boldsymbol{\theta}_{l}^{*})$. Since the size of $\boldsymbol{\theta}_{l}$, denoted as $N_l$, is likely to be larger than the number of samples, which can lead to a non-invertible Hessian matrix. To address this issue, a common approach is to add a damping term to the Hessian matrix \cite{DBLP:conf/icml/KohLiang17}, i.e., $\mathbf{H}_{\mathcal{G}^{\prime}}(\boldsymbol{\theta}_{l}^{*})\leftarrow\mathbf{H}_{\mathcal{G}^{\prime}}(\boldsymbol{\theta}_{l}^{*})+\lambda\mathbf{I}_{N_l}$. We adopt this ``damping Hessian'' here for better convergence.

\subsection{Understanding Influence Maximization}
In this section, we investigate the connection between the proposed influence-based objective and existing parameter matching paradigms. We first unify gradient matching and trajectory matching into a common form (\textbf{\ding{182} Revisit Parameter Matching Methods}), then show that this unified form is a first-order approximation of our influence objective (\textbf{\ding{183} Parameter Matching as an Influence Maximization}), and finally provide a theoretical error bound that justifies the advantage of our higher-order formulation (\textbf{\ding{184} Theoretical Analysis}).
\vspace{2pt}

\noindent \textbf{\ding{182} Revisit Parameter Matching Methods} The core of parameter matching methods lies in ensuring consistency in the parameter distribution of models trained on datasets before and after reduction. The foundational parameter matching framework includes the \text{gradient matching} and the \text{trajectory matching}. For ease of discussion, we denote the datasets before and after reduction as $\mathcal{T}$ and $\mathcal{S}$, respectively. The optimization process of gradient matching is
\begin{equation}
\label{ssy1129:GM}
\scalebox{1.1}{
$
\underset{\mathcal{S}}{\min}\sum\limits_{l=1}^{L}\sum\limits_{t=1}^{T}\left(1-\frac{\sum\limits_{v\in\mathcal{T}}\!\!\nabla_{\boldsymbol{\theta}_{l}}l(f_{\boldsymbol{\theta}_{l}^{t}}{(v)},{y_{v}})^{\top}\!\!\sum\limits_{u\in\mathcal{S}}\!\!\nabla_{\boldsymbol{\theta}_{l}}l(f_{\boldsymbol{\theta}_{l}^{t}}{(u)},{y_{u}})}{\lVert\sum\limits_{v\in\mathcal{T}}\!\!\nabla_{\boldsymbol{\theta}_{l}}l(f_{\boldsymbol{\theta}_{l}^{t}}{(v)},{y_{v}})\rVert\lVert\sum\limits_{u\in\mathcal{S}}\!\!\nabla_{\boldsymbol{\theta}_{l}}l(f_{\boldsymbol{\theta}_{l}^{t}}{(u)},{y_{u}})\rVert}\right),
$
}
\end{equation}
where $\boldsymbol{\theta}_{l, t}$ represents the parameter of the $l$-th layer at epoch $t$. The gradient matching achieves the purpose of parameter matching by mimicking the gradient descent at each step. The trajectory matching loss is formulated as
\begin{equation}
\label{ssy1129:TM}
\underset{\mathcal{S}}{\min}\sum\limits_{l=1}^{L}\sum\limits_{t=1}^{T}\left\lVert\boldsymbol{\theta}^{t+p}_{l,\mathcal{T}}-\boldsymbol{\theta}^{t+q}_{l,\mathcal{S}}\right\rVert^2,
\end{equation}
where $\boldsymbol{\theta}^{t+p}_{l,\mathcal{T}}$ updated with $\mathcal{T}$ for $p$ steps and $\boldsymbol{\theta}^{t+q}_{l,\mathcal{S}}$ updated with $\mathcal{S}$ for $q$ steps originate from the same parameter $\boldsymbol{\theta}_{l}^{t}$. 
\begin{blueproposition}
\label{ssy1129:revisit_PM}
Parameter matching schemes are essentially to maximize the sum of the dot products of the gradients associated with $\mathcal{T}$ and $\mathcal{S}$ at different checkpoints $t$, with a regularization term that penalizes the magnitude of the gradient associated with the trainable $\mathcal{S}$, i.e., $\underset{\mathcal{S}}{\max}\sum\limits_{l=1}^{L}\sum\limits_{t=1}^{T}\sum\limits_{v\in\mathcal{T}}\!\nabla_{\boldsymbol{\theta}_{l}}l(f_{\boldsymbol{\theta}_{l}^{t}}{(v)},{y_{v}})^{\top}\!\sum\limits_{u\in\mathcal{S}}\!\nabla_{\boldsymbol{\theta}_{l}}l(f_{\boldsymbol{\theta}_{l}^{t}}{(u)},{y_{u}})-\lambda_{\rm{reg}}\lVert\sum\limits_{u\in\mathcal{S}}\nabla_{\boldsymbol{\theta}_{l}}l(f_{\boldsymbol{\theta}_{l}^{t}}{(u)},{y_{u}})\rVert$.
\end{blueproposition} 

\begin{proof} 
The gradient matching in Eq. (\ref{ssy1129:GM}) aims to maximize $\sum\limits_{v\in\mathcal{T}}\!\!\nabla_{\boldsymbol{\theta}_{l}}l(f_{\boldsymbol{\theta}_{l}^{t}}{(v)},{y_{v}})^{\top}\!\!\sum\limits_{u\in\mathcal{S}}\nabla_{\boldsymbol{\theta}_{l}}l(f_{\boldsymbol{\theta}_{l}^{t}}{(u)},{y_{u}})$ while constraining the growth of $\lVert\sum\limits_{u\in\mathcal{S}}\nabla_{\boldsymbol{\theta}_{l}}l(f_{\boldsymbol{\theta}_{l}^{t}}{(u)},{y_{u}})\rVert$ in the denominator (ignoring the constant and the term $\lVert\sum\limits_{v\in\mathcal{T}}\!\!\nabla_{\boldsymbol{\theta}_{l}}l(f_{\boldsymbol{\theta}_{l}^{t}}{(v)},{y_{v}})\rVert$ unrelated to the trainable $\mathcal{S}$).
For the trajectory matching process, we can further express Eq. (\ref{ssy1129:TM}) as
\begin{equation}
\label{ssy1129:TM_further}
\begin{aligned}
&{\min}\sum\limits_{l=1}^{L}\sum\limits_{t=1}^{T}\Bigg\lVert\boldsymbol{\theta}_{l}^{t}-\sum_{k=0}^{p-1}\sum_{v\in\mathcal{T}}\nabla_{\boldsymbol{\theta}_{l}}l(f_{\boldsymbol{\theta}_{l}^{t+k}}{(v)},{y_{v}})\\&\quad\quad\quad\quad\quad\quad\quad\quad\quad\quad-\boldsymbol{\theta}_{l}^{t}+\sum_{k=0}^{q-1}\sum_{u\in\mathcal{S}}\nabla_{\boldsymbol{\theta}_{l}}l(f_{\boldsymbol{\theta}_{l}^{t+k}}{(u)},{y_{u}})\Bigg\rVert^2\\
&\Leftrightarrow {\min}\sum\limits_{l=1}^{L}\sum\limits_{t=1}^{T}\left\lVert p\bar{\mathbf{g}}_{\mathcal{T}}-q\bar{\mathbf{g}}_{\mathcal{S}} \right\rVert^{2}\\
&\Leftrightarrow {\max}\sum\limits_{l=1}^{L}\sum\limits_{t=1}^{T}pq\bar{\mathbf{g}}_{\mathcal{T}}^{\top}\bar{\mathbf{g}}_{\mathcal{S}}-p^2\left\lVert \bar{\mathbf{g}}_{\mathcal{T}} \right\rVert^{2}-q^2\left\lVert \bar{\mathbf{g}}_{\mathcal{S}} \right\rVert^{2},
\end{aligned}
\end{equation}
where $\bar{\mathbf{g}}_{\mathcal{T}}=\frac{1}{p}\sum\limits_{k=0}^{p-1}\sum\limits_{v\in\mathcal{T}}\nabla_{\boldsymbol{\theta}_{l}}l(f_{\boldsymbol{\theta}_{l}^{t+k}}{(v)},{y_{v}})$ is the estimate of term $\sum\limits_{v\in\mathcal{T}}\!\!\nabla_{\boldsymbol{\theta}_{l}}l(f_{\boldsymbol{\theta}_{l}^{t}}{(v)},{y_{v}})$ by using the average gradients over the following $p$ steps (i.e., along the update trajectory from $t$ to $t+p$) on $\mathcal{T}$, $\bar{\mathbf{g}}_{\mathcal{S}}=\frac{1}{q}\sum\limits_{k=0}^{q-1}\sum\limits_{u\in\mathcal{S}}\nabla_{\boldsymbol{\theta}_{l}}l(f_{\boldsymbol{\theta}_{l}^{t+k}}{(u)},{y_{u}})$ is the estimate of term $\sum\limits_{v\in\mathcal{S}}\!\!\nabla_{\boldsymbol{\theta}_{l}}l(f_{\boldsymbol{\theta}_{l}^{t}}{(u)},{y_{u}})$ by using the average gradients over the following $q$ steps (i.e., update trajectory $t\rightarrow t+q$) on $\mathcal{S}$, and $q^2\left\lVert \bar{\mathbf{g}}_{\mathcal{S}} \right\rVert^{2}$ is a regularization term associated with $\mathcal{S}$. Ignoring constants and terms unrelated to the learnable $\mathcal{S}$, the optimization objective in Eq. (\ref{ssy1129:TM_further}) aligns with that in Proposition \ref{ssy1129:revisit_PM}.
\end{proof}

We can observe some interesting coincidences if we consider $\mathcal{T}$ as $\mathcal{G}^{\rm{e}}$ (i.e., use $\mathcal{T}$ as the evaluation set for influence estimation), and $\mathcal{S}$ as $\mathcal{G}^{\rm{s}}$. By comparing the optimization goal in Proposition \ref{ssy1129:revisit_PM} and that in Eq. (\ref{ssy1129:restrict_loss_block}), we can observe that the denominator in Eq. (\ref{ssy1129:restrict_loss_block}), which imposes a constraint on $\epsilon$, serves a similar purpose to the regularization term in Proposition \ref{ssy1129:revisit_PM}. Therefore, in the following section, we will focus on exploring the equivalence between $\underset{\mathcal{S}}{\max}\sum\limits_{l=1}^{L}\sum\limits_{t=1}^{T}\sum\limits_{v\in\mathcal{T}}\!\nabla_{\boldsymbol{\theta}_{l}}l(f_{\boldsymbol{\theta}_{l}^{t}}{(v)},{y_{v}})^{\top}\!\sum\limits_{u\in\mathcal{S}}\!\nabla_{\boldsymbol{\theta}_{l}}l(f_{\boldsymbol{\theta}_{l}^{t}}{(u)},{y_{u}})$ and the numerator in Eq. (\ref{ssy1129:restrict_loss_block}).

\begin{table*}[h]
  \setlength{\tabcolsep}{3pt}
  \centering
  \caption{Performance of different methods with mean accuracy (\%) $\pm$ standard deviation. Bold indicates the proposed methods.}
  \label{ssy1129:performance}
  \resizebox{0.86\textwidth}{!}{
    \begin{tabular}{c|>{\centering\arraybackslash}p{2cm}|cccccccc|cc}
    \toprule[1.2pt]
    Dataset & Ratio ($r$) & Random & \textbf{Random$_{\textbf {Inf}}$} & Kcenter & \textbf{Kcenter$_{\textbf {Inf}}$} & Herding & \textbf{Herding$_{\textbf {Inf}}$} & Cent-d & \textbf{Cent-d$_{\textbf {Inf}}$} & Original \\
    \midrule[1.2pt]
    \multirow{3}[2]{*}{Cora} & \small 5.20\%$\rightarrow$2.60\% & 71.8$_{\pm2.2}$ & \textbf{75.2$_{\pm0.6}$} & 71.1$_{\pm1.3}$ & \textbf{75.3$_{\pm1.0}$} & 73.4$_{\pm1.4}$ & \textbf{75.5$_{\pm1.1}$} & 71.0$_{\pm0.1}$ & \textbf{74.7$_{\pm1.0}$} & \multirow{3}[2]{*}{81.2$_{\pm0.2}$} \\
          & \small 5.20\%$\rightarrow$1.30\% & 63.5$_{\pm3.8}$ & \textbf{74.2$_{\pm1.2}$} & 56.7$_{\pm3.0}$ & \textbf{74.4$_{\pm2.0}$} & 66.7$_{\pm2.5}$ & \textbf{74.6$_{\pm1.9}$} & 56.9$_{\pm0.2}$ & \textbf{75.0$_{\pm1.8}$} &  \\
          & \small 2.60\%$\rightarrow$1.30\% & 58.2$_{\pm5.9}$ & \textbf{71.0$_{\pm1.6}$} & 60.2$_{\pm4.8}$ & \textbf{71.9$_{\pm0.5}$} & 67.9$_{\pm1.5}$ & \textbf{72.7$_{\pm1.6}$} & 66.4$_{\pm0.1}$ & \textbf{74.8$_{\pm0.8}$} &  \\
    \midrule
    \multirow{3}[2]{*}{Citeseer} & \small 3.60\%$\rightarrow$1.80\% & 64.0$_{\pm1.8}$ & \textbf{69.8$_{\pm0.4}$} & 60.3$_{\pm2.3}$ & \textbf{69.6$_{\pm0.5}$} & 63.9$_{\pm1.1}$ & \textbf{69.3$_{\pm0.5}$} & 63.7$_{\pm0.1}$ & \textbf{69.6$_{\pm1.0}$} & \multirow{3}[2]{*}{71.7$_{\pm0.1}$} \\
          & \small 3.60\%$\rightarrow$0.90\% & 54.6$_{\pm4.6}$ & \textbf{69.4$_{\pm0.4}$} & 37.3$_{\pm3.0}$ & \textbf{68.9$_{\pm1.4}$} & 54.5$_{\pm1.3}$ & \textbf{68.9$_{\pm1.1}$} & 52.2$_{\pm0.1}$ & \textbf{69.6$_{\pm0.2}$} &  \\
          & \small 1.80\%$\rightarrow$0.90\% & 52.5$_{\pm3.3}$ & \textbf{64.5$_{\pm2.0}$} & 43.4$_{\pm5.5}$ & \textbf{61.6$_{\pm1.9}$} & 61.1$_{\pm2.6}$ & \textbf{66.8$_{\pm0.8}$} & 57.3$_{\pm0.1}$ & \textbf{64.1$_{\pm1.6}$} &  \\
    \midrule
    \multirow{3}[2]{*}{Pubmed} & \small 0.30\%$\rightarrow$0.15\% & 71.5$_{\pm2.5}$ & \textbf{76.4$_{\pm0.7}$} & 75.1$_{\pm0.9}$ & \textbf{77.0$_{\pm0.9}$} & 72.7$_{\pm0.7}$ & \textbf{77.3$_{\pm0.3}$} & 72.3$_{\pm0.1}$ & \textbf{76.4$_{\pm0.9}$} & \multirow{3}[2]{*}{78.6$_{\pm0.2}$} \\
          & \small 0.30\%$\rightarrow$0.08\% & 65.2$_{\pm7.0}$ & \textbf{76.1$_{\pm0.9}$} & 66.3$_{\pm2.6}$ & \textbf{76.4$_{\pm1.5}$} & 70.3$_{\pm1.1}$ & \textbf{76.5$_{\pm0.9}$} & 66.0$_{\pm0.1}$ & \textbf{76.6$_{\pm0.7}$} &  \\
          & \small 0.15\%$\rightarrow$0.08\% & 67.8$_{\pm2.6}$ & \textbf{73.2$_{\pm1.7}$} & 67.6$_{\pm1.9}$ & \textbf{72.2$_{\pm1.8}$} & 71.4$_{\pm1.4}$ & \textbf{76.4$_{\pm1.7}$} & 65.0$_{\pm0.2}$ & \textbf{72.5$_{\pm1.1}$} &  \\
    \midrule
    \multirow{3}[2]{*}{Ogbn-arxiv} & \small 0.50\%$\rightarrow$0.05\% & 43.3$_{\pm1.5}$ & \textbf{58.2$_{\pm1.1}$} & 45.4$_{\pm1.5}$ & \textbf{55.4$_{\pm1.5}$} & 50.7$_{\pm1.2}$ & \textbf{58.7$_{\pm0.9}$} & 43.9$_{\pm0.1}$ & \textbf{52.4$_{\pm1.7}$} & \multirow{3}[2]{*}{71.4$_{\pm0.1}$} \\
          & \small 0.50\%$\rightarrow$0.25\% & 56.1$_{\pm1.3}$ & \textbf{58.2$_{\pm1.3}$} & 55.5$_{\pm1.0}$ & \textbf{57.7$_{\pm1.3}$} & 57.0$_{\pm1.2}$ & \textbf{57.1$_{\pm0.4}$} & 38.5$_{\pm0.4}$ & \textbf{47.0$_{\pm0.6}$} &  \\
          & \small 0.25\%$\rightarrow$0.05\% & 43.3$_{\pm2.4}$ & \textbf{55.3$_{\pm1.1}$} & 42.7$_{\pm2.7}$ & \textbf{52.4$_{\pm1.8}$} & 51.4$_{\pm2.3}$ & \textbf{57.1$_{\pm0.9}$} & 38.8$_{\pm0.2}$ & \textbf{46.9$_{\pm2.6}$} &  \\
    \midrule
    \multirow{3}[2]{*}{Flickr} & \small 1.00\%$\rightarrow$0.50\% & 43.4$_{\pm0.9}$ & \textbf{44.1$_{\pm0.8}$} & 42.9$_{\pm0.8}$ & \textbf{43.5$_{\pm0.9}$} & 43.8$_{\pm0.8}$ & \textbf{44.0$_{\pm0.9}$} & 43.4$_{\pm0.1}$ & \textbf{43.8$_{\pm0.4}$} & \multirow{3}[2]{*}{47.2$_{\pm0.1}$} \\
          & \small 1.00\%$\rightarrow$0.10\% & 40.6$_{\pm1.2}$ & \textbf{41.9$_{\pm0.3}$} & 39.5$_{\pm1.0}$ & \textbf{42.9$_{\pm0.9}$} & 42.5$_{\pm0.9}$ & \textbf{42.5$_{\pm1.0}$} & 42.7$_{\pm0.1}$ & \textbf{42.9$_{\pm0.7}$} &  \\
          & \small 0.50\%$\rightarrow$0.10\% & 40.6$_{\pm1.8}$ & \textbf{42.2$_{\pm1.3}$} & 40.3$_{\pm1.7}$ & \textbf{41.5$_{\pm0.8}$} & 41.8$_{\pm1.4}$ & \textbf{41.9$_{\pm1.2}$} & 41.6$_{\pm0.1}$ & \textbf{42.7$_{\pm1.2}$} &  \\
    \midrule[1.2pt]
          % &       &       &       &       &       &       &       &       &       &  \\
    \multicolumn{11}{c}{}\\
    \midrule[1.2pt]
    Dataset & Ratio ($r$) & GCSNTK & \textbf{GCSNTK$_{\textbf {Inf}}$} & GCond & \textbf{GCond$_{\textbf {Inf}}$} & SGDD  & \textbf{SGDD$_{\textbf {Inf}}$} & SFGC  & \textbf{SFGC$_{\textbf {Inf}}$} & Original \\
    \midrule[1.2pt]
    \multirow{3}[2]{*}{Cora} & \small 5.20\%$\rightarrow$2.60\% & 77.3$_{\pm1.5}$ & \textbf{78.3$_{\pm1.8}$} & 71.8$_{\pm5.0}$ & \textbf{78.7$_{\pm2.3}$} & 73.8$_{\pm2.8}$ & \textbf{78.6$_{\pm0.8}$} & 79.8$_{\pm0.4}$ & \textbf{81.1$_{\pm0.8}$} & \multirow{3}[2]{*}{81.2$_{\pm0.2}$} \\
          & \small 5.20\%$\rightarrow$1.30\% & 74.6$_{\pm2.5}$ & \textbf{77.6$_{\pm2.5}$} & 69.8$_{\pm6.1}$ & \textbf{74.1$_{\pm2.6}$} & 72.6$_{\pm2.4}$ & \textbf{76.0$_{\pm2.2}$} & 77.5$_{\pm0.8}$ & \textbf{80.1$_{\pm1.1}$} &  \\
          & \small 2.60\%$\rightarrow$1.30\% & 76.9$_{\pm0.4}$ & \textbf{79.3$_{\pm1.7}$} & 75.0$_{\pm1.3}$ & \textbf{77.9$_{\pm1.5}$} & 77.2$_{\pm0.5}$ & \textbf{78.1$_{\pm1.0}$} & 79.1$_{\pm0.2}$ & \textbf{81.7$_{\pm0.9}$} &  \\
    \midrule
    \multirow{3}[2]{*}{Citeseer} & \small 3.60\%$\rightarrow$1.80\% & 68.5$_{\pm1.3}$ & \textbf{69.9$_{\pm1.0}$} & 62.6$_{\pm3.8}$ & \textbf{69.4$_{\pm1.7}$} & 67.5$_{\pm5.5}$ & \textbf{70.6$_{\pm1.1}$} & 67.2$_{\pm0.5}$ & \textbf{70.6$_{\pm0.4}$} & \multirow{3}[2]{*}{71.7$_{\pm0.1}$} \\
          & \small 3.60\%$\rightarrow$0.90\% & 63.7$_{\pm1.6}$ & \textbf{64.8$_{\pm2.0}$} & 63.5$_{\pm1.9}$ & \textbf{66.4$_{\pm2.5}$} & 67.6$_{\pm5.2}$ & \textbf{67.7$_{\pm2.6}$} & 63.0$_{\pm0.4}$ & \textbf{70.4$_{\pm0.4}$} &  \\
          & \small 1.80\%$\rightarrow$0.90\% & 68.2$_{\pm1.6}$ & \textbf{70.5$_{\pm0.6}$} & 67.5$_{\pm3.1}$ & \textbf{68.3$_{\pm2.4}$} & 66.2$_{\pm6.9}$ & \textbf{67.8$_{\pm3.0}$} & 68.1$_{\pm0.9}$ & \textbf{69.3$_{\pm0.8}$} &  \\
    \midrule
    \multirow{3}[2]{*}{Pubmed} & \small 0.30\%$\rightarrow$0.15\% & 74.8$_{\pm1.1}$ & \textbf{75.0$_{\pm0.4}$} & 77.2$_{\pm0.8}$ & \textbf{78.0$_{\pm0.5}$} & 76.1$_{\pm1.2}$ & \textbf{76.7$_{\pm1.2}$} & 78.6$_{\pm0.8}$ & \textbf{79.5$_{\pm0.3}$} & \multirow{3}[2]{*}{78.6$_{\pm0.2}$} \\
          & \small 0.30\%$\rightarrow$0.08\% & 67.7$_{\pm3.9}$ & \textbf{69.4$_{\pm1.3}$} & 77.4$_{\pm1.2}$ & \textbf{78.0$_{\pm0.4}$} & 75.0$_{\pm3.6}$ & \textbf{77.2$_{\pm2.5}$} & 78.0$_{\pm0.9}$ & \textbf{79.3$_{\pm0.4}$} &  \\
          & \small 0.15\%$\rightarrow$0.08\% & 71.6$_{\pm3.3}$ & \textbf{75.4$_{\pm0.5}$} & 77.9$_{\pm0.9}$ & \textbf{78.2$_{\pm0.4}$} & 77.4$_{\pm0.5}$ & \textbf{76.9$_{\pm1.5}$} & 73.5$_{\pm1.6}$ & \textbf{77.1$_{\pm0.3}$} &  \\
    \midrule
    \multirow{3}[2]{*}{Ogbn-arxiv} & \small 0.50\%$\rightarrow$0.05\% & 43.7$_{\pm0.5}$ & \textbf{45.7$_{\pm0.5}$} & 48.8$_{\pm2.0}$ & \textbf{50.3$_{\pm2.8}$} & 44.0$_{\pm1.0}$ & \textbf{43.6$_{\pm0.6}$} & 57.0$_{\pm0.2}$ & \textbf{62.0$_{\pm0.4}$} & \multirow{3}[2]{*}{71.4$_{\pm0.1}$} \\
          & \small 0.50\%$\rightarrow$0.25\% & 54.6$_{\pm1.9}$ & \textbf{61.7$_{\pm0.2}$} & 58.5$_{\pm1.5}$ & \textbf{60.0$_{\pm2.3}$} & 55.4$_{\pm3.4}$ & \textbf{56.2$_{\pm2.6}$} & 65.0$_{\pm0.3}$ & \textbf{64.9$_{\pm0.3}$} &  \\
          & \small 0.25\%$\rightarrow$0.05\% & 46.9$_{\pm0.9}$ & \textbf{50.8$_{\pm0.2}$} & 48.5$_{\pm1.7}$ & \textbf{51.0$_{\pm3.2}$} & 47.7$_{\pm2.0}$ & \textbf{47.9$_{\pm3.1}$} & 58.9$_{\pm0.3}$ & \textbf{62.9$_{\pm0.3}$} &  \\
    \midrule
    \multirow{3}[2]{*}{Flickr} & \small 1.00\%$\rightarrow$0.50\% & 41.8$_{\pm1.8}$ & \textbf{45.4$_{\pm0.1}$} & 45.5$_{\pm0.3}$ & \textbf{46.3$_{\pm0.6}$} & 43.0$_{\pm1.2}$ & \textbf{46.1$_{\pm0.4}$} & 45.6$_{\pm0.3}$ & \textbf{46.3$_{\pm0.2}$} & \multirow{3}[2]{*}{47.2$_{\pm0.1}$} \\
          & \small 1.00\%$\rightarrow$0.10\% & 40.9$_{\pm2.1}$ & \textbf{44.0$_{\pm0.1}$} & 44.9$_{\pm1.0}$ & \textbf{45.0$_{\pm0.8}$} & 42.6$_{\pm0.9}$ & \textbf{44.9$_{\pm0.9}$} & 43.8$_{\pm0.5}$ & \textbf{45.1$_{\pm0.4}$} &  \\
          & \small 0.50\%$\rightarrow$0.10\% & 38.7$_{\pm3.6}$ & \textbf{43.5$_{\pm0.4}$} & 44.1$_{\pm1.5}$ & \textbf{45.1$_{\pm1.3}$} & 41.5$_{\pm2.4}$ & \textbf{44.6$_{\pm0.8}$} & 43.4$_{\pm0.7}$ & \textbf{43.7$_{\pm0.6}$} &  \\
    \bottomrule[1.2pt]
    \end{tabular}%
    }
\end{table*}

\vspace{3.8pt}
\noindent \textbf{\ding{183} Parameter Matching as an Influence Maximization}
Recalling the previous definitions of $\mathcal{G}^{\prime\prime}$ and $\mathcal{G}^{e}$, the ideal influence~\cite{DBLP:conf/nips/PruthiLiu20} of node $u$ $\in\mathcal{G}^{\prime\prime}$ is the reduction in the model's loss on the evaluation set $\mathcal{G}^{e}$ when the model is trained using this node $u$:
\begin{equation}
\label{ssy1129:ideal_inf}
\begin{aligned}
\mathcal{IF}_{\text{ideal}}(u) &= \sum_{v^{\rm{e}}\in\mathcal{V}^{\rm{e}}}l(f_{\boldsymbol{\theta}^{1}}{(v^{\rm{e}})},{y^{\rm{e}}_{v^{\rm{e}}}})-l(f_{\boldsymbol{\theta}^{\rm{T+1}}}{(v^{\rm{e}})},{y^{\rm{e}}_{v^{\rm{e}}}})\\
&=\sum_{t=1}^{T}\sum_{v^{\rm{e}}\in\mathcal{V}^{\rm{e}}}l(f_{\boldsymbol{\theta}^{t}}{(v^{\rm{e}})},{y^{\rm{e}}_{v^{\rm{e}}}})-l(f_{\boldsymbol{\theta}^{t+1}}{(v^{\rm{e}})},{y^{\rm{e}}_{v^{\rm{e}}}}),
\end{aligned}
\end{equation}
where $\boldsymbol{\theta}^{1}$ is the initial parameter before training, and $\boldsymbol{\theta}^{T\rm{+1}}$ is the parameter after training ${T}$ epochs with $u$. Considering the typically small step sizes in parameter updates during training, the loss change in Eq. (\ref{ssy1129:ideal_inf}) can be estimated using the first-order Taylor expansion:
\begin{equation}
\label{ssy1129:ideal_inf_1_order}
\begin{aligned}
\mathcal{IF}_{\text{ideal}}(u) &=\sum_{t=1}^{ T}\sum_{v^{\rm{e}}\in\mathcal{V}^{\rm{e}}}-\nabla_{\boldsymbol{\theta}} l(f_{\boldsymbol{\theta}^{t}}{(v^{\rm{e}})},{y^{\rm{e}}_{v^{\rm{e}}}})(\boldsymbol{\theta}^{t+1}-\boldsymbol{\theta}^{t}).
\end{aligned}
\end{equation}
In practice, we typically train the network in a batch manner rather than with a single sample. Given that the gradient descent is employed to update parameters using batch $\mathcal{G}^{\prime\prime}$, an extension of the Eq. (\ref{ssy1129:ideal_inf_1_order}) to the batch setting is:
\begin{equation}
\label{ssy1129:ideal_inf_1_order_further}
\begin{aligned}
\mathcal{IF}(\mathcal{G}^{\prime\prime})=\sum_{t=1}^{ T}\sum_{v^{\rm{e}}\in\mathcal{V}^{\rm{e}}}&\alpha\nabla_{\boldsymbol{\theta}} l(f_{\boldsymbol{\theta}^{t}}{(v^{\rm{e}})},{y^{\rm{e}}_{v^{\rm{e}}}})^{\top}\!\!\!\!\sum_{u\in\mathcal{V}^{\prime\prime}}\nabla_{\boldsymbol{\theta}} l(f_{\boldsymbol{\theta}^{t}}{(u)}, y_{{u}}^{\prime\prime}),
\end{aligned}
\end{equation}
where $\alpha$ is the learning rate in the optimization process. Divide the model parameter $\boldsymbol{\theta}$ into $L$ parts according to different layers, and the influence maximization can ultimately be written as
$\underset{\mathcal{G}_{s}}{\max}\sum\limits_{l=1}^{L}\!\sum\limits_{t=1}^{ T}\!\sum\limits_{v^{\rm{e}}\in\mathcal{V}^{\rm{e}}}\!\!\!\nabla_{\boldsymbol{\theta}_{l}}l(f_{\boldsymbol{\theta}_{l}^{t}}{(v^{\rm{e}})},{y^{\rm{e}}_{v^{\rm{e}}}})^{\top}\!\!\!\sum\limits_{u\in\mathcal{V}^{\rm{s}}}\!\!\!\nabla_{\boldsymbol{\theta}_{l}} l(f_{\boldsymbol{\theta}_{l}^{t}}{(u)}, y_{{u}}^{\rm{s}})$ with $\mathcal{G}^{\rm{s}}_{\rm{init}}=\mathcal{G}^{\prime\prime}$. Combining Proposition \ref{ssy1129:revisit_PM}, we can conclude that the parameter matching is a first-order approximation of the influence maximization (by simply replacing $\mathcal{T}$ and $\mathcal{S}$ with $\mathcal{V}^{\rm{e}}$ and $\mathcal{V}^{\rm{s}}$, respectively).

\vspace{3.8pt}
\noindent \textbf{\ding{184} Theoretical Analysis} We have revealed the coincidence between the dominant parameter matching paradigm and the proposed influence maximization, demonstrating that the parameter matching paradigm can be viewed as a first-order approximation of influence maximization. In this section, we will provide a theoretical analysis of the discrepancies introduced by this first-order approximation.
\begin{blueproposition} \label{ssy1129:error_bound}
    Assume that the modulus of the network gradient and the damping coefficient $\lambda$ are both bounded by some finite positive constants, then we can derive that the difference between $\sum\limits_{l=1}^{L}\!\sum\limits_{v^{\rm{e}}\in\mathcal{V}^{\rm{e}}}\!\!\!\nabla_{\boldsymbol{\theta}_{l}} l(f_{\boldsymbol{\theta}_{l}^{*}}{(v^{\rm{e}})},{y^{\rm{e}}_{v^{\rm{e}}}})^{\top}\mathbf{H}^{-1}_{\mathcal{G}^{\prime}}(\boldsymbol{\theta}_{l}^{*})\!\!\!\sum\limits_{u\in\mathcal{V}^{\rm{s}}}\!\!\!\nabla_{\boldsymbol{\theta}_{l}}l(f_{\boldsymbol{\theta}_{l}^{*}}{(u)},{y^{\prime\prime}_{u}})$ and its first-order approximation (obtained through the parameter matching) $\sum\limits_{l=1}^{L}\sum\limits_{t=1}^{T}\sum\limits_{v^{\rm{e}}\in\mathcal{V}^{\rm{e}}}\nabla_{\boldsymbol{\theta}_{l}}l(f_{\boldsymbol{\theta}_{l}^{t}}{(v^{\rm{e}})},{y^{\rm{e}}_{v^{\rm{e}}}})^{\top}\!\!\sum\limits_{u\in\mathcal{V}^{\rm{s}}}\nabla_{\boldsymbol{\theta}_{l}} l(f_{\boldsymbol{\theta}_{l}^{t}}{(u)}, y_{{u}}^{\rm{s}})$ is bounded by $O(\sum\limits_{l=1}^{L}N_l^2)$.
\end{blueproposition} 

\begin{proof} 
The proof is presented in the Appendix \ref{ssy1129:proof_33}.
\end{proof}

The derived bound in Proposition \ref{ssy1129:error_bound} essentially characterizes the gap between the proposed influence-function-based method and the standard first-order approximation. Importantly, this gap offers theoretical guarantees for the superiority of our approach.

\section{Experiments}
\subsection{Experimental Setup}
\label{ssy1129:experimental_setup}
\vspace{1pt}
\noindent \textbf{$\bullet$ Datasets} Experiments are conducted on five real-world graph datasets: Cora, Citeseer, Pubmed \cite{DBLP:conf/iclr/Thomas16}, Ogbn-arxiv \cite{arxiv:HuFey20}, and Flickr \cite{DBLP:conf/iclr/ZengZhou20}. We utilize the public splits and setups for all datasets. The ratio $r$, following \cite{DBLP:conf/iclr/JinZhao22}, is defined as the ratio between the number of nodes in the synthesized graph and that in the original graph. More details about the experimental setup can be found in the Appendix \ref{ssy1129:dataset_detail_app}. Due to space limitations, the scalability tests on larger datasets are provided in Appendix \ref{ssy1129:res_runtime_app}.

\vspace{1pt}
\noindent \textbf{$\bullet$ Baselines} Since there is still a lack of work on slimmable graph condensation, we adapt traditional graph reduction baselines to our setting for comparison. The selected baselines are from the following two categories: (1) Coreset selection methods, including Random, Herding \cite{DBLP:conf/icml/Welling09}, K-Center \cite{FarahaniHekmatfar09, DBLP:conf/iclr/SenerSavarese18}, and Cent-d \cite{DBLP:conf/www/CaoDeng24}; (2) Dataset condensation methods, including SFGC \cite{DBLP:conf/nips/ZhengZhang23}, GCond \cite{DBLP:conf/iclr/JinZhao22}, SGDD \cite{DBLP:conf/nips/YangWang23}, and GCSNTK \cite{DBLP:conf/www/WangFan24}.

\vspace{1pt}
% \noindent \textbf{$\bullet$ Evaluation Protocol} For the sake of fairness, we apply the following two-step pipeline for each method to evaluate the quality of synthetic data under the slimmable graph condensation setting: (1) Distillation step, where we apply the distillation methods in the previously reduced graph according to the Eq. (\ref{ssy1129:problem_formulation}); (2) Evaluation step, where we train GNNs on the synthetic data obtained in the distillation step, and then evaluate their performance on a test set of the original graph. More details can be seen in the Appendix \ref{ssy1129:exp_details_app}.
\noindent \textcolor{black}{\textbf{$\bullet$ Evaluation Protocol} For base method $M$, $M^{\rm S}$ re-condenses the previously condensed graph with $M$'s objective, while $M^{\rm S}_{\rm Inf}$ uses influence maximization. We train a GNN on each result and report node-classification accuracy on the original test split, selecting configurations on validation data. The condensation ratio is the number of nodes in the re-condensed graph divided by the number of nodes in the original graph. See Appendices~\ref{ssy1129:exp_details_app} and~\ref{ssy1129:protocol_app} for details.}

\begin{table*}
  \centering
  \caption{Transferability of different methods across GNNs.}
   \resizebox{0.86\textwidth}{!}{
    \begin{tabular}{C{2.1cm}C{1.2cm}C{1.2cm}C{1.2cm}C{1.2cm}C{1.2cm}C{1.35cm}C{1.2cm}C{1.2cm}C{1.1cm}C{1.5cm}}
    \toprule[1.2pt]
    Dataset & Method & GCN & SGC & APPNP & Cheby & GraphSage & GAT & Avg. ($\uparrow$)  & Std. ($\downarrow$) & Impro. ($\uparrow$)\\
    \midrule[1.2pt]
    \multirow{6}[2]{*}{\makecell[c]{Cora \\ \small{(5.20\%$\rightarrow$2.60\%)}}} & GCond & 72.6  & 72.7  & 73.0    & 73.4  & 74.1  & 73.1  & 73.2  & 0.5   & - \\
          & \textbf{GCond$_{\textbf {Inf}}$} & \textbf{79.1} & \textbf{78.3} & \textbf{78.2} & \textbf{74.1} & \textbf{74.8} & \textbf{74.9} & \textbf{76.6} & \textbf{2.2} & (+) \textbf{3.4}  \\
          & SGDD  & 74.2  & 74.1  & 74.7  & 75.0    & 75.9  & 76.3  & 75.0  & 0.9   & - \\
          & \textbf{SGDD$_{\textbf {Inf}}$} & \textbf{78.9} & \textbf{79.8} & \textbf{78.9} & \textbf{75.1} & \textbf{75.6} & \textbf{77} & \textbf{77.6} & \textbf{1.9} & (+) \textbf{2.6}  \\
          & SFGC  & 79.8  & 80    & 79.4  & 78.3  & 75.7  & 79.9  & 78.9  & 1.7   & - \\
          & \textbf{SFGC$_{\textbf {Inf}}$} & \textbf{81.2} & \textbf{81.3} & \textbf{80.5} & \textbf{79.3} & \textbf{78.2} & \textbf{79.1} & \textbf{79.9} & \textbf{1.3} & (+) \textbf{1.0}  \\
    \midrule
    \multirow{6}[2]{*}{\makecell[c]{Citeseer \\ \small (3.60\%$\rightarrow$1.80\%)}} & GCond & 62.2  & 62.5  & 61.6  & 63.0  & 66.7  & 63.5  & 63.2  & 1.8   & - \\
          & \textbf{GCond$_{\textbf {Inf}}$} & \textbf{69.5} & \textbf{69.7} & \textbf{70.3} & \textbf{62.3} & \textbf{65.9} & \textbf{62.3} & \textbf{66.7} & \textbf{3.7} & (+) \textbf{3.5} \\
          & SGDD  & 68.7  & 69.7  & 68.0  & 65.7  & 71.2  & 62.1  & 67.6  & 3.2   & - \\
          & \textbf{SGDD$_{\textbf {Inf}}$} & \textbf{70.8} & \textbf{70.2} & \textbf{71.1} & \textbf{69.6} & \textbf{70.7} & \textbf{64.8} & \textbf{69.5} & \textbf{2.4} & (+) \textbf{1.9} \\
          & SFGC  & 67.2  & 67.6  & 66.8  & 64.6  & 64.2  & 67.6  & 66.3  & 1.5   & - \\
          & \textbf{SFGC$_{\textbf {Inf}}$} & \textbf{70.5} & \textbf{70.8} & \textbf{70.5} & \textbf{68.9} & \textbf{68.8} & \textbf{71.0} & \textbf{70.1} & \textbf{1.0} & (+) \textbf{3.8} \\
    \midrule
    \multirow{6}[2]{*}{\makecell[c]{Pubmed \\ \small{(0.30\%$\rightarrow$0.15\%)}}} & GCond & 77.0  & 77.6  & 77.0  & 75.4  & 76.4  & 65.4  & 74.8  & 4.7   & - \\
          & \textbf{GCond$_{\textbf {Inf}}$} & \textbf{78.0} & \textbf{77.9} & \textbf{78.2} & \textbf{76.9} & \textbf{76.9} & \textbf{77.3} & \textbf{77.5} & \textbf{0.6} & (+) \textbf{2.7} \\
          & SGDD  & 76.0  & 76.7  & 75.8  & 74.4  & 74.7  & 75.1  & 75.5  & 0.8   & - \\
          & \textbf{SGDD$_{\textbf {Inf}}$} & \textbf{76.5} & \textbf{76.4} & \textbf{76.2} & \textbf{75.9} & \textbf{75.4} & \textbf{76.5} & \textbf{76.1} & \textbf{0.4} & (+) \textbf{0.6} \\
          & SFGC  & 78.6  & 79.0  & 79.0  & 77.9  & 77.0  & 78.1  & 78.3  & 0.8   & - \\
          & \textbf{SFGC$_{\textbf {Inf}}$} & \textbf{79.5} & \textbf{79.6} & \textbf{79.3} & \textbf{78.9} & \textbf{76.9} & \textbf{78.8} & \textbf{78.8} & \textbf{1.0} & (+) \textbf{0.5} \\
    \bottomrule[1.2pt]
    \end{tabular}%
    }
  \label{ssy1129:trans}%
\end{table*}%

\subsection{Comparison with Baselines}
In this section, we compare the proposed methods with their counterparts through experiments conducted across various compression ratios. The results are presented in Table \ref{ssy1129:performance}. For the sake of brevity, we use the abbreviation $\rm{{M}_{Inf}}$ to represent the influence-inspired slimmable graph condensation starting from the previously condensed graph generated by method $\rm{M}$ (more details can be seen in Eq. (\ref{ssy1129:problem_formulation})). As shown in Table \ref{ssy1129:performance}, the proposed influence-inspired methods demonstrate superiority over other methods in most cases. For example, the proposed $\rm{SFGC_{Inf}}$ achieves an average performance gain of $2.4\%$ compared to the second-best method $\rm{SFGC}$, primarily attributed to its better capability to estimate influence (as illustrated in Proposition 3.3). The proposed methods exhibit inferior performance in only a few instances. This may be attributed to the use of the Neumann series approximation in Eq. \eqref{sy1129:iter_gH}. Furthermore, it can be observed that some results obtained from networks trained on synthetic datasets generated by the proposed methods are comparable to those achieved by training with the original dataset. In experiments with the Pubmed, the network trained on a synthetic dataset with a compression rate of 0.08\% can achieve an accuracy of 79.3\%, surpassing the 78.6\% accuracy on the original dataset. This is mainly because condensation can eliminate redundancy and confusing elements that hinder downstream tasks, thereby enhancing performance \cite{DBLP:conf/nips/ZhengZhang23}. This phenomenon implies the potential of the slimmable graph condensation paradigm in resource-restricted scenarios, that is, achieving comparable performance while relying on significantly fewer resources \cite{DBLP:arxiv/SunLi26a,arxiv:SunLi26b}.

\subsection{Cross-architecture Transferability}
In this section, we assess the cross-architecture transferability of the synthetic graphs generated under the slimmable condensation setting, with a focus on the \textit{overall performance} of different models when trained on the condensed datasets. As shown in Table \ref{ssy1129:trans}, the proposed methods outperform their competitors in terms of average accuracy and exhibit relatively low variance. This phenomenon suggests that the condensed graphs produced by the proposed methods exhibit strong cross-architecture generalization across different GNN models. In other words, they do not merely overfit to a particular network design, such as the SGC employed during the slimmable condensation stage, but retain their effectiveness when transferred to other GNN architectures. Additional experimental results supporting this claim are provided in Appendix \ref{ssy1129:res_trans_app}.

\begin{figure}[htbp]
    \centering
    % 左侧内容
    \begin{minipage}{0.46\textwidth}
        \centering
        \includegraphics[width=\linewidth]{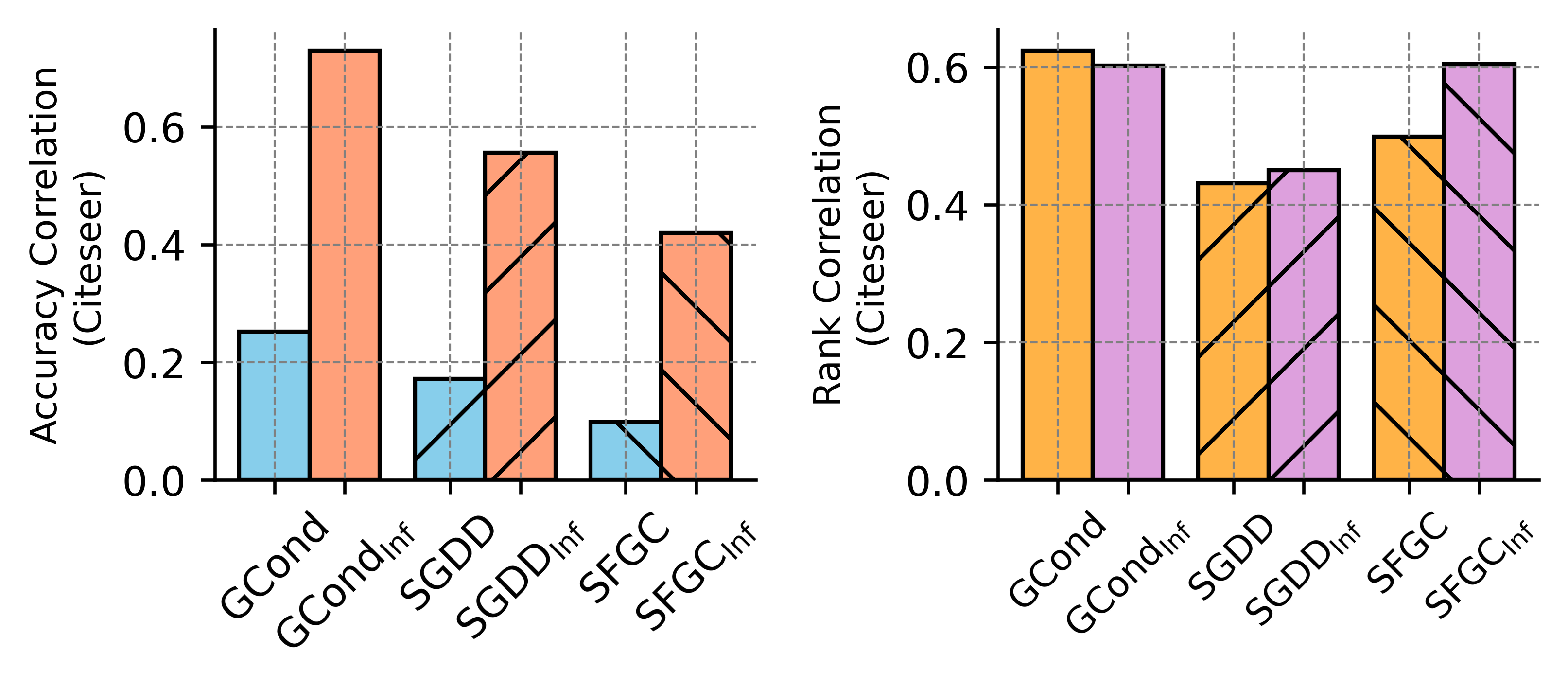}
        \includegraphics[width=\linewidth]{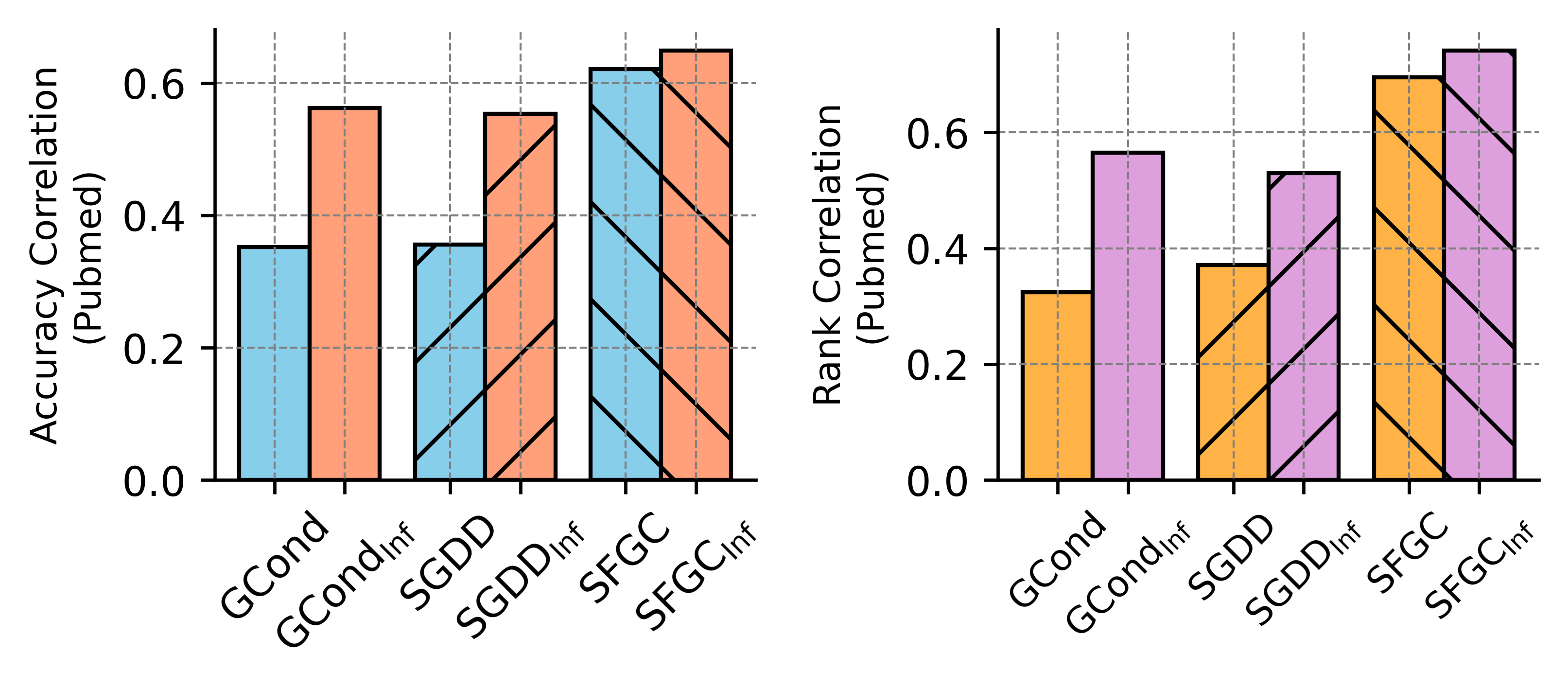}
        \caption{Correlation analysis of NAS.}
        \label{ssy1129:nas}
    \end{minipage}
\end{figure}

\subsection{Application on Neural Architecture Search}
\noindent In this section, we evaluate the performance of the proposed methods on NAS through accuracy correlation (Pearson correlation between the validation accuracies of the original graph and the condensed graph) and ranking correlation (Pearson correlation between the validation accuracy rankings of the original graph and the condensed graph). The NAS experiments are conducted with APPNP, which offers more diverse network structures compared to other GNNs (e.g., GCN). Experimental results of NAS on the Citeseer and Pubmed in Fig. \ref{ssy1129:nas} show that the influence-inspired slimmable graph condensation outperforms its counterparts in the majority of situations in terms of architecture search correlation. This indicates that the proposed methods can better align with the semantics of the original graph, thereby providing more effective guidance for the search of network architectures. More details about the application on NAS are provided in the Appendix \ref{ssy1129:res_nas_app}.

\subsection{Slimmable Paradigm Analysis}
\label{ssy1129:slimmable_analysis}
\begin{figure}[h]
    \centering
    \begin{minipage}{0.46\textwidth}
        \centering
        \includegraphics[width=\linewidth]{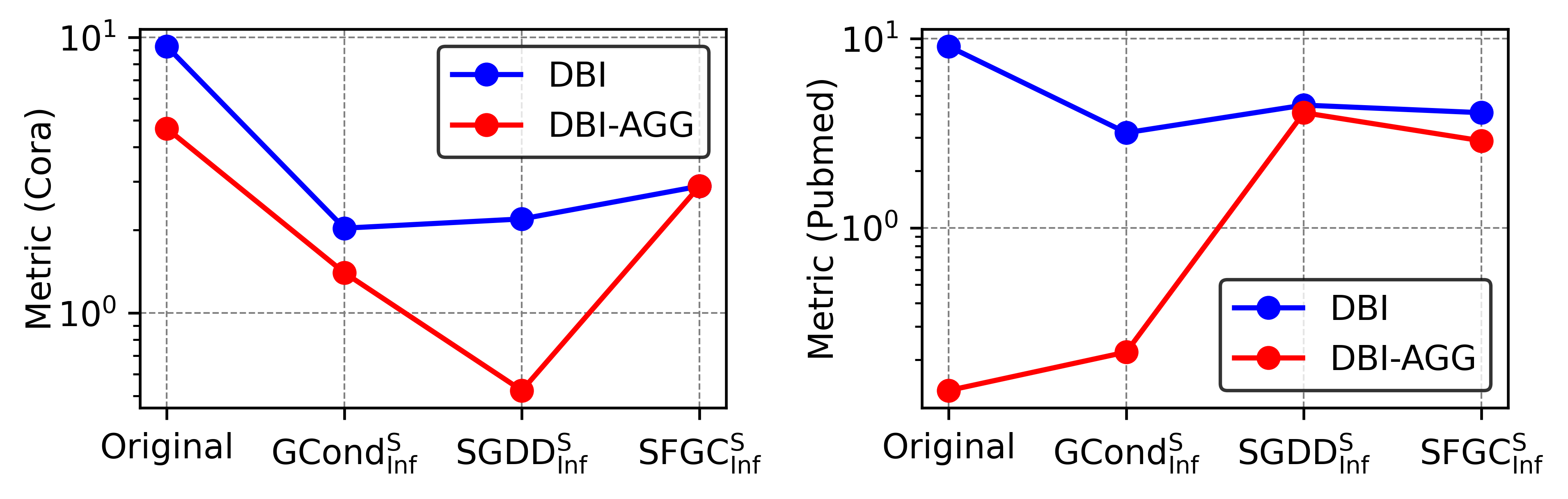}
        \caption{Property analysis of input graphs in classic and slimmable graph condensation.}
        \label{ssy1129:dbi}
    \end{minipage}
\end{figure}

\begin{figure}[h]
    \centering
    \begin{minipage}{0.5\textwidth}
        \includegraphics[width=\linewidth]{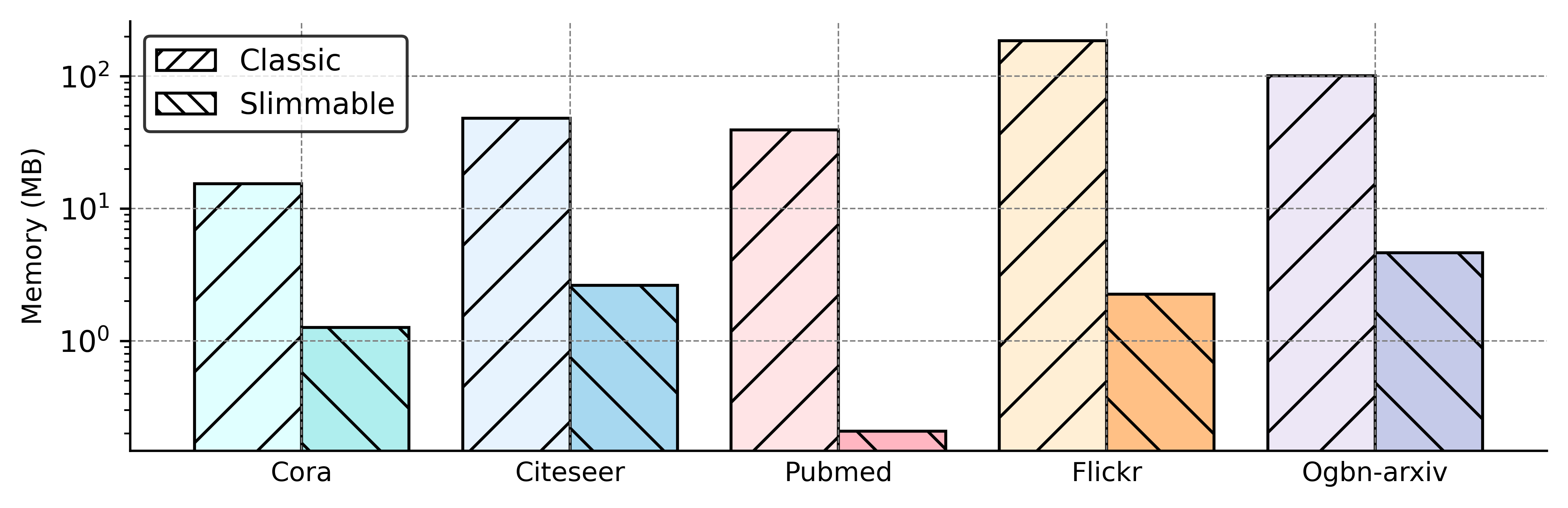}
        \caption{Memory usage analysis of classic and slimmable graph condensation.}
        \label{ssy1129:mem}
    \end{minipage}
\end{figure}

\begin{figure}
    \centering
    \begin{minipage}{0.4\textwidth} % 设置与左侧相同的高度
        \centering
        \vspace*{\fill} % 垂直居中调整
        \includegraphics[width=\linewidth]{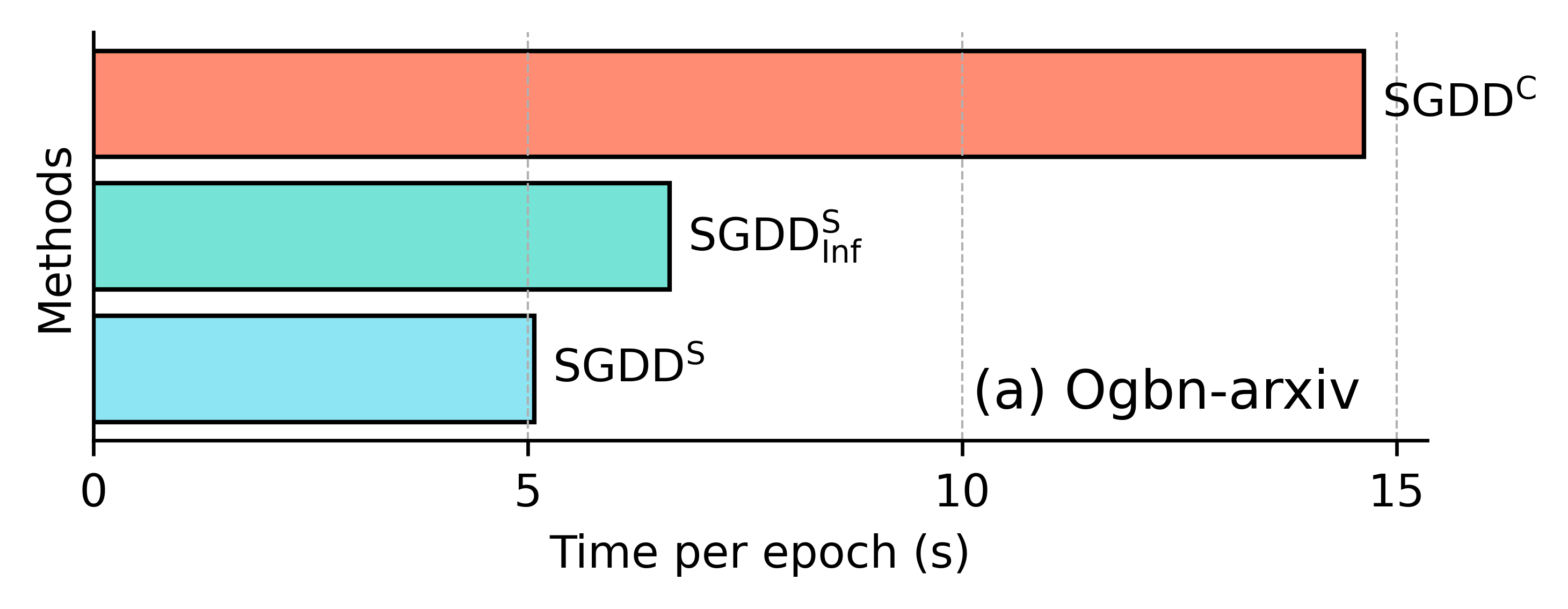}
        \vspace{6pt} % 调整两张图间的垂直间距
        \includegraphics[width=\linewidth]{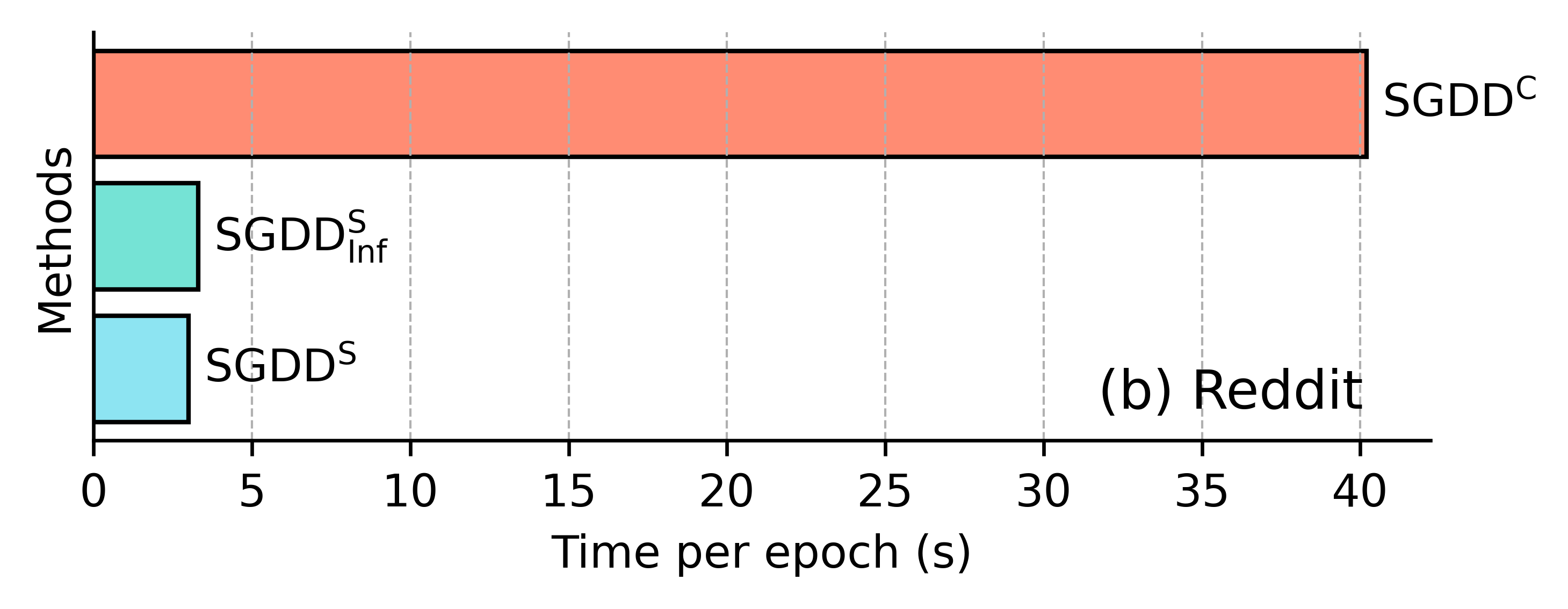}
        \caption{Running time analysis of classic and slimmable graph condensation.}
        \label{ssy1129:run_time_analysis}
        % \vspace*{\fill} % 垂直居中调整
    \end{minipage}
\end{figure}

% The proposed paradigm uses the condensed dataset instead of the raw dataset as input, effectively preventing the leakage of personal information contained in the original dataset. Properties of input graphs using the metric Davies-Bouldin Index (DBI) \cite{DaviesBouldin79} and its variant DBI-AGG \cite{arxiv:GongNi24} are shown in Fig. \ref{ssy1129:dbi}. More details about the graph property measurement are given in the Appendix \ref{ssy1129:res_runtime_app}. Fig. \ref{ssy1129:dbi} demonstrates a pronounced distinction in the properties of graphs used for model training under the classic and slimmable condensation paradigm, which aligns with our previous analysis. Additionally, the introduced paradigm contributes to a marked improvement in efficiency. Fig. \ref{ssy1129:mem} highlights the memory efficiency of the proposed methods. Under the proposed paradigm, memory consumption is reduced by several orders of magnitude, demonstrating a highly favorable trait for deployment in resource-constrained scenarios. The running time analysis on Ogbn-arxiv and Reddit is presented in Fig. \ref{ssy1129:run_time_analysis} (the superscripts $\rm{C}$ and $\rm{S}$ denote the classic and slimmable paradigm, respectively). The SGDD attains a maximum speedup of 10$\times$ under the proposed paradigm. More details about runtime analysis and scalability on the larger dataset Reddit are given in the Appendix \ref{ssy1129:res_runtime_app}.
\textcolor{black}{Once an initial condensed graph is available, the proposed paradigm performs all subsequent condensation directly on this graph without accessing the raw graph, thereby limiting the exposure of original samples. We use DBI~\cite{DaviesBouldin79} to characterize feature distributions and DBI-AGG~\cite{arxiv:GongNi24} to characterize feature--topology statistics. As shown in Fig.~\ref{ssy1129:dbi}, DBI and DBI-AGG differ substantially between the original graph used as input in the classic paradigm and the previously condensed graph used as input in the slimmable paradigm. Because the latter exposes markedly altered feature and topology statistics, inferring sensitive information about the original graph becomes more difficult. This result is further supported by the MIA experiments in Appendix~\ref{ssy1129:res_runtime_app}, where the slimmable paradigm consistently achieves lower attack success rates and thus stronger resistance to membership inference. Appendix~\ref{ssy1129:dbi_interpretation_app} provides further analysis of these results. The paradigm also substantially improves deployment efficiency. As shown in Fig.~\ref{ssy1129:mem}, it reduces memory consumption across all evaluated datasets, with the reduction exceeding two orders of magnitude on Pubmed. Fig.~\ref{ssy1129:run_time_analysis} further shows pronounced per-epoch speedups on Ogbn-arxiv and Reddit, and Appendix~\ref{ssy1129:res_runtime_app} reports up to 10$\times$ faster execution. These gains arise because subsequent condensation operates on a compact, previously condensed graph rather than the full original graph, making the paradigm well suited to adaptive deployment under constrained memory and latency budgets.}

\subsection{Ablation Study}
\begin{figure}[h]
    \begin{minipage}{0.5\textwidth} % 调整高度以匹配右侧总高度
        \centering
        \includegraphics[width=\linewidth]{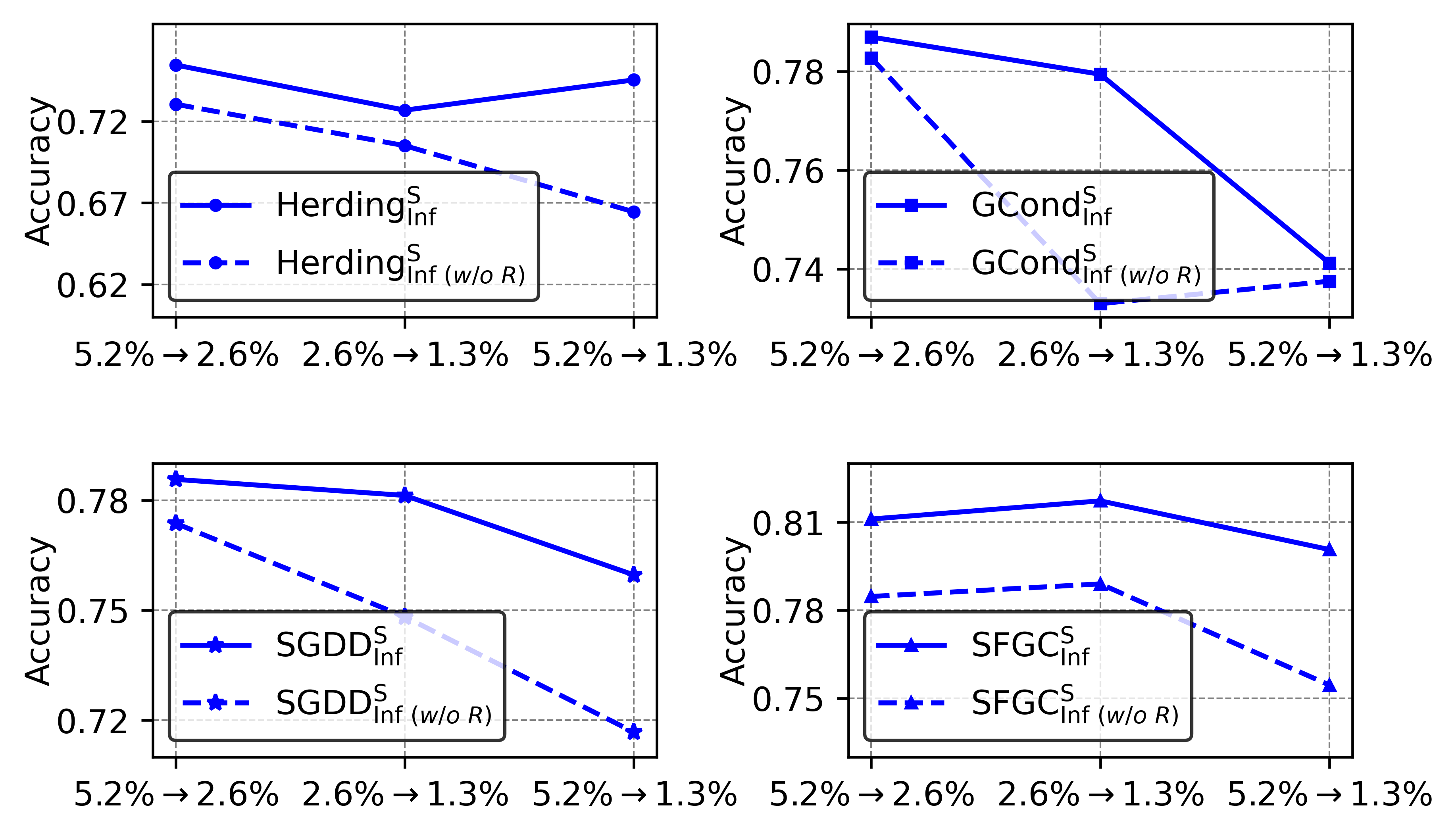}
        \caption{Analysis of the impact of restricting the perturbation parameter $\epsilon$ (Cora).}
        \label{ssy1129:aba}
    \end{minipage}
\end{figure}

In this section, we perform ablation experiments to investigate the impact of restricting on $\epsilon$. We compare each method with and without the restriction to isolate its effect on performance and stability. For clarity, variants that do not apply the restriction are denoted by the abbreviation ``$w/o~R$''. The experimental results of four methods ($\rm Herding_{Inf}^{S}$, $\rm GCond_{Inf}^{S}$, $\rm SGDD_{Inf}^{S}$, and $\rm SFGC_{Inf}^{S}$) on the Cora are presented in Fig. \ref{ssy1129:aba}. As shown in Fig. \ref{ssy1129:aba},  methods that incorporate the restriction consistently outperform their unrestricted variants, which demonstrates the necessity of restricting on $\epsilon$. Essentially, the introduction of restrictions helps prevent the generation of outliers during training, thereby improving the final performance. %Additional details about the ablation study are given in the Appendix \ref{ssy1129:res_perturb_app}.

\section{Conclusion}
In this paper, we introduce the slimmable graph condensation, a novel paradigm designed to significantly reduce the scale of input graphs for accelerating GNN training. The proposed paradigm eliminates the direct dependence on the raw dataset, leading to enhanced efficiency and flexibility. Under the slimmable graph condensation setting, we leverage influence functions to model the compression process as an influence maximization. Moreover, we analyze the theoretical consistency between mainstream methods and influence maximization. Experimental results show that the proposed methods outperform their counterparts regarding effectiveness, flexibility, and generalization. %Whilst the influence-inspired methods demonstrate promising performance, there are still limitations to be addressed. How can the proposed methods be extended to a broader range of graph tasks, such as link prediction and heterogeneous graph mining? Can the method be adapted to operate effectively in unsupervised settings? How might the incorporation of dynamic graph structures impact the stability and performance of the methods? These problems will illuminate our future work.
% \newpage

% \begin{acks}
% \end{acks}

%%
% Pre-generated bibliography included for the arXiv source submission.

\clearpage
\appendix

\section*{Appendix}

\section{Theoretical Analysis}
\label{ssy1129:theory_proof}
\subsection{Proof of Proposition \ref{ssy1129:error_bound}}
\label{ssy1129:proof_33}

\begin{proof} 
The approximation error $\Delta$ can be written as: 
\begin{equation}
\label{ssy1129:error}
\scalebox{0.89}{$
\begin{aligned}
\Delta=&\Bigg\lVert\sum_{l=1}^{L}\sum_{t=1}^{T}\sum_{v^{\rm{e}}\in\mathcal{V}^{\rm{e}}}\nabla_{\boldsymbol{\theta}_{l}}l(f_{\boldsymbol{\theta}^{t}_{l}}{(v^{\rm{e}})},{y^{\rm{e}}_{v^{\rm{e}}}})^\top\sum_{u\in\mathcal{V}^{\rm{s}}}\nabla_{\boldsymbol{\theta}_{l}} l(f_{\boldsymbol{\theta}^{t}_{l}}{(u)}, y_{{u}}^{\rm{s}})\\
&-\sum\limits_{l=1}^{L}\sum\limits_{v^{\rm{e}}\in\mathcal{V}^{\rm{e}}}\nabla_{\boldsymbol{\theta}_{l}} l(f_{\boldsymbol{\theta}_{l}^{*}}{(v^{\rm{e}})},{y^{\rm{e}}_{v^{\rm{e}}}})^{\top}\left(\sum_{v_i\in\mathcal{V}^{\prime}} \nabla_{\boldsymbol{\theta}_{l}}^{2} l(f_{\boldsymbol{\theta}_{l}^{*}}(v_i), y_{i}^{\prime})+\lambda\mathbf{I}_{N_l}\right)^{-1}\!\!\!\\
&\times\sum\limits_{u\in\mathcal{V}^{\rm{s}}}\nabla_{\boldsymbol{\theta}_{l}}l(f_{\boldsymbol{\theta}_{l}^{*}}{(u)},{y^{\rm{s}}_{u}})\Bigg\rVert\\
\leq &\left\lVert\sum_{l=1}^{L}\sum_{t=1}^{T-1}\sum_{v^{\rm{e}}\in\mathcal{V}^{\rm{e}}}\nabla_{\boldsymbol{\theta}_{l}}l(f_{\boldsymbol{\theta}^{t}_{l}}{(v^{\rm{e}})},{y^{\rm{e}}_{v^{\rm{e}}}})^\top\sum_{u\in\mathcal{V}^{\rm{s}}}\nabla_{\boldsymbol{\theta}_{l}} l(f_{\boldsymbol{\theta}^{t}_{l}}{(u)}, y_{{u}}^{\rm{s}})\right\rVert\\
&+\Bigg\lVert\sum_{l=1}^{L}\sum_{v^{\rm{e}}\in\mathcal{V}^{\rm{e}}}\nabla_{\boldsymbol{\theta}_{l}}l(f_{\boldsymbol{\theta}^{T}_{l}}{(v^{\rm{e}})},{y^{\rm{e}}_{v^{\rm{e}}}})^\top\sum_{u\in\mathcal{V}^{\rm{s}}}\!\nabla_{\boldsymbol{\theta}_{l}} l(f_{\boldsymbol{\theta}^{T}_{l}}{(u)}, y_{{u}}^{\rm{s}})\\
&-\sum\limits_{l=1}^{L}\sum\limits_{v^{\rm{e}}\in\mathcal{V}^{\rm{e}}}\!\!\nabla_{\boldsymbol{\theta}_{l}} l(f_{\boldsymbol{\theta}_{l}^{*}}{(v^{\rm{e}})},{y^{\rm{e}}_{v^{\rm{e}}}})^{\top}\left(\sum_{v_i\in\mathcal{V}^{\prime}} \nabla_{\boldsymbol{\theta}_{l}}^{2} l(f_{\boldsymbol{\theta}_{l}^{*}}(v_i), y_{i}^{\prime})+\lambda\mathbf{I}_{N_l}\right)^{-1}\!\!\!\\
&\times\sum\limits_{u\in\mathcal{V}^{\rm{s}}}\nabla_{\boldsymbol{\theta}_{l}}l(f_{\boldsymbol{\theta}_{l}^{*}}{(u)},{y^{\rm{s}}_{u}})\Bigg\rVert.
\end{aligned}$}
\end{equation}

To further express Eq. \eqref{ssy1129:error}, we employs the following lemma:
\begin{lemma}
\label{ssy1129:lemma1}
\cite{YedidaSaha21} Given an input $\mathbf{X}$ with $M$ samples, and a $L$-layer network with each layer can be summarized as $\mathbf{h}^{l} = g(\mathbf{W}^{l}\mathbf{h}^{l-1} + \mathbf{b}^{l})$ ($\mathbf{W}^{l}$, $\mathbf{b}^{l}$ are learnable parameters at the $l$-layer, and $g(\cdot)$ is the activation function), the Lipschitz constant of the $C$-class softmax regression with cross-entropy loss $\mathcal{L}_{\rm {ce}}$ is $\max\limits_{i}\left\lVert\frac{\partial\mathcal{L}_{\rm {ce}}}{\partial\mathbf{W}^{L}[:,i]}\right\rVert=\frac{C-1}{CM}\left\lVert\mathbf{X}\right\rVert$.
\end{lemma}
Considering that we utilize a $K$-layer SGC as the model for graph reduction and the Lipschitz constant in Lemma \ref{ssy1129:lemma1}, we have $\lVert\nabla_{\boldsymbol{\theta}_{l}}l(f_{\boldsymbol{\theta}^{t}_{l}}{(v^{\rm{e}})},{y^{\rm{e}}_{v^{\rm{e}}}})\rVert\leq \frac{C^{\prime}-1}{C^{\prime}\vert\mathcal{V}^{\rm{e}}\vert}\lVert(\mathbf{A}^{\rm{e}})^{{K}}\mathbf{X}^{\rm{e}}\rVert$ and $\lVert\nabla_{\boldsymbol{\theta}_{l}}l(f_{\boldsymbol{\theta}^{t}_{l}}{(v^{\rm{s}})},{y^{\rm{s}}_{v^{\rm{s}}}})\rVert$
$\leq \frac{C^{\prime}-1}{C^{\prime}\vert\mathcal{V}^{\rm{s}}\vert}\lVert(\mathbf{A}^{\rm{s}})^{{K}}\mathbf{X}^{\rm{s}}\rVert$, where $C^{\prime}$ is the number of classes. Assume that the model converges in the $T$-th epoch (i.e., $\boldsymbol{\theta}_{l}^{T}=\boldsymbol{\theta}_{l}^{*}$), the error $\Delta$ then can be further expressed as:

\begin{equation}
\scalebox{0.89}{$
\label{ssy1129:error_2}
\begin{aligned}
\Delta\leq& \left(\frac{C^{\prime}-1}{C^{\prime}}\right)^2\!\!L(T-1)\left\lVert(\mathbf{A}^{\rm{e}})^{\rm{K}}\mathbf{X}^{\rm{e}}\right\rVert\left\lVert(\mathbf{A}^{\rm{s}})^{\rm{K}}\mathbf{X}^{\rm{s}}\right\rVert + 
\Bigg\rVert
\sum\limits_{l=1}^{L}\!\sum\limits_{v^{\rm{e}}\in\mathcal{V}^{\rm{e}}}\!\!\!\nabla_{\boldsymbol{\theta}_{l}} l(f_{\boldsymbol{\theta}_{l}^{*}}{(v^{\rm{e}})},{y^{\rm{e}}_{v^{\rm{e}}}})^{\top}\\
&\times\left[\mathbf{I}_{N_l}-\left(\sum_{v_i\in\mathcal{V}^{\prime}} \nabla_{\boldsymbol{\theta}_{l}}^{2} l(f_{\boldsymbol{\theta}_{l}^{*}}(v_i), y_{i}^{\prime})+\lambda\mathbf{I}_{N_l}\right)^{-1}\right]\sum\limits_{u\in\mathcal{V}^{\rm{s}}}\nabla_{\boldsymbol{\theta}_{l}}l(f_{\boldsymbol{\theta}_{l}^{*}}{(u)},{y^{\rm{s}}_{u}})\Bigg\rVert\\
\leq& \left(\frac{C^{\prime}-1}{C^{\prime}}\right)^2L(T-1)\left\lVert(\mathbf{A}^{\rm{e}})^{\rm{K}}\mathbf{X}^{\rm{e}}\right\rVert\left\lVert(\mathbf{A}^{\rm{s}})^{\rm{K}}\mathbf{X}^{\rm{s}}\right\rVert + \left(\frac{C^{\prime}-1}{C^{\prime}}\right)^2\\
&\times\sum_{l=1}^{L}\left\lVert(\mathbf{A}^{\rm{e}})^{\rm{K}}\mathbf{X}^{\rm{e}}\right\rVert\lVert(\mathbf{A}^{\rm{s}})^{\rm{K}}\mathbf{X}^{\rm{s}}\rVert\left\lVert\mathbf{I}_{N_l}-\left(\sum_{v_i\in\mathcal{V}^{\prime}} \nabla_{\boldsymbol{\theta}_{l}}^{2} l(f_{\boldsymbol{\theta}_{l}^{*}}(v_i), y_{i}^{\prime})+\lambda\mathbf{I}_{N_l}\right)^{-1}\right\rVert.
\end{aligned}$}
\end{equation}
\begin{lemma}
\label{ssy1129:lemma2}
\cite{DBLP:conf/cvpr/LeeKim23} When the loss function is a negative log-likelihood function, i.e., $l(f_{\boldsymbol{\theta}}(x),y)=-\log p\left(y\vert f_{\boldsymbol{\theta}}(x)\right)$ with a
probability density function $p\left(y\vert f_{\boldsymbol{\theta}}(x)\right)$ of the (sample, label) pair $(x, y) \in \mathcal{X}, \mathcal{Y}$ at $\boldsymbol{\theta}$, the following equation holds: $\mathbb{E}\left[\nabla_{\boldsymbol{\theta}}^{2} l(f_{\boldsymbol{\theta}}(x), y)\right]=\mathbb{E}\big[\nabla_{\boldsymbol{\theta}} l(f_{\boldsymbol{\theta}}(x), y)\\
\nabla_{\boldsymbol{\theta}} l(f_{\boldsymbol{\theta}}(x), y)^\top\big]$.
\end{lemma}
By applying the Lemma \ref{ssy1129:lemma2} introduced above and denote $C_{\rm d}=\left(\frac{C^{\prime}-1}{C^{\prime}}\right)^2\left\lVert(\mathbf{A}^{\rm{e}})^{\rm{K}}\mathbf{X}^{\rm{e}}\right\rVert\left\lVert(\mathbf{A}^{\rm{s}})^{\rm{K}}\mathbf{X}^{\rm{s}}\right\rVert$ as a constant related to the dataset, the error $\Delta$ in Eq. (\ref{ssy1129:error_2}) can be further written as:
\begin{equation}
    \label{ssy1129:error_3}
    \scalebox{0.838}{$
    \begin{aligned}
        \Delta\leq&C_{\rm d}L(T-1) + C_{\rm d}\sum\limits_{l=1}^{L}\left\lVert\mathbf{I}_{N_l}-\left(\sum_{v_i\in\mathcal{V}^{\prime}} \nabla_{\boldsymbol{\theta}_{l}} l(f_{\boldsymbol{\theta}_{l}^{*}}(v_i), y_{i}^{\prime})\nabla_{\boldsymbol{\theta}_{l}} l(f_{\boldsymbol{\theta}_{l}^{*}}(v_i), y_{i}^{\prime})^\top+\lambda\mathbf{I}_{N_l}\right)^{-1}\right\rVert\\
        =&C_{\rm d}L(T-1) + C_{\rm d}\sum\limits_{l=1}^{L}\Bigg\lVert\mathbf{I}_{N_l}+\frac{\sum_{v_i\in\mathcal{V}^{\prime}}\left( \nabla_{\boldsymbol{\theta}_{l}} l(f_{\boldsymbol{\theta}_{l}^{*}}(v_i), y_{i}^{\prime})\nabla_{\boldsymbol{\theta}_{l}} l(f_{\boldsymbol{\theta}_{l}^{*}}(v_i), y_{i}^{\prime})^\top+\lambda\mathbf{I}_{N_l}\right)^{-1}}{\vert\mathcal{V^{\prime}}\vert^2}\\
        &-\frac{\sum\limits_{v_i\in\mathcal{V}^{\prime}}\left( \nabla_{\boldsymbol{\theta}_{l}} l(f_{\boldsymbol{\theta}_{l}^{*}}(v_i), y_{i}^{\prime})\nabla_{\boldsymbol{\theta}_{l}} l(f_{\boldsymbol{\theta}_{l}^{*}}(v_i), y_{i}^{\prime})^\top+\lambda\mathbf{I}_{N_l}\right)^{-1}}{\vert\mathcal{V^{\prime}}\vert^2}\\
        &-\Big(\sum\limits_{v_i\in\mathcal{V}^{\prime}} \nabla_{\boldsymbol{\theta}_{l}} l(f_{\boldsymbol{\theta}_{l}^{*}}(v_i), y_{i}^{\prime})\nabla_{\boldsymbol{\theta}_{l}} l(f_{\boldsymbol{\theta}_{l}^{*}}(v_i), y_{i}^{\prime})^\top+\lambda\mathbf{I}_{N_l}\Big)^{-1}\Bigg\rVert.\\
    \end{aligned}$}
\end{equation}
Substituting the inequality (derived in \cite{DBLP:conf/iclr/KwonWu24}) $\Bigg\lVert\frac{1}{K}\sum\limits_{k=1}^{K}\left(\mathbf{x}_{k}\mathbf{x}_{k}^{\top}+\lambda\mathbf{I}_{N}\right)^{-1}-$
$\left(\frac{1}{K}\sum\limits_{k=1}^{K}\mathbf{x}_{k}\mathbf{x}_{k}^{\top}+\lambda\mathbf{I}_{N}\right)^{-1}\Bigg\rVert\leq\frac{8N^2\left(\max\limits_{k}\left\lVert\mathbf{x}_{k}\right\rVert\right)}{\lambda^3}$ into Eq. (\ref{ssy1129:error_3}) results in
\begin{equation}
    \label{ssy1129:errpr_4}
    \scalebox{0.89}{$
    \begin{aligned}
        \Delta\leq&C_{\rm d}L(T-1) + \frac{8C_{\rm d}C^{\prime}_{\rm d}}{\lambda^3}\sum\limits_{l=1}^{L}N_l^2 \\&+ C_{\rm d}\sum\limits_{l=1}^{L}\Bigg\lVert\mathbf{I}_{N_l}-\frac{\sum_{v_i\in\mathcal{V}^{\prime}}\left( \nabla_{\boldsymbol{\theta}_{l}} l(f_{\boldsymbol{\theta}_{l}^{*}}(v_i), y_{i}^{\prime})\nabla_{\boldsymbol{\theta}_{l}} l(f_{\boldsymbol{\theta}_{l}^{*}}(v_i), y_{i}^{\prime})^\top+\lambda\mathbf{I}_{N_l}\right)^{-1}}{\vert\mathcal{V^{\prime}}\vert^2}\Bigg\rVert,
    \end{aligned}
    $}
\end{equation}
where $C_{\rm d}^{\prime}=\frac{C^\prime-1}{C^\prime\vert\mathcal{V}^{\prime}\vert^2}\left\lVert(\mathbf{A}^\prime)^{\rm{K}}\mathbf{X}^{\prime}\right\rVert$  a constant related to the input graph $\mathcal{G}^{\prime}$. Utilizing the Sherman–Morrison formula 
\begin{equation}
\left(\mathbf{A}+\mathbf{v}\mathbf{v}^\top\right)^{-1}=\mathbf{A}^{-1}-\frac{\mathbf{A}^{-1}\mathbf{v}\mathbf{v}^\top\mathbf{A}^{-1}}{1+\mathbf{v}^\top\mathbf{A}^{-1}\mathbf{v}},    
\end{equation}
we can express the Eq. (\ref{ssy1129:errpr_4}) as:
\begin{equation}
    \label{ssy1129:errpr_5}
    \scalebox{0.89}{$
    \begin{aligned}
        \Delta\leq& C_{\rm d}L(T-1) + \frac{8C_{\rm d}C^{\prime}_{\rm d}}{\lambda^3}\sum\limits_{l=1}^{L}N_l^2 + C_{\rm d}\sum\limits_{l=1}^{L}\Bigg\lVert\mathbf{I}_{N_l}\\&-\frac{1}{\vert\mathcal{V^{\prime}}\vert^2\lambda}\sum_{v_i\in\mathcal{V}^{\prime}} \mathbf{I}_{N_l}-\frac{\nabla_{\boldsymbol{\theta}_{l}} l(f_{\boldsymbol{\theta}_{l}^{*}}(v_i), y_{i}^{\prime})\nabla_{\boldsymbol{\theta}_{l}} l(f_{\boldsymbol{\theta}_{l}^{*}}(v_i), y_{i}^{\prime})^\top}{\lambda+\nabla_{\boldsymbol{\theta}_{l}} l(f_{\boldsymbol{\theta}_{l}^{*}}(v_i), y_{i}^{\prime})^\top\nabla_{\boldsymbol{\theta}_{l}} l(f_{\boldsymbol{\theta}_{l}^{*}}(v_i), y_{i}^{\prime})}\Bigg\rVert\\
        \leq& C_{\rm d}L\left(T-1 + \left\vert1-\frac{1}{\lambda\vert\mathcal{V}^{\prime}\vert}\right\vert \right) + \frac{8C_{\rm d}C^{\prime}_{\rm d}}{\lambda^3}\sum\limits_{l=1}^{L}N_l^2 \\&+ \frac{C_{\rm d}}{\vert\mathcal{V^{\prime}}\vert^2\lambda^2}\sum\limits_{l=1}^{L}\left\lVert\sum_{v_i\in\mathcal{V}^{\prime}}\nabla_{\boldsymbol{\theta}_{l}} l(f_{\boldsymbol{\theta}_{l}^{*}}(v_i), y_{i}^{\prime})\nabla_{\boldsymbol{\theta}_{l}} l(f_{\boldsymbol{\theta}_{l}^{*}}(v_i), y_{i}^{\prime})^\top\right\rVert\\
        \leq& C_{\rm d}L\left(T-1 + \left\vert1-\frac{1}{\lambda\vert\mathcal{V}^{\prime}\vert}\right\vert \right) + \frac{C_{\rm d}L {C_{\rm d}^{\prime}}^2\vert\mathcal{V^{\prime}}\vert^3}{\lambda^2} + \frac{8C_{\rm d}C^{\prime}_{\rm d}}{\lambda^3}\sum\limits_{l=1}^{L}N_l^2.
    \end{aligned}$}
\end{equation}
Therefore, when the modulus of the network gradient is bounded by a constant related to the dataset, the approximation error is bounded by $O(\sum\limits_{l=1}^{L}N_l^2)$.

The derived bound fundamentally quantifies the difference between our influence-function-based method and the conventional first-order approximation (for example, gradient matching). Crucially, this bound provides rigorous theoretical validation for the enhanced performance of our approach.
\end{proof}

\begin{table*}[h]
\renewcommand{\arraystretch}{1}
  \centering
  \caption{Transferability of different methods across GNNs on Cora, Citeseer, and Pubmed.}
   \resizebox{0.78\textwidth}{!}{
    \begin{tabular}{C{2.1cm}C{1.2cm}C{1.2cm}C{1.2cm}C{1.2cm}C{1.2cm}C{1.35cm}C{1.2cm}C{1.2cm}C{1.1cm}C{1.5cm}}
    \toprule[1.2pt]
    Dataset & Method & GCN & SGC & APPNP & Cheby & GraphSage & GAT & Avg. ($\uparrow$)  & Std. ($\downarrow$) & Impro. ($\uparrow$)\\
    \midrule[1.2pt]
    \multirow{12}[2]{*}{\makecell[c]{Cora \\ \small{(5.20\%$\rightarrow$2.60\%)}}} 
        & Random & 71.8	& 72.0	& 70.5	& 66.3	& 66.3	& 72.2	& 69.9 	& 2.8  & - \\
        & \textbf{Random$_{\textbf {Inf}}$} & \textbf{75.4}	& \textbf{75.5}	& \textbf{74.9}	& \textbf{71.2}	& \textbf{71.2}	& \textbf{75.9}	& \textbf{74.0} 	& \textbf{2.2}  & (+) \textbf{4.1}  \\
        & Kcenter  & 71.1 &	71.7 & 70.4	& 66.2	& 65.0	& 71.5 & 69.3 & 2.9    & - \\
        & \textbf{Kcenter$_{\textbf {Inf}}$} & \textbf{75.3}	& \textbf{75.4}	& \textbf{74.6}	& \textbf{70.9}	& \textbf{70.4}	& \textbf{75.8}	& \textbf{73.7} &	\textbf{2.4}  & (+) \textbf{4.4}  \\
        & Herding  & 73.3	& 73.3	& 72.7	& 68.4	& 69.1	& 73.4	& 71.7 & 2.3    & - \\
        & \textbf{Herding$_{\textbf {Inf}}$} & \textbf{75.6}	& \textbf{75.5}	& \textbf{74.6}	& \textbf{70.8}	& \textbf{70.5}	& \textbf{75.7}	& \textbf{73.8} 	& \textbf{2.5}  & (+) \textbf{2.1}  \\
        & GCond & 72.6  & 72.7  & 73.0    & 73.4  & 74.1  & 73.1  & 73.2  & 0.5   & - \\
        & \textbf{GCond$_{\textbf {Inf}}$} & \textbf{79.1} & \textbf{78.3} & \textbf{78.2} & \textbf{74.1} & \textbf{74.8} & \textbf{74.9} & \textbf{76.6} & \textbf{2.2} & (+) \textbf{3.4}  \\
        & SGDD  & 74.2  & 74.1  & 74.7  & 75.0    & 75.9  & 76.3  & 75.0  & 0.9   & - \\
        & \textbf{SGDD$_{\textbf {Inf}}$} & \textbf{78.9} & \textbf{79.8} & \textbf{78.9} & \textbf{75.1} & \textbf{75.6} & \textbf{77} & \textbf{77.6} & \textbf{1.9} & (+) \textbf{2.6}  \\
        & SFGC  & 79.8  & 80    & 79.4  & 78.3  & 75.7  & 79.9  & 78.9  & 1.7   & - \\
        & \textbf{SFGC$_{\textbf {Inf}}$} & \textbf{81.2} & \textbf{81.3} & \textbf{80.5} & \textbf{79.3} & \textbf{78.2} & \textbf{79.1} & \textbf{79.9} & \textbf{1.3} & (+) \textbf{1.0}  \\
    \midrule
    \multirow{12}[2]{*}{\makecell[c]{Citeseer \\ \small (3.60\%$\rightarrow$1.80\%)}} 
    & Random & 64.1	& 64.3	& 64.3	& 61.7	& 61.5	& 64.7	& 63.4 	& 1.4  & - \\
        & \textbf{Random$_{\textbf {Inf}}$} & \textbf{69.9}	& \textbf{70.0} &	\textbf{70.0} &	\textbf{69.0}	& \textbf{68.6}	& \textbf{70.0} & \textbf{69.6} &	\textbf{0.6}  & (+) \textbf{6.2}  \\
        & Kcenter  & 60.3 &	61.3 &	60.3 & 53.3	& 52.4	& 61.5	& 58.2 & 4.2    & - \\
        & \textbf{Kcenter$_{\textbf {Inf}}$} & \textbf{69.6}	& \textbf{69.6}	& \textbf{69.3}	& \textbf{67.8}	& \textbf{67.8}	& \textbf{69.6}	& \textbf{69.0} &	\textbf{0.9}  & (+) \textbf{10.8}  \\
        & Herding  & 63.9	& 63.8	& 63.5	& 61.2	& 61.5	& 64.6	& 63.1 &	1.4    & - \\
        & \textbf{Herding$_{\textbf {Inf}}$} & \textbf{69.4}	& \textbf{69.3}	& \textbf{69.5}	& \textbf{68.1}	& \textbf{68.0}	& \textbf{69.6}	& \textbf{69.0} & \textbf{0.7}  & (+) \textbf{5.9}  \\
    & GCond & 62.2  & 62.5  & 61.6  & 63.0  & 66.7  & 63.5  & 63.2  & 1.8   & - \\
          & \textbf{GCond$_{\textbf {Inf}}$} & \textbf{69.5} & \textbf{69.7} & \textbf{70.3} & \textbf{62.3} & \textbf{65.9} & \textbf{62.3} & \textbf{66.7} & \textbf{3.7} & (+) \textbf{3.5} \\
          & SGDD  & 68.7  & 69.7  & 68.0  & 65.7  & 71.2  & 62.1  & 67.6  & 3.2   & - \\
          & \textbf{SGDD$_{\textbf {Inf}}$} & \textbf{70.8} & \textbf{70.2} & \textbf{71.1} & \textbf{69.6} & \textbf{70.7} & \textbf{64.8} & \textbf{69.5} & \textbf{2.4} & (+) \textbf{1.9} \\
          & SFGC  & 67.2  & 67.6  & 66.8  & 64.6  & 64.2  & 67.6  & 66.3  & 1.5   & - \\
          & \textbf{SFGC$_{\textbf {Inf}}$} & \textbf{70.5} & \textbf{70.8} & \textbf{70.5} & \textbf{68.9} & \textbf{68.8} & \textbf{71.0} & \textbf{70.1} & \textbf{1.0} & (+) \textbf{3.8} \\
    \midrule
    \multirow{12}[2]{*}{\makecell[c]{Pubmed \\ \small{(0.30\%$\rightarrow$0.15\%)}}} 
    & Random &    71.2 	& 71.6 	& 71.3 	& 69.2 	& 69.0 	& 72.2 	& 70.8 &	1.3      & - \\
        & \textbf{Random$_{\textbf {Inf}}$} & \textbf{76.5} 	& \textbf{76.7} 	& \textbf{76.6} 	& \textbf{73.9}	& \textbf{73.9} 	& \textbf{76.5} 	& \textbf{75.7} 	& \textbf{1.4}  & (+) \textbf{4.9}  \\
        & Kcenter  & 75.1 	& 74.9 	& 74.3 	& 71.5 	& 71.4 	& 75.3 	& 73.8 	& 1.8    & - \\
        & \textbf{Kcenter$_{\textbf {Inf}}$} & \textbf{77.1} 	& \textbf{77.2} &	\textbf{76.7} &	\textbf{74.6} &	\textbf{73.8} &	\textbf{77.2} 	& \textbf{76.1} 	& \textbf{1.5}  & (+) \textbf{2.3}  \\
        & Herding  & 72.8 &	72.7 &	72.1 &	71.5 &	70.1 &	73.2 &	72.1 &	1.1    & - \\
        & \textbf{Herding$_{\textbf {Inf}}$} & \textbf{77.2} &	\textbf{77.6} 	& \textbf{76.9} &	\textbf{74.9} &	\textbf{74.3} &	\textbf{77.1} 	& \textbf{76.3} &	\textbf{1.4}  & (+) \textbf{4.2}  \\
    & GCond & 77.0  & 77.6  & 77.0  & 75.4  & 76.4  & 65.4  & 74.8  & 4.7   & - \\
          & \textbf{GCond$_{\textbf {Inf}}$} & \textbf{78.0} & \textbf{77.9} & \textbf{78.2} & \textbf{76.9} & \textbf{76.9} & \textbf{77.3} & \textbf{77.5} & \textbf{0.6} & (+) \textbf{2.7} \\
          & SGDD  & 76.0  & 76.7  & 75.8  & 74.4  & 74.7  & 75.1  & 75.5  & 0.8   & - \\
          & \textbf{SGDD$_{\textbf {Inf}}$} & \textbf{76.5} & \textbf{76.4} & \textbf{76.2} & \textbf{75.9} & \textbf{75.4} & \textbf{76.5} & \textbf{76.1} & \textbf{0.4} & (+) \textbf{0.6} \\
          & SFGC  & 78.6  & 79.0  & 79.0  & 77.9  & 77.0  & 78.1  & 78.3  & 0.8   & - \\
          & \textbf{SFGC$_{\textbf {Inf}}$} & \textbf{79.5} & \textbf{79.6} & \textbf{79.3} & \textbf{78.9} & \textbf{76.9} & \textbf{78.8} & \textbf{78.8} & \textbf{1.0} & (+) \textbf{0.5} \\
    \bottomrule[1.2pt]
    \end{tabular}%
    }
  \label{ssy1129:trans_app1}%
\end{table*}%

\begin{table*}[h]
\renewcommand{\arraystretch}{1}
  \centering
  \caption{Transferability of different methods across GNNs on Ogbn-arxiv and Flickr.}
   \resizebox{0.78\textwidth}{!}{
    \begin{tabular}{C{2.1cm}C{1.2cm}C{1.2cm}C{1.2cm}C{1.2cm}C{1.2cm}C{1.35cm}C{1.2cm}C{1.2cm}C{1.1cm}C{1.5cm}}
    \toprule[1.2pt]
    Dataset & Method & GCN & SGC & APPNP & Cheby & GraphSage & GAT & Avg. ($\uparrow$)  & Std. ($\downarrow$) & Impro. ($\uparrow$)\\
    \midrule[1.2pt]
    \multirow{12}[2]{*}{\makecell[c]{Ogbn-arxiv \\ \small{(0.50\%$\rightarrow$0.25\%)}}}
        & Random & 56.1 &	56.1 &	55.5 &	51.5 &	51.7 &	54.9 &	54.3 &	2.1 & - \\
        & \textbf{Random$_{\textbf {Inf}}$} & \textbf{58.4} &	\textbf{59.2} &	\textbf{58.6} &	\textbf{54.4} &	\textbf{54.4} &	\textbf{57.3} &	\textbf{57.1} &	\textbf{2.1}  & (+) \textbf{2.8}  \\
        & Kcenter  & 55.4 &	56.0 &	54.5 &	47.4 &	47.3 &	54.6 &	52.5 &	4.1    & - \\
        & \textbf{Kcenter$_{\textbf {Inf}}$} & \textbf{57.7} &	\textbf{58.9} &	\textbf{57.7} &	\textbf{51.8} &	\textbf{51.8} &	\textbf{56.8} &	\textbf{55.8} &	\textbf{3.2}  & (+) \textbf{3.3}  \\
        & Herding  & 57.0 &	57.9 &	57.3 &	53.8 &	53.9 &	55.5 &	55.9 &	1.8    & - \\
        & \textbf{Herding$_{\textbf {Inf}}$} & \textbf{57.1} &	\textbf{58.7} &	\textbf{58.2} &	\textbf{54.4} &	\textbf{54.6} &	\textbf{56.9} &	\textbf{56.7} &	\textbf{1.8}  & (+) \textbf{0.8}  \\
        & GCond & 58.5  & 59.8  & 59.7  & 54.9  & 54.8  & 56.3  & 57.3  & 2.3   & - \\
        & \textbf{GCond$_{\textbf {Inf}}$} & \textbf{60.0 } & \textbf{60.8 } & \textbf{60.3 } & \textbf{54.3 } & \textbf{54.0 } & \textbf{57.6 } & \textbf{57.8 } & \textbf{3.0 } & (+) \textbf{0.5} \\
        & SGDD  & 55.3  & 55.8  & 55.3  & 51.8  & 52.3  & 54.9  & 54.2  & 1.7   & - \\
        & \textbf{SGDD$_{\textbf {Inf}}$} & \textbf{56.3 } & \textbf{57.3 } & \textbf{57.4 } & \textbf{52.3 } & \textbf{52.4 } & \textbf{53.8 } & \textbf{54.9 } & \textbf{2.3 } & (+) \textbf{0.7} \\
        & SFGC  & 65.0  & 64.6  & 63.5  & 57.7  & 57.6  & 64.5  & 62.1  & 3.5   & - \\
        & \textbf{SFGC$_{\textbf {Inf}}$} & \textbf{64.9 } & \textbf{63.4 } & \textbf{62.5 } & \textbf{58.1 } & \textbf{58.3 } & \textbf{62.5 } & \textbf{61.6 } & \textbf{2.8 } & (-) \textbf{0.5} \\
    \midrule
    \multirow{12}[2]{*}{\makecell[c]{Flickr \\ \small (1.00\%$\rightarrow$0.50\%)}} 
        & Random &    44.3 &	44.5 &	44.3 &	41.0 &	41.3 &	37.8 &	42.2 &	2.7      & - \\
        & \textbf{Random$_{\textbf {Inf}}$} & \textbf{44.4} & \textbf{44.0} &	\textbf{44.0} &	\textbf{42.2} &	\textbf{42.1} &	\textbf{40.6} &	\textbf{42.9} &	\textbf{1.5}  & (+) \textbf{0.7}  \\
        & Kcenter  & 42.2 &	44.2 & 44.6 & 40.7 & 41.3 & 33.4 & 41.1 & 4.1    & - \\
        & \textbf{Kcenter$_{\textbf {Inf}}$} & \textbf{43.4} &	\textbf{43.7} &	\textbf{43.8} &	\textbf{42.5} &	\textbf{42.9} &	\textbf{37.5} &	\textbf{42.3} &	\textbf{2.4}  & (+) \textbf{1.2}  \\
        & Herding  & 43.9 &	44.1 & 44.0 & 40.5 	& 41.0 & 37.5 & 41.8 & 2.7   & - \\
        & \textbf{Herding$_{\textbf {Inf}}$} & \textbf{44.4} &	\textbf{43.8} &	\textbf{44.0} &	\textbf{42.3} &	\textbf{42.3} &	\textbf{40.4} 	& \textbf{42.9} &	\textbf{1.5}  & (+) \textbf{1.1}  \\
        & GCond & 45.6  & 45.4  & 46.0  & 43.4  & 43.8  & 33.6  & 43.0  & 4.7   & - \\
        & \textbf{GCond$_{\textbf {Inf}}$} & \textbf{46.2 } & \textbf{46.2 } & \textbf{45.9 } & \textbf{44.9 } & \textbf{45.0 } & \textbf{38.5 } & \textbf{44.4 } & \textbf{3.0 } & (+) \textbf{1.4} \\
        & SGDD  & 42.9  & 43.5  & 45.1  & 42.5  & 42.8  & 34.5  & 41.9  & 3.7   & - \\
        & \textbf{SGDD$_{\textbf {Inf}}$} & \textbf{46.2 } & \textbf{46.3 } & \textbf{46.3 } & \textbf{44.7 } & \textbf{44.7 } & \textbf{38.9 } & \textbf{44.5 } & \textbf{2.9} & (+) \textbf{2.6} \\
        & SFGC  & 46.1  & 45.8  & 45.8  & 43.7  & 43.4  & 41.3  & 44.4  & 1.9   & - \\
        & \textbf{SFGC$_{\textbf {Inf}}$} & \textbf{46.3 } & \textbf{45.7 } & \textbf{45.8 } & \textbf{44.6 } & \textbf{44.6 } & \textbf{43.4 } & \textbf{45.1 } & \textbf{1.1 } & (+) \textbf{0.7} \\
    \bottomrule[1.2pt]
    \end{tabular}%
    }
  \label{ssy1129:trans_app2}%
\end{table*}%

\section{Experimental Details}
\label{ssy1129:exp_details_app}
\subsection{Details of Datasets}
\label{ssy1129:dataset_detail_app}
To verify the effectiveness of the proposed methods, we conducted extensive experiments on real-world datasets: Cora, Citeseer, Pubmed \cite{DBLP:conf/iclr/Thomas16}, Ogbn-arxiv \cite{arxiv:HuFey20}, Flickr \cite{DBLP:conf/iclr/ZengZhou20}, and Reddit \cite{DBLP:conf/nips/HamiltonYing17}. These datasets originate from PyTorch Geometric. Following previous works \cite{DBLP:conf/iclr/JinZhao22,DBLP:conf/nips/ZhengZhang23}, we used public data splits for all graphs. The definition of the ratio $r$ follows previous work \cite{DBLP:conf/iclr/JinZhao22}, that is, the proportion of synthetic nodes (after condensation) to nodes in the original graph. In the setting of slimmable graph condensation, the original dataset does not directly participate in the optimization of the synthetic dataset. As shown in Eq. (\ref{ssy1129:problem_formulation}), the original dataset $\mathcal{G}^{\rm{o}}$ is used to obtain the ``previously reduced dataset'' $\mathcal{G}^{\prime}$. More details can be seen in Section \ref{ssy1129:Slimmable_Graph_Condensation}. The statistics of the above datasets are shown in Table \ref{ssy1129:dataset}. 

\begin{table}[H]
\vspace{-0.1cm}
\renewcommand{\arraystretch}{1}
  \centering
  \captionsetup{skip=5pt}
  \caption{The statistics of six real-world datasets.}
  \resizebox{0.47\textwidth}{!}{
    \begin{tabular}{cccccc}
    \toprule[1.2pt]
    \textbf{Dataset} & \#\textbf{Nodes} & \#\textbf{Edges} & \#\textbf{Classes} & \#\textbf{Features} & \textbf{Training/Validation/Test} \\
    \midrule[1.2pt]
    Cora  & 2,708 & 5,429 & 7     & 1,433 & 140/500/1,000 \\
    Citeseer & 3,327 & 4,732 & 6     & 3,703 & 120/500/1,000 \\
    Pubmed & 19,717 & 44,338 & 3     & 500   & 60/500/1,000 \\
    Ogbn-arxiv & 169,343 & 1,166,243 & 40    & 128   & 90,941/29,799/48,603 \\
    Flickr & 89,250 & 899,756 & 7     & 500   & 44,625/22,312/22,313 \\
    Reddit & 232,965 & 57,307,946 &  210     & 602   & 153,932/23,699/55,334 \\
    \bottomrule[1.2pt]
    \end{tabular}
    }
  \label{ssy1129:dataset}
\vspace{-0.2cm}
\end{table}

\subsection{Details of Transferability Validation}
\label{ssy1129:trans_exp_app}
The implementation of the overall framework follows previous work \cite{DBLP:conf/iclr/JinZhao22,arxiv:GongNi24}. The transferability validation experiments aim to assess how various GNNs perform when trained on condensed datasets. The selected GNNs are Cheby, GCN, GraphSage, GAT, APPNP, and SGC. For each architecture, we report the testing results corresponding to the model that performed best on the validation set. Due to limited computing resources, our hyperparameter space settings are consistent with the previous work \cite{arxiv:GongNi24}: The hidden dimension is chosen from $\{64, 256\}$, the dropout rate is selected from $\{0, 0.5\}$, the learning rate is set to $1e$-$2$ or $1e$-$3$, the weight decay is searched in $\{0,$$~5e$-$4$$\}$. The $\alpha$ in APPNP is selected from $\{0.1, 0.2\}$. The number of linear layers in APPNP and SGC is chosen from $\{1, 2\}$. Considering memory efficiency, the number of attention heads in GAT is set to 8. The dropout rate and hidden dimension of GAT are selected from $\{0, 0.5, 0.7\}$ and $\{16, 64\}$, respectively.

\vspace{-0.1cm}
\subsection{Details of Neural Architecture Search}
\label{ssy1129:nas_exp_app}
Following previous work \cite{DBLP:conf/iclr/JinZhao22}, we employ APPNP for our NAS experiments, owing to its more diverse architectural configurations. The hyperparameter search space of APPNP is as follows:
\begin{enumerate}[leftmargin=*,noitemsep,topsep=0pt]
    \item[$\bullet$] {\textbf{Hidden Dimension}} The hidden dimension is searched from the widely adopted candidates $\{$16, 32, 64, 128, 256, 512$\}$.
    \item[$\bullet$] {\textbf{Number of Propagation}}  The number of propagation is chosen from the set $\{$2, 4, 6, 8, 10$\}$.
    \item[$\bullet$] {\textbf{Residual Coefficient}} The residual coefficient in APPNP is set to 0.1 or 0.2.
    \item[$\bullet$] {\textbf{Activation Function} The activation function is selected from the set : $\{$$\rm Sigmoid$, $\rm Linear$, $\rm Tanh$, $\rm ReLU$, $\rm LeakyReLU$, $\rm Softplus$, $\rm ReLU6$, $\rm ELU$$\}$}.
\end{enumerate}
After evaluating the 480 combinations of hyperparameters, we select the testing results of the model that performs best on the validation set. The metrics we used in the NAS experiment are (1) Pearson correlation between the validation accuracies of the original graph and the condensed graph \cite{DBLP:conf/ijcai/HashemiGong24}, and (2) Pearson correlation between the validation accuracy rankings of the original graph and the condensed graph \cite{DBLP:conf/iclr/JinZhao22}. 

\vspace{-0.1cm}
\subsection{Complexity of Influence-inspired Methods}
Assume that we use an $L$-layer GNN with the hidden dimension $d$ and the number of sampled neighbors per node $n_{\rm{s}}$. In the context of slimmable graph condensation, let the number of nodes in the input graph be ${\gamma}N$, where $N$ is the number of nodes in the original graph and ${\gamma}$ is the reduction ratio in the 1st stage (see Eq. (\ref{ssy1129:problem_formulation}) for details). The time complexity of the forward pass on the previously condensed graph is $\mathcal{O}(\gamma Nd^2 n_{\rm{s}}^L)$, and that on slimmable condensed graph is $\mathcal{O}(L{\gamma^{\prime}}^2\gamma^2 N^2 d+L\gamma^{\prime}\gamma Nd)$ with the reduction ratio $\gamma^{\prime}$ in the 2nd stage (more details can be seen in Eq. (\ref{ssy1129:problem_formulation})). The time complexity for computing the inverse of a Hessian matrix under the efficient estimation framework (detailed in Section \ref{ssy1129:Slimmable_Graph_Condensation}) is $\mathcal{O}(\kappa\vert\boldsymbol{\theta}\vert)$ \cite{AgarwalBullins17,DBLP:conf/icml/KohLiang17}, where $\kappa$ is a constant. The time complexity of backward propagation can be written as $\mathcal{O}(\vert\boldsymbol{\theta}\vert+{\gamma^{\prime}}^2\gamma^2N^2)$ \cite{DBLP:conf/iclr/JinZhao22,DBLP:conf/icml/ZhangZhang24}. Considering that the optimization process requires $E$ epochs and $K$ iterations, the final time complexity can be written as: $EK(\mathcal{O}(\gamma Nd^2 n_{\rm{s}}^L)+\mathcal{O}(L{\gamma^{\prime}}^2\gamma^2 N^2 d+L\gamma^{\prime}\gamma Nd)+\mathcal{O}(\kappa\vert\boldsymbol{\theta}\vert)+\mathcal{O}(\vert\boldsymbol{\theta}\vert+{\gamma^{\prime}}^2\gamma^2N^2))$.

\section{Additional Experimental Results}
\subsection{Cross-architecture Transferability}
\label{ssy1129:res_trans_app}
As a supplement to Table \ref{ssy1129:trans}, we provide more detailed experimental results on cross-architecture transferability validation in this section. As shown in Table \ref{ssy1129:trans_app1} and Table \ref{ssy1129:trans_app2}, we test the performance of six widely used graph reduction methods and their influence-maximizing variants on six well-known GNN architectures. Experimental results show that the slimmable graph condensation paradigm with the influence maximization shows higher average accuracy and lower variance in most cases. This phenomenon indicates that the proposed methods can generalize better to different GNN architectures than their competitors. Moreover, we observe that influence maximization improves the coreset selection-based slimmable graph reduction methods (e.g., Random, Kcenter, and Herding) more significantly. This can be attributed to the fact that the proposed influence maximization paradigm implicitly incorporates information from GNN training, allowing the condensed dataset to better align with downstream tasks.

\begin{figure*}
    \centering
    \begin{minipage}[t]{0.25\textwidth}
        \centering
        \vspace*{\fill}
        \includegraphics[width=\linewidth]{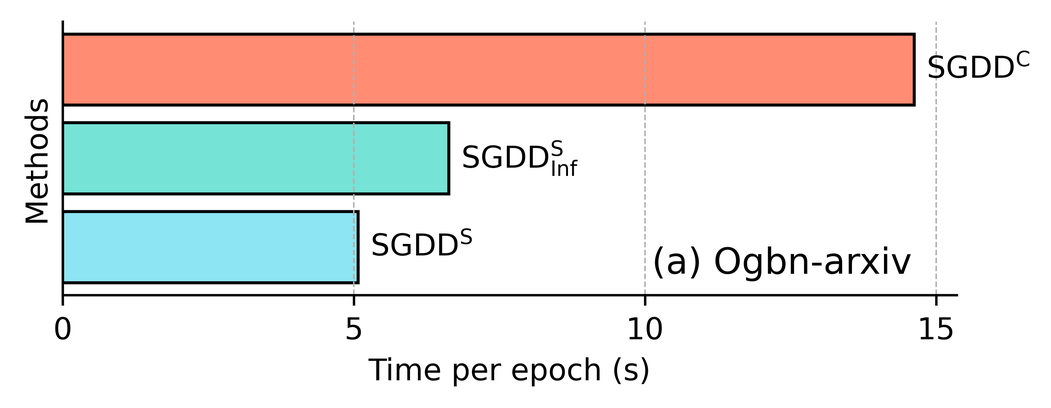}
        \vspace{3pt}
        \includegraphics[width=\linewidth]{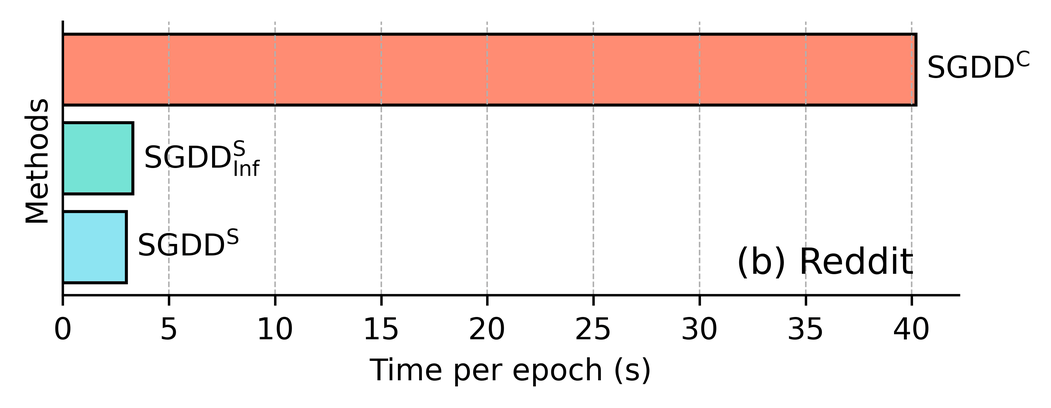}
        \vspace{-2em}
        \captionsetup{width=0.8\linewidth,skip=5pt}
        \caption{Running time analysis of SGDD$^{\text{S}}_{\text{Inf}}$.}
        \label{ssy1129:run_time_analysis_sgdd}
    \end{minipage}
    \hspace{-0.2cm}
    \begin{minipage}[t]{0.25\textwidth}
        \centering
        \vspace*{\fill}
        \includegraphics[width=\linewidth]{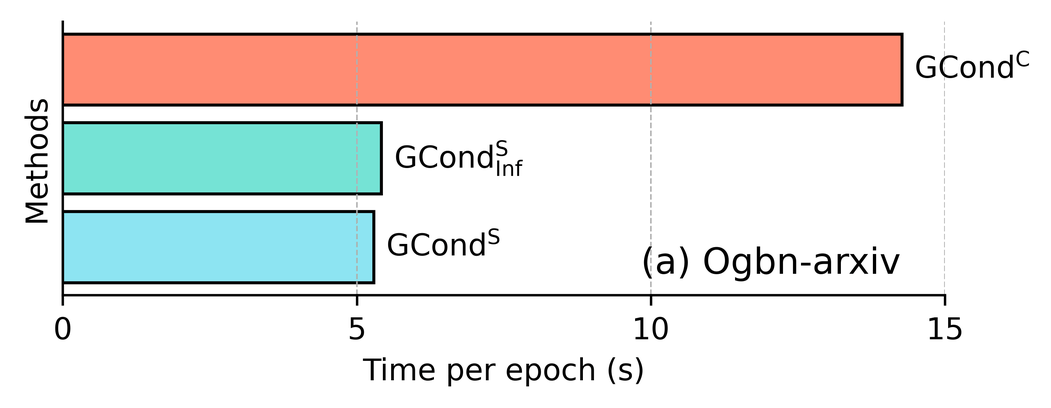}
        \vspace{3pt}
        \includegraphics[width=\linewidth]{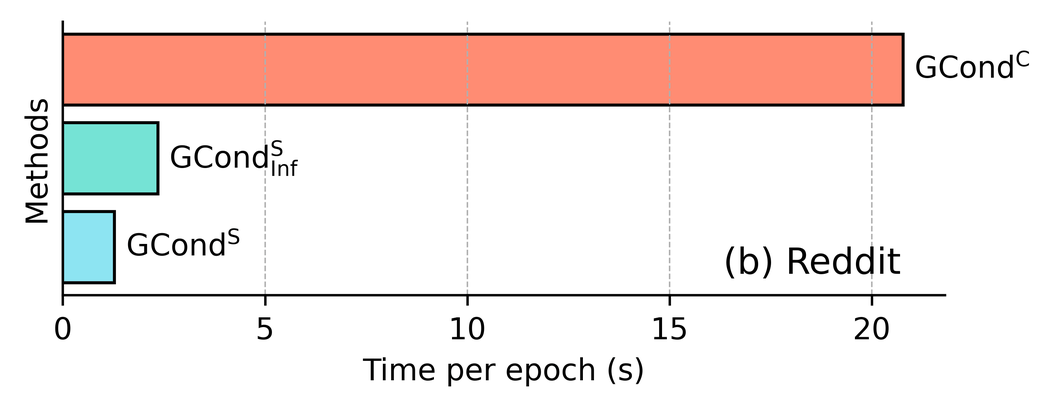}
        \vspace{-2em}
        \captionsetup{width=0.8\linewidth,skip=5pt}
        \caption{Running time analysis of GCond$^{\text{S}}_{\text{Inf}}$.}
        \label{ssy1129:run_time_analysis_gcond}
    \end{minipage}
    \hspace{-0.2cm}
    \begin{minipage}[t]{0.25\textwidth}
        \centering
        \vspace*{\fill}
        \includegraphics[width=\linewidth]{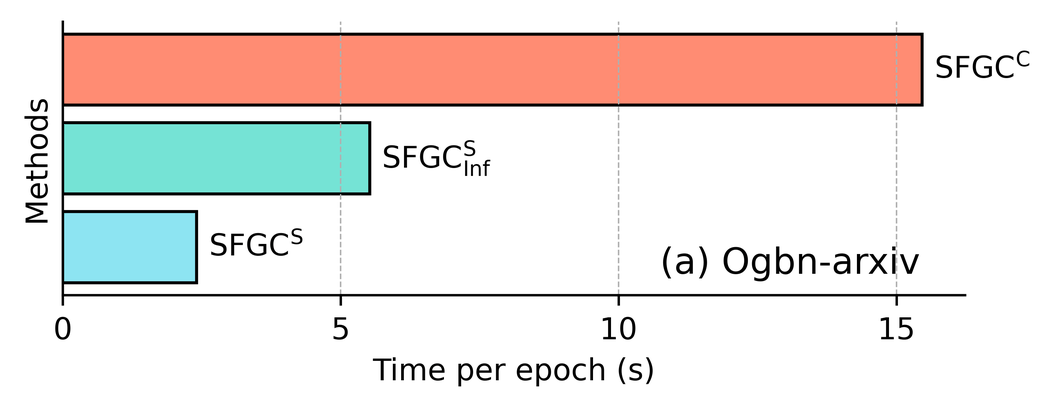}
        \vspace{3pt}
        \includegraphics[width=\linewidth]{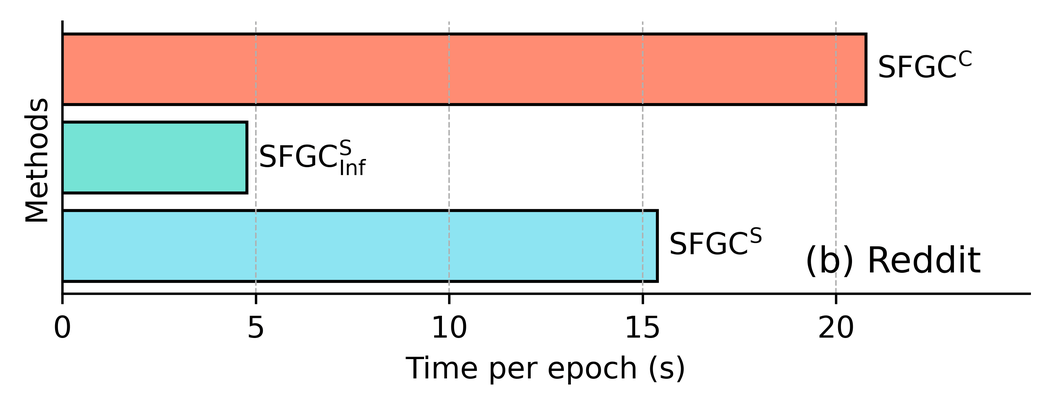}
        \vspace{-2em}
        \captionsetup{width=0.8\linewidth,skip=5pt}
        \caption{Running time analysis of SFGC$^{\text{S}}_{\text{Inf}}$.}
        \label{ssy1129:run_time_analysis_sfgc}
    \end{minipage}
    \hspace{-0.2cm}
    \begin{minipage}[t]{0.25\textwidth}
    \vspace{0.5cm}
          \setlength{\tabcolsep}{3pt}
          \centering
          \captionsetup{width=0.9\linewidth,skip=5pt}
          \captionof{table}{Performance on Reddit. Bold indicates the proposed methods.}
          \label{ssy1129:performance_reddit}
          \resizebox{1\textwidth}{!}{
            \begin{tabular}{c|ccc}
            \toprule[1.2pt]
            Method & \small 0.20\%$\rightarrow$0.10\% & \small 0.20\%$\rightarrow$0.15\% & \small 0.10\%$\rightarrow$0.05\%\\
            \midrule[1.2pt]
            GCond & 86.7$_{\pm0.2}$ & {87.3$_{\pm0.3}$} & {86.9$_{\pm0.2}$}\\
            \textbf{GCond$_{\textbf {Inf}}$} & \textbf {87.4$_{\pm0.3}$} & \textbf{88.2$_{\pm0.2}$} & \textbf{87.5$_{\pm0.2}$}\\
            SFGC & 81.9$_{\pm0.3}$ & {88.0$_{\pm0.2}$} & {67.1$_{\pm0.3}$}\\
            \textbf{SFGC$_{\textbf {Inf}}$} & \textbf {82.8$_{\pm0.5}$} & \textbf{88.2$_{\pm0.5}$} & \textbf{71.4$_{\pm1.9}$}\\
            SGDD & 83.5$_{\pm0.2}$ & {84.6$_{\pm0.2}$} & {82.4$_{\pm0.2}$}\\
            \textbf{SGDD$_{\textbf {Inf}}$} & \textbf {86.5$_{\pm0.5}$} & \textbf{88.0$_{\pm0.1}$} & \textbf{87.9$_{\pm0.3}$}\\
            \bottomrule[1.2pt]
            \end{tabular}%
            }
    \end{minipage}
\end{figure*}

\vspace{3pt}
\begin{figure*}
    \centering
    \includegraphics[width=\linewidth]{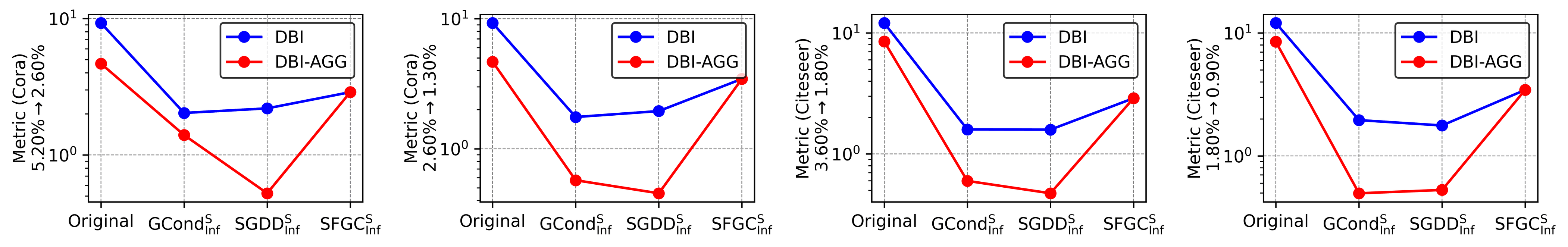}
    \includegraphics[width=\linewidth]{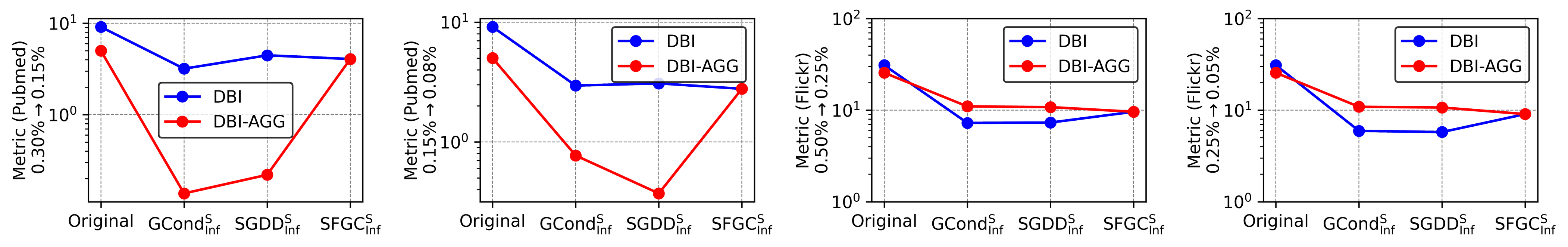}
    \captionsetup{skip=5pt}
    \caption{Property analysis of input graphs in classic and
slimmable graph condensation.}
    \label{ssy1129:dbi_app}
\end{figure*}

\subsection{Neural Architecture Search}
\label{ssy1129:res_nas_app}
\begin{figure}[h]
    \centering
    \includegraphics[width=0.9\linewidth]{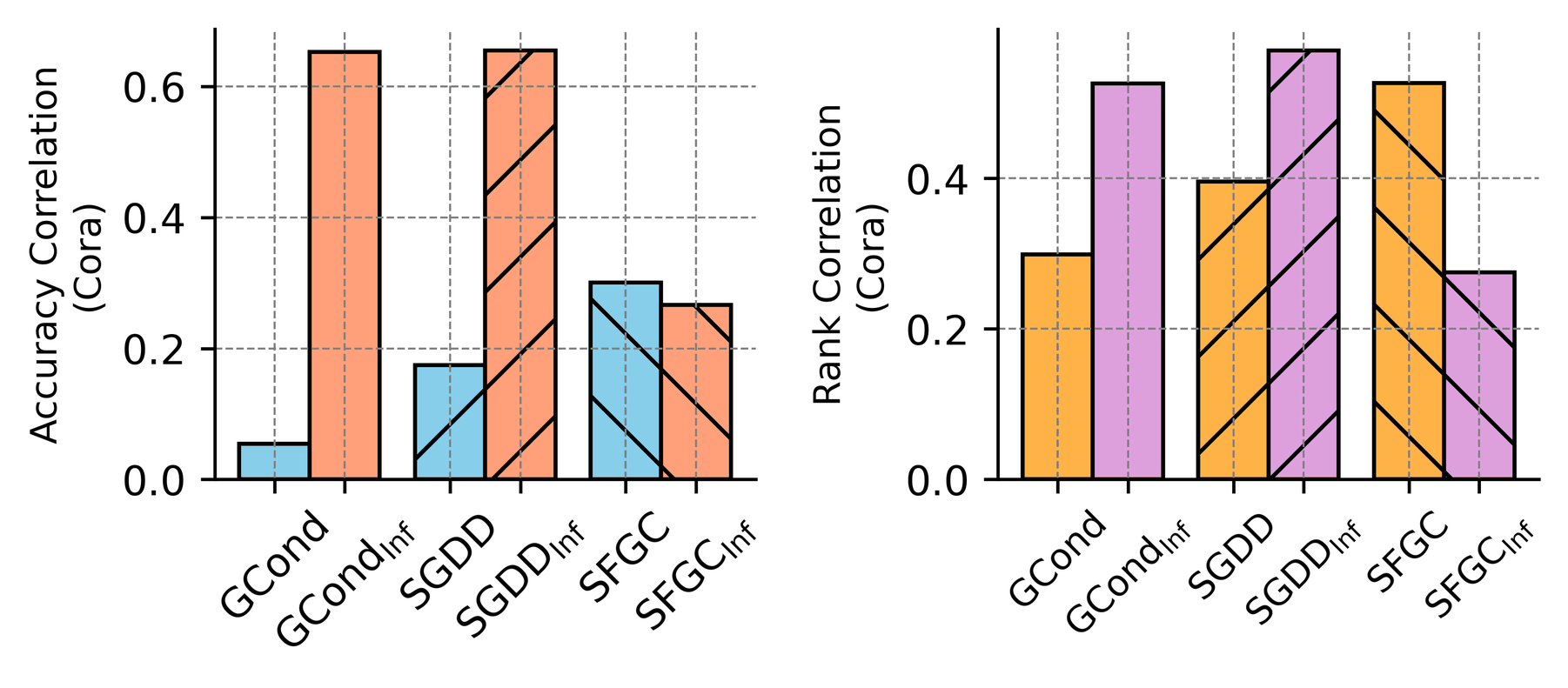}
    \includegraphics[width=0.9\linewidth]{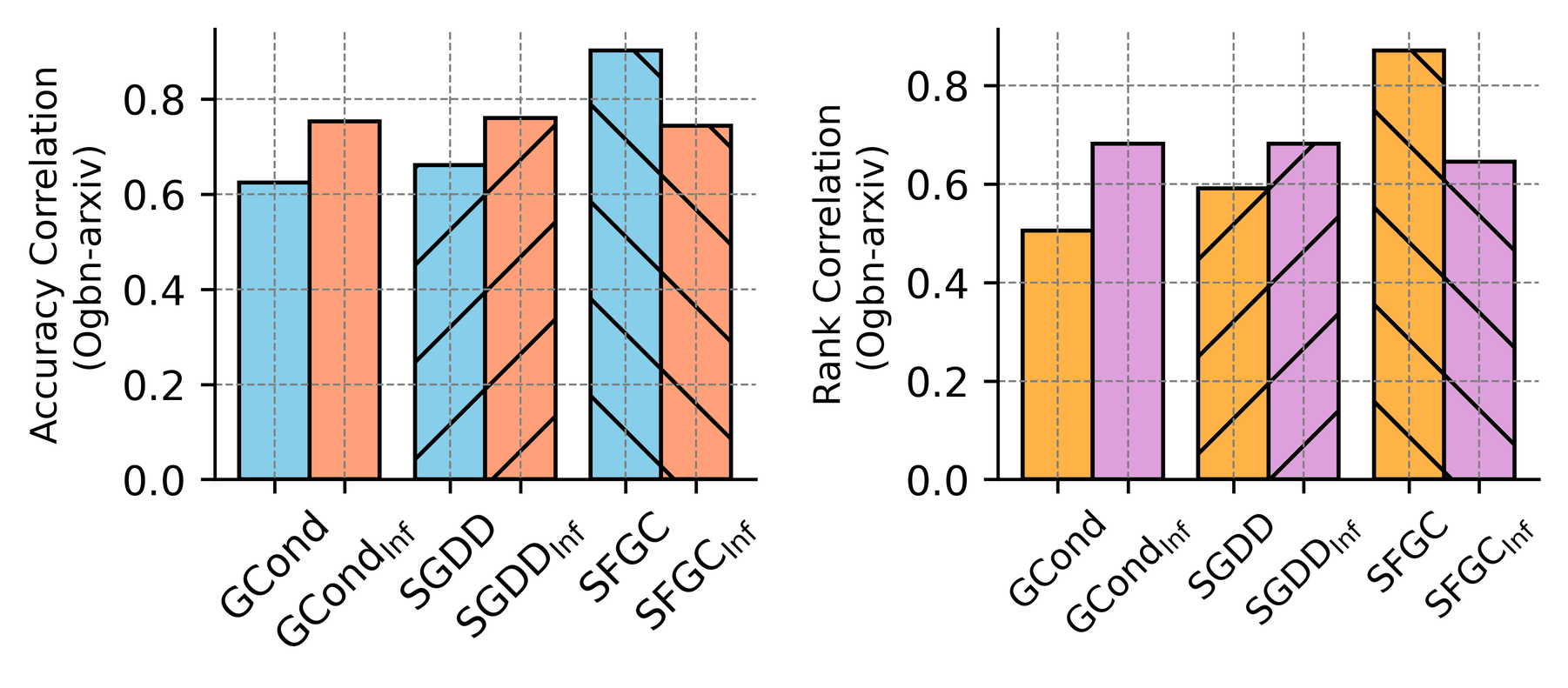}
    \captionsetup{skip=5pt}
    \caption{Accuracy/rank correlation analysis of NAS on Cora and Ogbn-arxiv.}
    \label{ssy1129:nas_app}
\end{figure}

Further experimental results on NAS are given in Fig. \ref{ssy1129:nas_app}, serving as a supplement to Fig. \ref{ssy1129:nas}. The results in Fig. \ref{ssy1129:nas_app} show consistency with those in Fig. \ref{ssy1129:nas}, that is, the proposed methods demonstrate stronger accuracy/rank correlation on NAS compared to its counterparts in the majority of cases (19 out of 24 in total). For example, the accuracy correlation of the proposed method $\rm{GCond}_{Inf}$ on Cora is much higher than that of its competitor $\rm{Gcond}$. This phenomenon demonstrates the potential of the slimmable graph condensation paradigm in NAS applications. More specifically, the proposed methods can effectively and efficiently identify the optimal model architecture, even in situations where computational and storage resources are extremely limited.

\vspace{-0.1cm}
\subsection{Slimmable Paradigm Analysis}
\label{ssy1129:res_runtime_app}
\begin{figure*}
    \centering
    \includegraphics[width=0.477\linewidth]{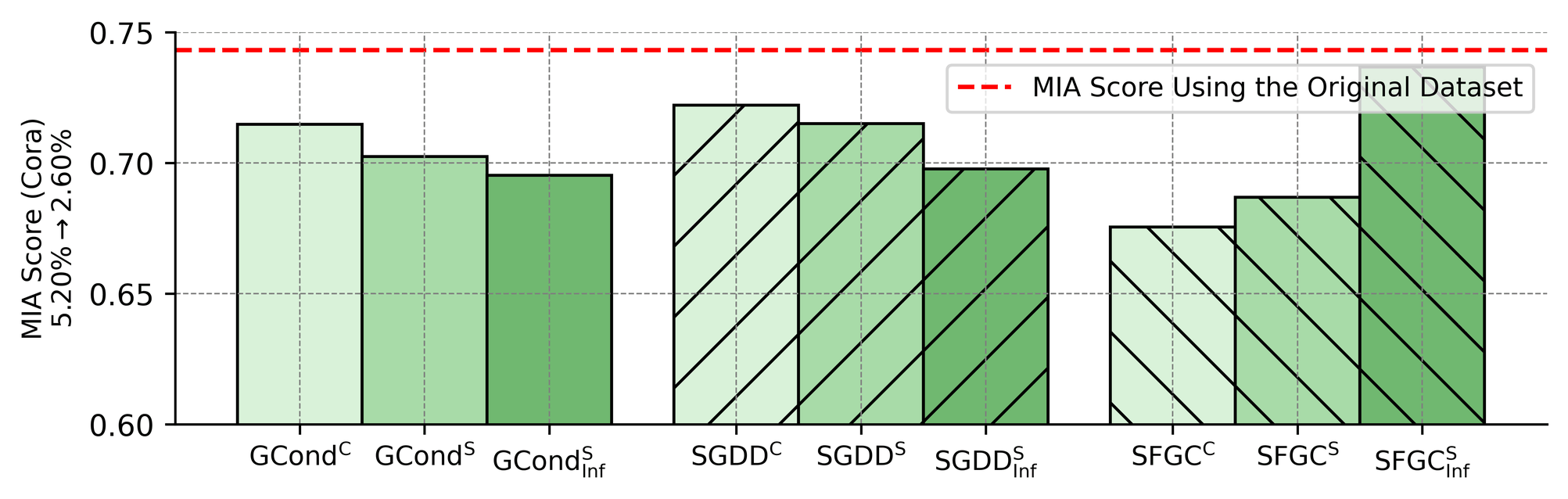}
    \includegraphics[width=0.477\linewidth]{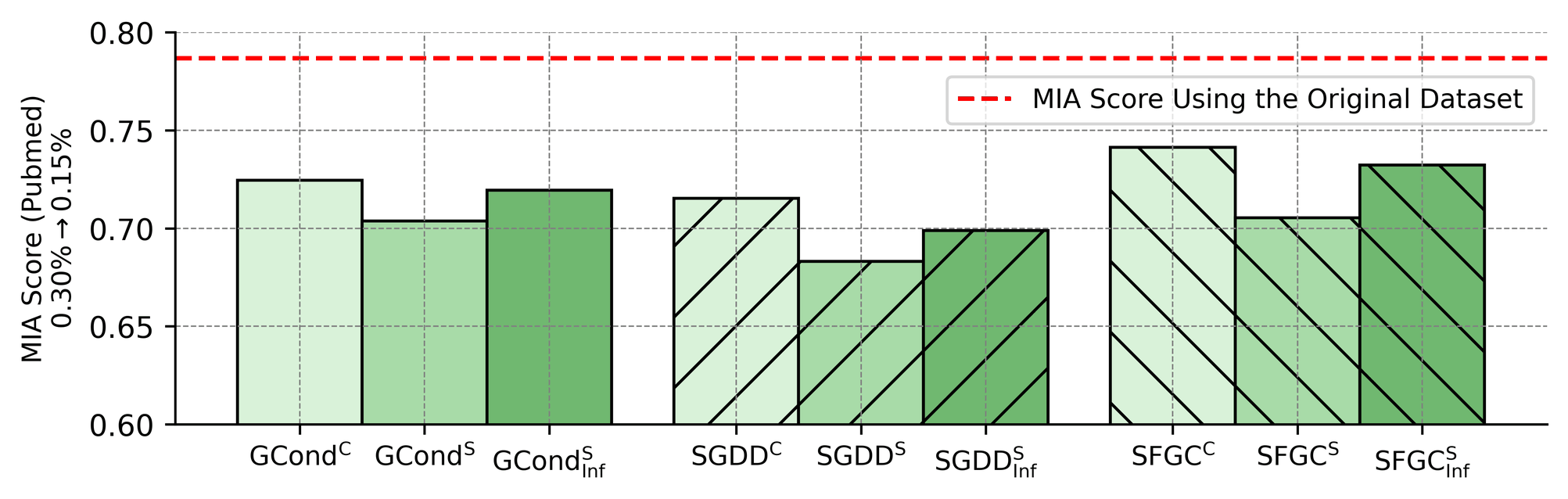}
    \includegraphics[width=0.477\linewidth]{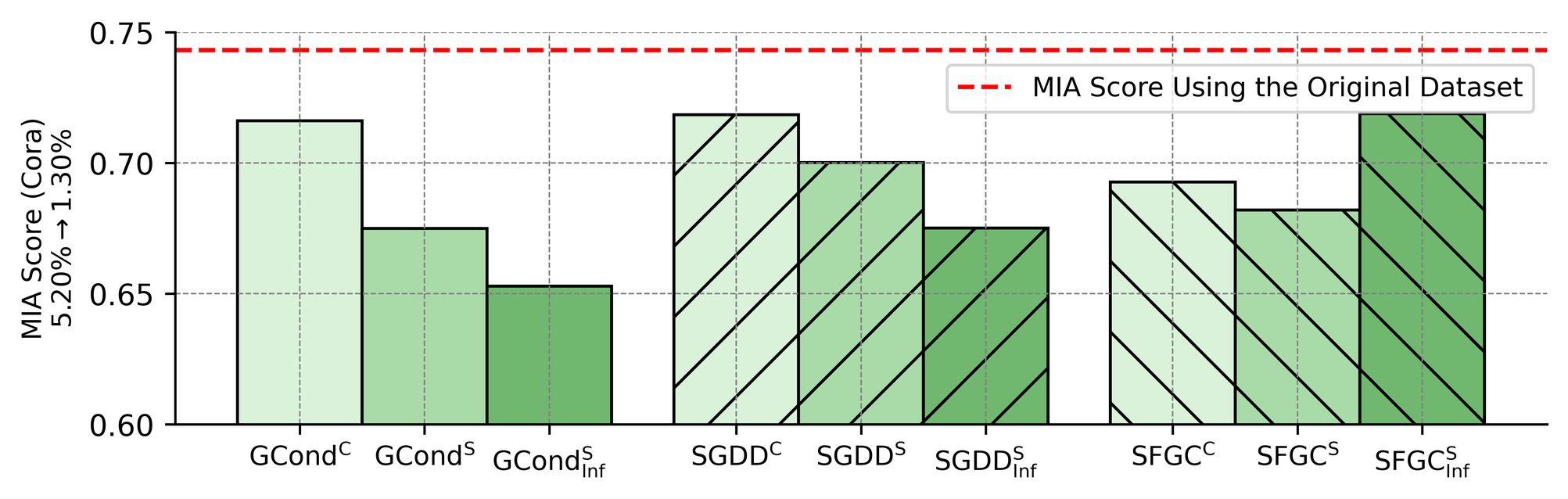}
    \includegraphics[width=0.477\linewidth]{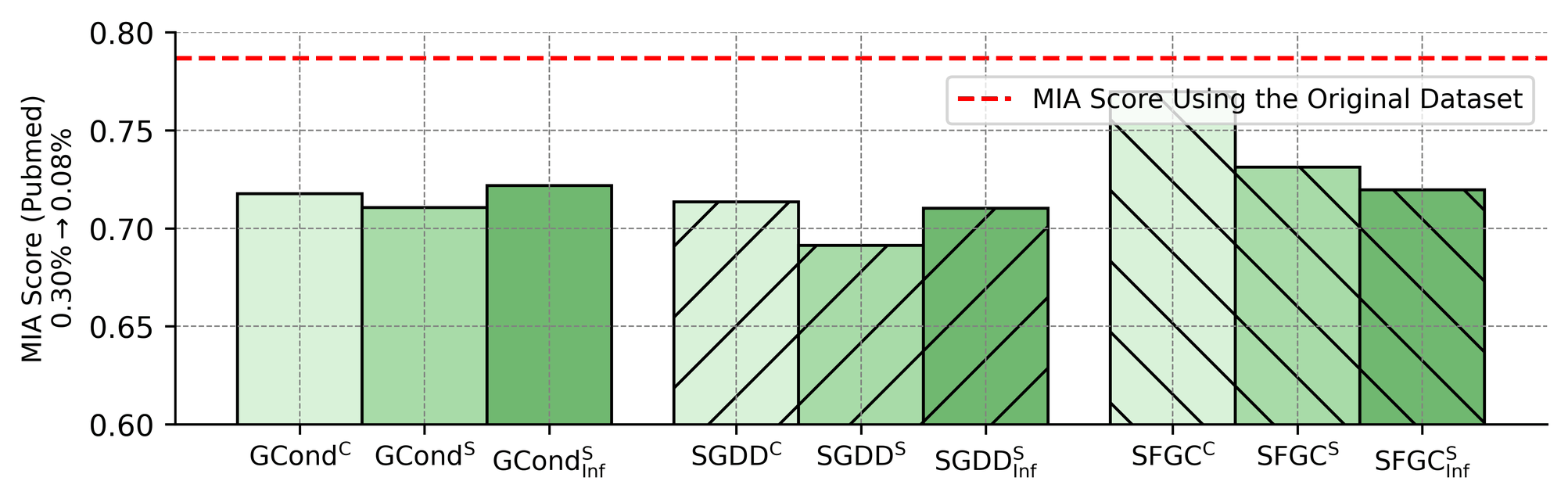}
    \includegraphics[width=0.477\linewidth]{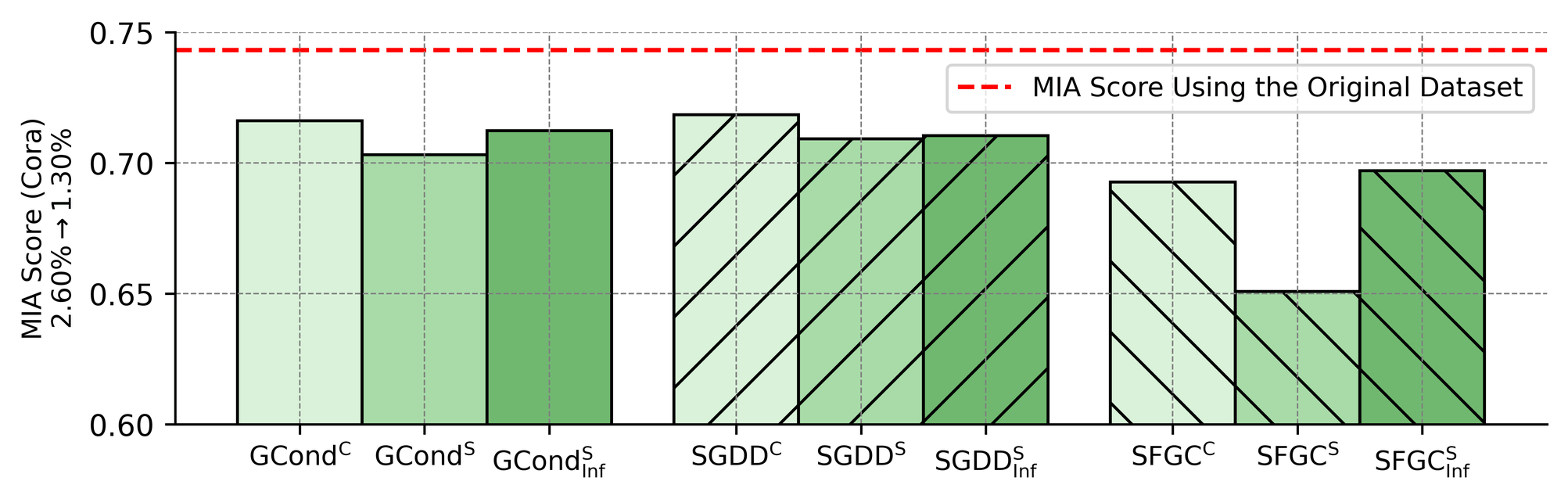}
    \includegraphics[width=0.477\linewidth]{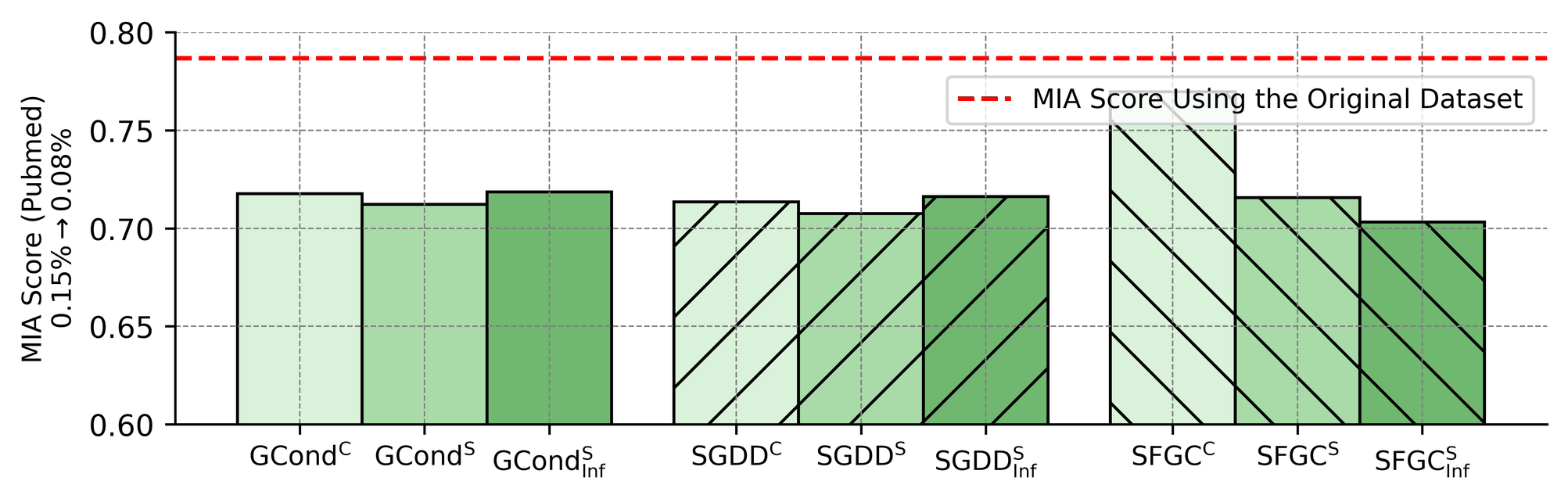}
    \captionsetup{skip=5pt}
    \caption{MIA scores of different methods with different compression ratios.}
    \label{ssy1129:mia_app}
\end{figure*}

In this section, we provide more details on the advantages of the slimmable graph condensation paradigm. The runtime analysis and scalability on the larger dataset Reddit are provided in Fig. \ref{ssy1129:run_time_analysis_sgdd}--\ref{ssy1129:run_time_analysis_sfgc} and Table \ref{ssy1129:performance_reddit} (the superscripts $\rm{C}$ and $\rm{S}$ denote the classic and slimmable paradigm, respectively). The proposed paradigm shows up to 10$\times$ faster execution than the classical one, underscoring its great potential for applications under limited resource conditions. Moreover, the proposed paradigm does not use the original dataset as input, which fundamentally avoids sensitive information leakage and copyright infringement. As shown in Fig. \ref{ssy1129:dbi_app}, the statistical properties of the input graph in the slimmable graph reduction paradigm (i.e., DBI and DBI-AGG) differ significantly from those of the input graph in the traditional paradigm. The above property prevents attackers from accessing specific samples, thereby offering better protection of user information, especially in some online service scenarios. We also offer membership inference attack (MIA) scores of different methods in Fig. \ref{ssy1129:mia_app}. Experimentally, we observe that the slimmable graph reduction paradigm typically leads to consistently lower MIA scores. We hypothesize that this may be due to the proposed paradigm utilizing a more condensed graph instead of the original one. Theoretically provable privacy remains an unsolved and notoriously challenging problem in academia (please see \cite{DBLP:conf/icml/DongZhao22} and \cite{arxiv:Carlini2022}), which is beyond the scope of this paper and is left for future exploration.

\subsection{Results on Ablation Study}
\label{ssy1129:res_perturb_app}
\begin{figure*}[h]
    \centering
    \includegraphics[width=0.8938\linewidth]{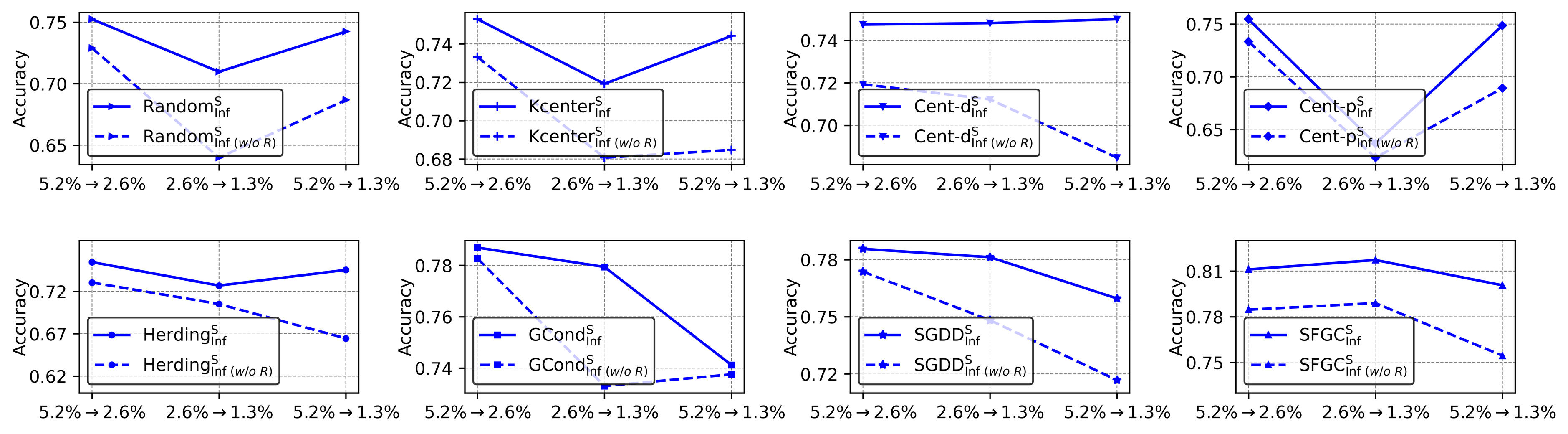}
    \includegraphics[width=0.8938\linewidth]{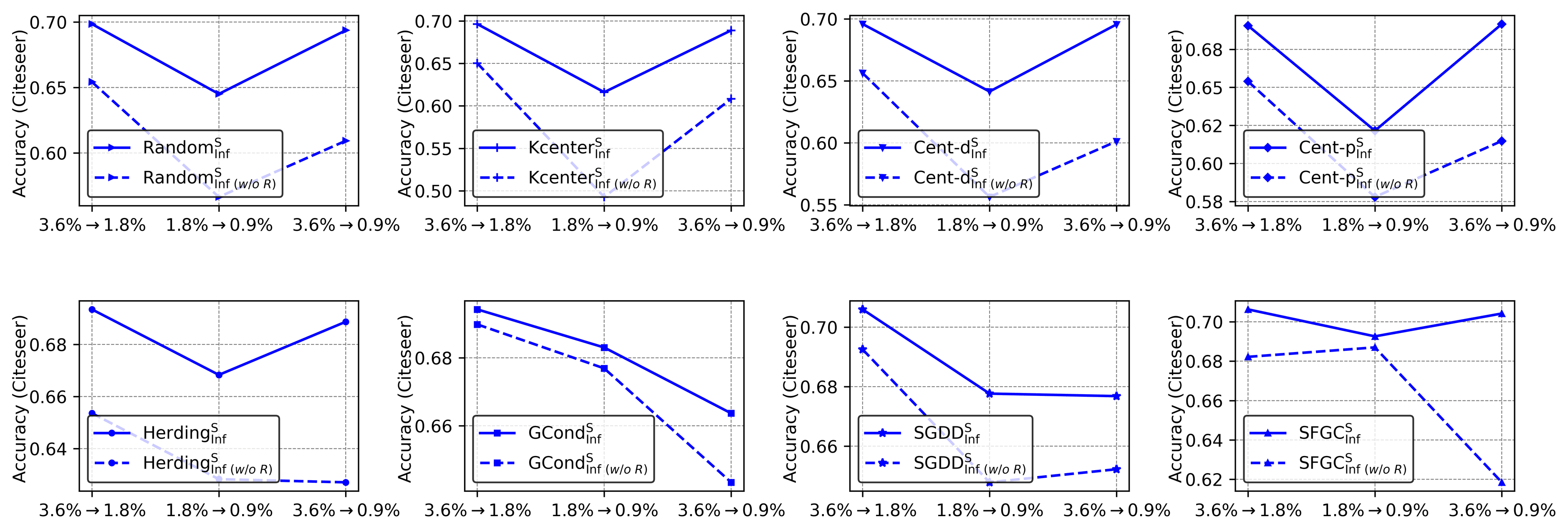}
    \includegraphics[width=0.8938\linewidth]{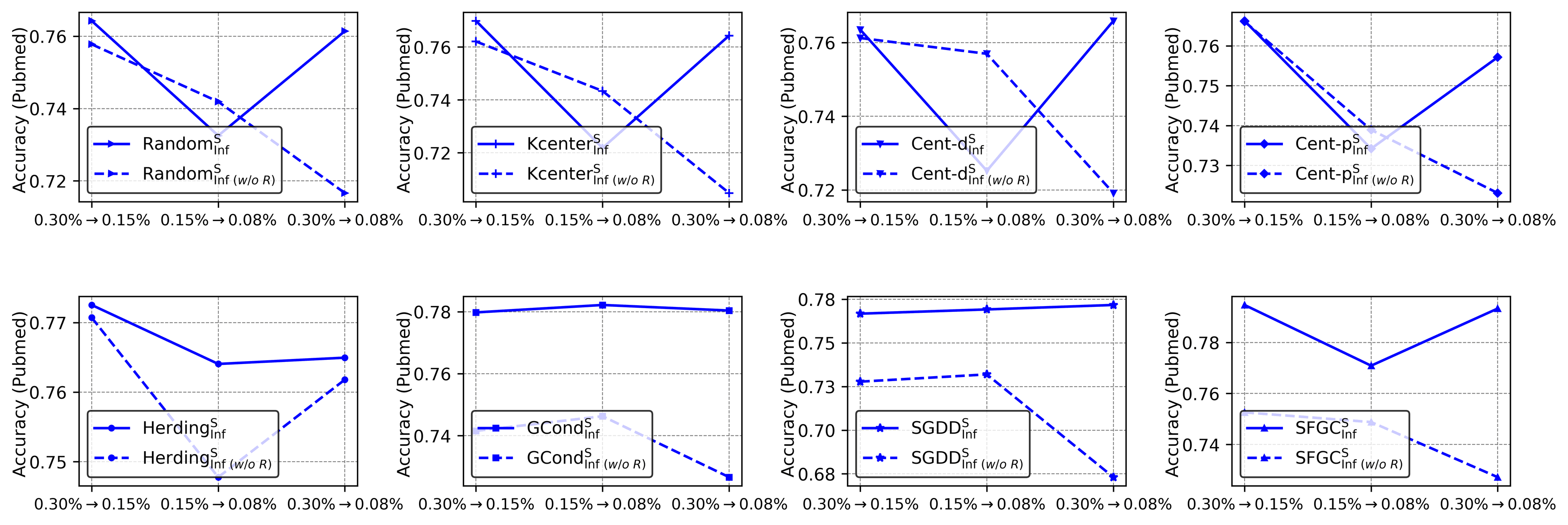}
    \caption{Analysis of the impact of restricting the perturbation parameter $\epsilon$ on different datasets.}
    \label{ssy1129:aba_app}
\end{figure*}

As a supplement to Fig. \ref{ssy1129:aba}, we offer further detailed experimental results on the impact of restricting the perturbation parameter $\epsilon$. The overall performance is given in Fig. \ref{ssy1129:aba_app}. As shown in Fig. \ref{ssy1129:aba_app}, imposing constraints on the perturbation parameter $\epsilon$ is beneficial for improving classification accuracy in most cases (20 out of 24). This is mainly because the constraints prevent the model from finding shortcuts during optimization, which could otherwise lead to the emergence of outliers. More theoretical analysis details can be seen in \cite{DBLP:conf/AISTATS/BarshanBrunet21}.

\section{Additional Related Work}
\label{ssy1129:related_work_app}
\subsection{Traditional Graph Reduction Methods}
Graph reduction methods focus on extensively removing nodes and edges from the original graph while preserving its essential properties \cite{arxiv:XuZhang24}. Traditional graph reduction methods primarily fall into the graph sparsification framework. Drawing inspiration from clustering, the Herding method proposed in \cite{DBLP:conf/icml/Welling09} performs graph reduction by eliminating nodes (and their corresponding edges) farther away from the centroids of node embeddings. Another clustering-inspired approach, Kcenter, selects multiple central nodes under the guiding principle of minimizing the maximum distance between all nodes and their nearest center nodes \cite{FarahaniHekmatfar09,DBLP:conf/iclr/SenerSavarese18}. Noting that the methods above rely on node embeddings, some recent studies have proposed embedding-free approaches that leverage the intrinsic properties of the graph. Introduced in \cite{DBLP:conf/www/CaoDeng24}, Cent-D and Cent-P select core nodes through PageRank Centrality and Degree Centrality \cite{DBLP:conf/ijcai/GaoYang18} , respectively. More specifically, Cent-D prioritizes nodes with the highest connectivity based on their degree, while Cent-P emphasizes nodes that have high PageRank values, signifying greater centrality and influence within the graph structure. Besides the aforementioned methods, various other traditional graph reduction techniques have also shown promising potential in this field, including but not limited to explanation-based \cite{DBLP:conf/nips/YingBourgeois19,DBLP:conf/kdd/LiDuda23}, hypergraph-based \cite{DBLP:conf/sdm/LeFevreTerzi10,DBLP:conf/icml/KumarSharma23}, and score-based methods \cite{arxiv:BrandeisJarret09,DBLP:conf/nips/RazinVerbin23}. Collectively, these diverse methodologies underscore the ongoing effort to balance the trade-off between significantly reducing graph size and maintaining the integrity of downstream task performance.

\subsection{GNN Architectures in Transferability Validation}
To enhance the capability of GNNs in modeling complex relationships, significant efforts \cite{arxiv:WuPan19,arxiv:JuYi24} have been devoted to optimizing the architecture of GNNs. From these advancements, we select six representative architectures to verify the transferability of different methods, as follows: (i) Cheby \cite{DBLP:conf/nips/DefferrardBresson16}: Cheby aims to generalize the classic CNN to irregular domains represented by graphs, which introduces a Chebyshev polynomial filter to reduce the computational burden triggered by the convolution kernel. (ii) GCN \cite{DBLP:conf/iclr/Thomas16}: To further reduce the computational complexity, GCN replaces the spectral convolution operation in Cheby with its first-order approximation. (iii) GraphSAGE \cite{DBLP:conf/nips/HamiltonYing17}: The aforementioned method requires the full-size graph as input, which becomes impractical for large-scale graphs. To overcome this limitation, GraphSAGE adopts a sampling strategy to aggregate information from a fixed-size set of neighboring nodes. (iv) GAT \cite{DBLP:conf/iclr/PetarGuillem18}: Given that the above methods require predefined contributions from neighboring nodes to the central node, GAT introduces an attention mechanism in the aggregation process to assign adaptive, fine-grained contributions. (v) APPNP \cite{DBLP:conf/iclr/GasteigerBojchevski19}: APPNP introduces an enhanced aggregation scheme by replacing the normalized adjacency matrix with an approximate Personalized PageRank (PPR) matrix, which allows for the effective capture of multi-hop neighborhood information. (vi) SGC \cite{DBLP:conf/icml/WuZhang19}: Considering that not all components in GCN are useful, Wu \emph{et al.} proposed SGC, which removes nonlinear activation functions and collapses multiple weight matrices into a single matrix. By incorporating these diverse architectures, ranging from spectral-based to spatial-based and attention-based mechanisms, we ensure a comprehensive evaluation of how well the condensed graphs transfer across different structural paradigms.

\subsection{Graph Property Measurement}
Measuring the properties of input graphs can help to highlight differences between the classical graph condensation and the proposed slimmable graph condensation. Unlike regular data, such as images \cite{DBLP:journals/pr/SunLiu23}, graph data encompasses both node features and topological structure. In this paper, we employ the DBI \cite{DaviesBouldin79} to evaluate the characteristics of the input graph in terms of node features, while using its variant, DBI-AGG \cite{arxiv:GongNi24}, to simultaneously assess both the topological structure and node features of the input graph. Moreover, we adopt the widely-used MIA score \cite{DBLP:conf/ssp/CarliniChien22} to evaluate the privacy-preserving capabilities across different paradigms. The MIA score quantifies the risk that an adversary can determine whether a particular data point was part of the training dataset. A higher MIA score indicates greater vulnerability to membership inference attacks, suggesting that the model may not adequately protect the privacy of the individuals whose data it was trained on. Together, these three metrics provide a multi-dimensional assessment framework, enabling a thorough comparison of graph condensation paradigms from the perspectives of feature distribution, structural consistency, and data disparity.

\clearpage
\definecolor{algstage}{RGB}{76,70,159}
\definecolor{algnote}{RGB}{50,105,150}
\begin{minipage}{\columnwidth}
  \section{Influence-inspired Condensation Algorithm}
  \label{ssy1129:algorithm_app}
  The complete procedure is organized into three stages. First, a class-balanced induced subgraph initializes the target graph and provides a fixed structural backbone. Second, layer-wise gradients and damped Hessian blocks estimate second-order influence, with the Neumann recursion computing inverse Hessian--vector products without explicitly forming an inverse. Finally, the synthetic features are optimized under the perturbation constraint while the initialized topology and labels remain fixed. This decomposition separates graph construction, influence estimation, and feature refinement, and the residual criterion permits adaptive termination of the Neumann solver.\par
  \vspace{8pt}
  \centering
  \captionof{table}{Block-wise second-order influence maximization for slimmable graph condensation.}
  \label{ssy1129:algorithm}
  \vspace{-2pt}
  \begingroup
  \footnotesize
  \hrule height 0.8pt
  \vspace{2pt}
  \begin{tabular}{@{}l@{\hspace{0.5em}}p{0.78\columnwidth}@{}}
  \textbf{Input:} & Previously condensed graph $\mathcal{G}^{\prime}=(\mathcal{V}^{\prime},\mathbf{X}^{\prime},\mathbf{A}^{\prime},\mathbf{y}^{\prime})$; $L$-layer GNN $f_{\boldsymbol{\theta}}$ with $\boldsymbol{\theta}=(\boldsymbol{\theta}_{1},\ldots,\boldsymbol{\theta}_{L})$; classification loss $l$; target size $n_{\rm s}$; outer iterations $T$; Neumann steps $J$; residual tolerance $\tau$; learning rate $\eta$; damping $\lambda>0$ chosen to yield positive-definite Hessian blocks.\\
  \textbf{Output:} & Slimmable condensed graph $\mathcal{G}^{\rm s}=(\mathcal{V}^{\rm s},\mathbf{X}^{\rm s},\mathbf{A}^{\rm s},\mathbf{y}^{\rm s})$ with $|\mathcal{V}^{\rm s}|=n_{\rm s}$.
  \end{tabular}
  \vspace{2pt}
  \hrule height 0.4pt
  \vspace{2pt}
  \begin{tabular}{r@{\hspace{0.5em}}p{0.87\columnwidth}}
  \multicolumn{2}{l}{\textcolor{algstage}{\bfseries I. Structure-preserving initialization}}\\
  1: & Sample a class-balanced induced subgraph $\mathcal{G}^{\prime\prime}$ from $\mathcal{G}^{\prime}$ with $|\mathcal{V}^{\prime\prime}|=n_{\rm s}$.\\
  2: & Set $(\mathcal{V}^{\rm s},\mathbf{A}^{\rm s},\mathbf{y}^{\rm s})\leftarrow(\mathcal{V}^{\prime\prime},\mathbf{A}^{\prime\prime},\mathbf{y}^{\prime\prime})$ and initialize the trainable features $\mathbf{X}^{\rm s}\leftarrow\mathbf{X}^{\prime\prime}$.\\
  \noalign{\vskip1.5pt}
  \multicolumn{2}{l}{\textcolor{algstage}{\bfseries II. Block-wise second-order influence estimation}}\\
  3: & Train $f_{\boldsymbol{\theta}}$ on $\mathcal{G}^{\prime}$ to obtain $\boldsymbol{\theta}^{*}$; sample an evaluation set $\mathcal{G}^{\rm e}=(\mathcal{V}^{\rm e},\mathbf{X}^{\rm e},\mathbf{A}^{\rm e},\mathbf{y}^{\rm e})\subset\mathcal{G}^{\prime}$.\\
  4: & \textbf{for} each GNN layer $\ell=1,\ldots,L$ \textbf{do}\\
  5: & \quad $\mathbf{g}^{\rm e}_{\ell}\leftarrow\sum_{v\in\mathcal{V}^{\rm e}}\nabla_{\boldsymbol{\theta}_{\ell}}l(f_{\boldsymbol{\theta}^{*}}(v),y^{\rm e}_v)$.\\
  6: & \quad $\widetilde{\mathbf{H}}_{\ell}\leftarrow\sum_{v\in\mathcal{V}^{\prime}}\nabla_{\boldsymbol{\theta}_{\ell}}^{2}l(f_{\boldsymbol{\theta}^{*}}(v),y^{\prime}_v)+\lambda\mathbf{I}_{\ell}$, where $\mathbf{I}_{\ell}$ is the identity matrix for layer $\ell$.\\
  7: & \textbf{end for}; under the conditions in Proposition~\ref{ssy1129:series}, set $c_{\rm e}\leftarrow\sqrt{\sum_{\ell=1}^{L}\|\mathbf{g}^{\rm e}_{\ell}\|^2}$.\\
  \multicolumn{2}{l}{\hspace{0.8em}\textcolor{algnote}{\itshape $\triangleright$ Approximate $\widetilde{\mathbf{H}}_{\ell}^{-1}\mathbf{z}$ without forming an inverse.}}\\
  8: & \textbf{function} $\operatorname{NeumannSolve}(\widetilde{\mathbf{H}}_{\ell},\mathbf{z},J,\tau)$\\
  9: & \quad $\mathbf{q}^{(0)}\leftarrow\mathbf{z}$\\
  10: & \quad \textbf{for} $j=1,\ldots,J$ \textbf{do}\\
  11: & \qquad $\mathbf{q}^{(j)}\leftarrow\mathbf{z}+(\mathbf{I}_{\ell}-\widetilde{\mathbf{H}}_{\ell})\mathbf{q}^{(j-1)}$\\
  12: & \qquad \textbf{if} $\|\widetilde{\mathbf{H}}_{\ell}\mathbf{q}^{(j)}-\mathbf{z}\|/\|\mathbf{z}\|\leq\tau$ \textbf{then}\\
  13: & \qquad\quad \textbf{return} $\mathbf{q}^{(j)}$\\
  14: & \qquad \textbf{end if}\\
  15: & \quad \textbf{end for}; \quad \textbf{return} $\mathbf{q}^{(J)}$\\
  16: & \textbf{end function}\\
  \noalign{\vskip1.5pt}
  \multicolumn{2}{l}{\textcolor{algstage}{\bfseries III. Constrained synthetic-feature optimization}}\\
  17: & \textbf{for} $t=1,\ldots,T$ \textbf{do}\\
  18: & \quad \textbf{for} each layer $\ell=1,\ldots,L$ \textbf{do}\\
  19: & \qquad $\mathbf{g}^{\rm s}_{\ell}\leftarrow\sum_{u\in\mathcal{V}^{\rm s}}\nabla_{\boldsymbol{\theta}_{\ell}}l(f_{\boldsymbol{\theta}^{*}}(u),y^{\rm s}_u)$\\
  20: & \qquad $\mathbf{q}^{\rm s}_{\ell}\leftarrow\operatorname{NeumannSolve}(\widetilde{\mathbf{H}}_{\ell},\mathbf{g}^{\rm s}_{\ell},J,\tau)$\\
  21: & \quad \textbf{end for}\\
  22: & \quad $c_{\rm s}\leftarrow\sqrt{\sum_{\ell=1}^{L}\|\mathbf{q}^{\rm s}_{\ell}\|^2}$\\
  \multicolumn{2}{l}{\hspace{0.8em}\textcolor{algnote}{\itshape $\triangleright$ Optimize the normalized objective induced by the perturbation constraint.}}\\
  23: & \quad $\displaystyle\mathcal{L}_{\rm inf}^{\rm R}\leftarrow-\frac{\sum_{\ell=1}^{L}(\mathbf{g}^{\rm e}_{\ell})^{\top}\mathbf{q}^{\rm s}_{\ell}}{c_{\rm e}c_{\rm s}}$\\
  \multicolumn{2}{l}{\hspace{0.8em}\textcolor{algnote}{\itshape $\triangleright$ Update features while fixing the structural backbone.}}\\
  24: & \quad $\mathbf{X}^{\rm s}\leftarrow\mathbf{X}^{\rm s}-\eta\nabla_{\mathbf{X}^{\rm s}}\mathcal{L}_{\rm inf}^{\rm R}$\\
  25: & \textbf{end for}; \quad \textbf{return} $\mathcal{G}^{\rm s}$.
  \end{tabular}
  \vspace{2pt}
  \hrule height 0.8pt
  \endgroup
\end{minipage}

\section{Notation and Evaluation Measures}
\label{ssy1129:protocol_app}
For a base condensation method $M\in\{\mathrm{GCond},\mathrm{SFGC},\mathrm{SGDD}\}$, $M^{\rm S}$ denotes re-condensing a graph previously condensed by $M$ using the original objective of $M$, whereas $M^{\rm S}_{\rm Inf}$ uses our influence-inspired objective from the same previously condensed graph. At the second stage, the target size is explicitly fixed by $|\mathcal{V}^{\rm s}|=\lfloor r|\mathcal{V}^{\rm o}|\rfloor$, where $r$ is measured relative to the original graph. The same convention applies to the staged ratios $r_1\!\rightarrow r_2$. Unless otherwise stated, accuracy is the standard node-classification accuracy, i.e., the percentage of correctly classified nodes in the test split. Model configurations are selected on the validation split and evaluated once on the test split.

\section{Impact of Previously Condensed Graphs}
\label{ssy1129:prior_quality_app}
We examine both the quality retained by the previously condensed graph at ratio $r_1$ and the effect of using it as the input to a second condensation stage. Table~\ref{ssy1129:prior_quality} compares direct condensation from the original graph to $r_2$ (ori$\rightarrow r_2$) with slimmable condensation through $r_1$ ($r_1\rightarrow r_2$).
\begin{table}[H]
  \centering
  \caption{Node-classification accuracy (\%) of the original graph, the previously condensed graph at $r_1$, direct condensation to $r_2$, and slimmable condensation through $r_1$.}
  \label{ssy1129:prior_quality}
  \resizebox{\columnwidth}{!}{%
  \begin{tabular}{llccccc}
    \toprule[1.2pt]
    Method & Dataset & $r_1\rightarrow r_2$ & Original & $r_1$ & ori$\rightarrow r_2$ & $r_1\rightarrow r_2$ \\
    \midrule
    \multirow{3}{*}{GCond} & Citeseer & 3.60\%$\rightarrow$1.80\% & 71.7 & 69.8 & 69.4 & 69.4 \\
      & Pubmed & 0.30\%$\rightarrow$0.15\% & 78.6 & 78.0 & 76.5 & \textbf{78.0} \\
      & Flickr & 1.00\%$\rightarrow$0.50\% & 47.2 & 46.9 & \textbf{47.0} & 46.3 \\
    \midrule
    \multirow{3}{*}{SFGC} & Citeseer & 3.60\%$\rightarrow$1.80\% & 71.7 & 70.6 & \textbf{71.4} & 70.6 \\
      & Pubmed & 0.30\%$\rightarrow$0.15\% & 78.6 & 77.9 & 77.5 & \textbf{79.5} \\
      & Flickr & 1.00\%$\rightarrow$0.50\% & 47.2 & 46.6 & \textbf{46.4} & 46.3 \\
    \bottomrule[1.2pt]
  \end{tabular}
  }
\end{table}
The graphs at $r_1$ remain close to the original performance, indicating that they preserve a useful training signal for subsequent condensation. Moreover, $r_1\rightarrow r_2$ matches or exceeds ori$\rightarrow r_2$ in three of the six settings, including gains of 1.5 and 2.0 percentage points on Pubmed with GCond and SFGC, respectively. The final quality nevertheless depends on the input graph: stronger condensed inputs generally provide a better starting point. The results of weaker coreset initializations in Table~\ref{ssy1129:performance} further show that the influence objective can partially compensate for, but cannot eliminate, a poor initialization. Jointly improving the initial graph remains an interesting direction.

\raggedbottom
\section{Approximation Accuracy of Neumann Estimation}
\label{ssy1129:neumann_accuracy_app}
To quantify the approximation error, we vary the number of Neumann iterations $j$ and measure the inverse residual $r_j=\|\mathbf{H}\mathbf{v}_j-\mathbf{g}\|/\|\mathbf{g}\|$ together with downstream accuracy.
\begin{table}[H]
  \centering
  \caption{Inverse residual and node-classification accuracy (\%) versus the number of Neumann iterations.}
  \label{ssy1129:neumann_accuracy}
  \setlength{\tabcolsep}{5pt}
  \begin{tabular}{c|cc|cc}
    \toprule[1.2pt]
    \multirow{2}{*}{$j$} & \multicolumn{2}{c|}{Cora} & \multicolumn{2}{c}{Citeseer} \\
      & Residual & Accuracy & Residual & Accuracy \\
    \midrule
    5   & 0.74 & 66.1 & 0.70 & 55.7 \\
    20  & 0.23 & 70.2 & 0.18 & 63.5 \\
    50  & \textbf{0.09} & 76.7 & \textbf{0.08} & \textbf{69.6} \\
    100 & \textbf{0.09} & \textbf{76.8} & \textbf{0.08} & 69.3 \\
    \bottomrule[1.2pt]
  \end{tabular}
\end{table}
Lower residuals correspond to substantially higher accuracy on both datasets, directly linking inverse-estimation quality to downstream performance. Both quantities stabilize near $j=50$; hence, monitoring $r_j$ also provides a practical residual-based early-stopping criterion that avoids unnecessary iterations.

The residual also provides an implementation diagnostic without repeatedly training a downstream model. A tolerance on $r_j$ adapts the computational effort to each Hessian block: easy blocks terminate early, whereas poorly conditioned blocks receive additional iterations. This criterion certifies the linear solve for the adopted block-diagonal system, not the exactness of the block-diagonal approximation itself. Table~\ref{ssy1129:neumann_accuracy} therefore reflects both effects and helps distinguish insufficient iteration from the structural error introduced by ignoring cross-layer Hessian blocks.

\section{Interpretation of DBI-AGG and Privacy Scope}
\label{ssy1129:dbi_interpretation_app}
Fig.~\ref{ssy1129:dbi_app} compares the statistical properties of the graph used as input in the classic paradigm with those of the graph used as input in the slimmable paradigm. The former directly uses the original graph, whereas the latter uses a previously condensed graph. DBI characterizes feature distributions, while DBI-AGG jointly characterizes feature and topology statistics. Their substantial differences across the two paradigms show that the graph exposed during slimmable re-condensation carries markedly transformed statistics relative to the original graph. Once the initial condensed graph is available, all subsequent condensation operates exclusively on this graph without accessing the raw training graph. Consequently, an observer of the re-condensation process cannot directly access the original samples and faces greater difficulty inferring their sensitive information. The consistently lower MIA scores in Fig.~\ref{ssy1129:mia_app} further demonstrate stronger resistance to membership inference under the slimmable paradigm.

DBI, DBI-AGG, and MIA provide complementary evidence at different levels. DBI and DBI-AGG quantify how the feature and topology statistics of the available input differ between the classic and slimmable paradigms; their interpretation therefore depends on the difference between the two inputs rather than on whether an individual value increases or decreases. MIA directly measures the success rate of an adversary attempting to infer training-set membership from the learned model. Meanwhile, node-classification accuracy confirms that the transformed condensed graph retains the supervision required by the downstream task. Taken together, the pronounced input-statistics differences, consistently lower MIA scores, and competitive classification accuracy show that slimmable condensation makes sensitive information about the original graph more difficult to infer while preserving task-relevant utility. This combined analysis explains why privacy protection and predictive effectiveness can improve simultaneously under the proposed paradigm.

\section{Effectiveness under Cascaded Condensation}
\label{ssy1129:cascade_app}
The slimmable formulation can be applied repeatedly when the resource budget changes more than once. We therefore evaluate a three-stage cascade, where each stage only accesses the graph produced by its preceding stage.
\begin{table}[H]
  \centering
  \caption{Node-classification accuracy (\%) under three-stage cascaded condensation.}
  \label{ssy1129:cascade}
  \resizebox{\columnwidth}{!}{%
  \begin{tabular}{lcccccc}
    \toprule[1.2pt]
    Dataset & $r_1\rightarrow r_2\rightarrow r_3$ & Original & GCond$^{\rm S}$ & GCond$^{\rm S}_{\rm Inf}$ & SFGC$^{\rm S}$ & SFGC$^{\rm S}_{\rm Inf}$ \\
    \midrule
    Citeseer & 3.60\%$\rightarrow$1.80\%$\rightarrow$0.90\% & 71.7 & 65.1 & 68.6 & 63.3 & \textbf{69.9} \\
    Pubmed & 0.30\%$\rightarrow$0.15\%$\rightarrow$0.08\% & 78.6 & 76.4 & 76.8 & 76.2 & \textbf{77.6} \\
    Flickr & 1.00\%$\rightarrow$0.50\%$\rightarrow$0.10\% & 47.2 & 44.3 & \textbf{46.1} & 43.2 & 44.1 \\
    \bottomrule[1.2pt]
  \end{tabular}}
\end{table}
Although information loss accumulates across stages, the degradation remains moderate. The influence-inspired variants consistently outperform their corresponding first-order counterparts, showing that the advantage persists under repeated condensation.

This cascade is more demanding than evaluating several target ratios independently because every stage receives only the output of its predecessor and cannot recover information discarded earlier. It therefore tests whether the objective can identify the task-relevant signal that remains after successive reductions. The second-order objective accounts for local curvature when aligning the influence of the current synthetic graph with that of its immediate source, which remains useful beyond a single transition. The decline also reflects irreversible information loss: cascades support progressively tighter budgets, but not unlimited lossless reductions.

\section{Generalization to GCN-based NAS}
\label{ssy1129:gcn_nas_app}
We additionally evaluate whether the NAS advantage extends beyond the APPNP search space. Table~\ref{ssy1129:gcn_nas} reports Pearson correlations between the validation performance measured on condensed and original graphs within a GCN-based search space.
\begin{table}[H]
  \centering
  \caption{Accuracy and ranking correlations for GCN-based NAS.}
  \label{ssy1129:gcn_nas}
  \setlength{\tabcolsep}{4pt}
  \begin{tabular}{llcccc}
    \toprule[1.2pt]
    Dataset & Method & \multicolumn{2}{c}{Accuracy corr.} & \multicolumn{2}{c}{Rank corr.} \\
      & & $M^{\rm S}$ & $M^{\rm S}_{\rm Inf}$ & $M^{\rm S}$ & $M^{\rm S}_{\rm Inf}$ \\
    \midrule
    \multirow{2}{*}{Cora} & GCond & 0.648 & \textbf{0.712} & 0.739 & \textbf{0.781} \\
      & SGDD & 0.662 & \textbf{0.676} & 0.608 & \textbf{0.781} \\
    \midrule
    \multirow{2}{*}{Citeseer} & GCond & 0.646 & \textbf{0.691} & 0.608 & \textbf{0.704} \\
      & SGDD & 0.769 & \textbf{0.870} & 0.784 & \textbf{0.910} \\
    \midrule
    \multirow{2}{*}{Pubmed} & GCond & 0.485 & \textbf{0.706} & 0.414 & \textbf{0.759} \\
      & SGDD & 0.591 & \textbf{0.675} & 0.759 & \textbf{0.804} \\
    \bottomrule[1.2pt]
  \end{tabular}
\end{table}
The influence-inspired variant improves both correlations in every comparison. Thus, the NAS gains observed with APPNP are not tied to a single architecture family and transfer to a GCN-based search space. Accuracy and ranking correlations measure score fidelity and candidate ordering, respectively, confirming consistent gains across both condensed inputs.

\end{document}